\documentclass[11pt]{article}
\usepackage{caption}
\usepackage{fullpage}
\usepackage{hdb_macros}
\usepackage{algpseudocode}
\usepackage{nicematrix}
\usepackage{paralist}
\usepackage[normalem]{ulem}
\usepackage{twemojis}

\usepackage{subdepth}

\newif\ifdraft
 \draftfalse

\usetikzlibrary{positioning}

\usepackage{multirow}
\ifdraft
    \usepackage[draft,multiuser,inline,nomargin]{fixme}
\else
    \usepackage[multiuser,inline,nomargin]{fixme}

\newcommand{\diagMatrix}{\mathrm{diag}}

\newcommand{\directedTriangle}{\overrightarrow{\Delta}}

\AddToHook{cmd/appendix/before}{\crefalias{section}{appendix}}

\newcommand{\agr}{\mathrm{agr}}

\newcommand{\Good}{\mathrm{GOOD}}

\renewcommand{\Enc}{\mathrm{Enc}}

\newcommand{\D}{\mathcal{D}}
\renewcommand{\C}{\mathcal{C}}

\newcommand{\seq}{\subseteq}

\renewcommand{\a}{\alpha}

\newcommand{\cin}{\mathrm{in}}
\newcommand{\cout}{\mathrm{out}}

\DeclareMathOperator*{\expect}{\mathbb{E}} 
\newcommand{\Complex}{\mathbb{C}}

\author{
	Alexander Golovnev \thanks{Cornell University. Email: \texttt{alexgolovnev@gmail.com}. Supported by the National Science Foundation CAREER award (grant CCF-2338730).}
    \and
    Satyajeet Nagargoje%
    \thanks{Cornell University. Email: \texttt{satyajeetn2012@gmail.com}. Supported by the National Science Foundation CAREER award (grant CCF-2338730).}
    \and
    Igor Shinkar%
    \thanks{
    Simon Fraser University. Email: \texttt{ishinkar@sfu.ca}.
    }
    \and
    Harsimran Singh%
    \thanks{
    Simon Fraser University. Email: \texttt{hsa223@sfu.ca}.
    }
    \and
    Noah Stephens-Davidowitz%
    \thanks{
    Cornell University. Email: \texttt{noahsd@gmail.com}. Supported by NSF Grant No. CCF-2312296, a Packard Foundation Fellowship, and a generous gift from Google.
    }
}
\title{Worst-Case to Average-Case Reductions for Linear Algebra: Optimal, Simple, and General}

\date{}
\crefname{claim}{Claim}{Claims}
\Crefname{claim}{Claim}{Claims}
\crefname{fact}{Fact}{Facts}
\Crefname{fact}{Fact}{Facts}
\begin{document}
\pagenumbering{roman}
\maketitle
\vspace{-5pt}

\begin{abstract}
    We show a simple, general technique to obtain the following optimal worst-case to average-case reductions for a wide range of computational problems in linear algebra, using a new lemma about the behavior of sets under random low-rank shifts.
    \begin{description}
        \item[Matrix polynomials.] For any polynomial $P$ of constant degree in constantly many matrix variables $A_1,\ldots, A_\ell \in \F_p^{n \times n}$, we show how to convert an algorithm that computes $P$ on an $\alpha$-fraction of inputs in time $T(n)$ into an algorithm that computes $P$ on \emph{all} inputs in time $O(T/\alpha +n^2 \log(1/\alpha)/\alpha)$. This greatly generalizes the work of Hirahara and Shimizu [STOC '23] from matrix multiplication to arbitrary polynomials in matrices (and their transposes), while also slightly improving on the running time by a factor of $\polylog(1/\alpha)$.
        
        \item[Matrix inversion.] We show how to convert an algorithm that correctly \emph{inverts} an $\alpha$-fraction of invertible matrices $A \in \GL_n(\F_p)$ in time $T(n)$ into an algorithm that inverts \emph{any} invertible matrix in time $O(T/\alpha + n^2 \log(1/\alpha)/\alpha)$. This gives the first unconditional result of this kind, answering a question of Blum, Luby, and Rubinfeld [STOC '90] and removing the cryptographic assumption used in Vaikuntanathan and Zamir [SODA '26].
        
        \item[Parity of triangles.] We show how to convert an algorithm that correctly determines whether in a given graph $G$ on $n$ vertices the number of triangles is even on at least a $(1/2+\eps)$-fraction of input graphs in time $T(n)$ into an algorithm that correctly determines this  for all graphs in time $O(T/\eps^2 + n^2 \log(1/\eps)/\eps^2)$.  (We show this for both directed and undirected graphs.) This answers an open question asked by Goldreich [2020], improving on the non-uniform reduction obtained by Hirahara and Shimizu.
        
        \item[Worst-case to approximate average-case reductions.] For the problems of computing matrix multiplication, matrix inversion, and arbitrary matrix polynomials over $\F_p$, we show how to convert an algorithm that on a random input outputs in time $T(n)$ an answer that agrees on average with the correct answer in a $(1/p + \eps)$-fraction of the entries into a worst-case algorithm with running time $O(1/\eps^2) \cdot (T + \widetilde{O}(n^2))$.
        This is the first reduction with optimal dependence of $O(1/\eps^2)$ on $\eps$ for matrix multiplication and the first worst-case to approximate average-case reduction of any kind for computing matrix inversion and arbitrary matrix polynomials.
    \end{description}    
\end{abstract}

\tableofcontents

\newpage
    \pagenumbering{arabic}

\section{Introduction}
Worst-case to average-case reductions are a central tool in complexity theory and algorithms. They ask whether a (randomized) algorithm that succeeds on a noticeable fraction of random inputs can be transformed into an algorithm that succeeds on every input. Such reductions are especially powerful when they preserve the running time up to a small overhead, since they show that solving a problem on typical instances is essentially as hard as solving it in the worst case. These reductions can be viewed from two perspectives. Firstly, they could act as an algorithmic approach to develop worst-case algorithms, by first designing average-case algorithms. Secondly, they could be viewed as hardness barriers to designing average-case algorithms assuming hardness of worst-case algorithms.

\paragraph{Worst-case to average-case reductions for matrix multiplication.} An extensive and fruitful line of work has shown progressively stronger worst-case to average-case reductions for the \emph{matrix multiplication} problem. Such reductions show how to convert an algorithm $\mathcal{C}$ with the property that
\[
    \Pr_{A, B \sim \F^{n \times n}}[\mathcal{C}(A,B) = AB] \geq \alpha
\]
for some finite field $\F$
into an algorithm that correctly computes the product of any two matrices.
This line of work was started by Blum, Luby, and Rubinfeld, who showed how to achieve such a result for any $\alpha > 3/4$, by making $O_\alpha(1)$ oracle calls to $\mathcal{C}$ and $O_\alpha(n^2)$ additional computation time~\cite{BlumLR90}. (Here and throughout the introduction, we state the number of queries needed to output the correct answer with, say, $99\%$ probability over the randomness of the algorithm.)

Subsequently, Asadi, Golovnev, Gur, and Shinkar showed a reduction that works for arbitrarily small $\alpha > 0$~\cite{AGGS22}, using techniques from additive combinatorics. Such a reduction shows that, e.g., there exists an $O(n^{\gamma})$-time algorithm for matrix multiplication in the worst case if and only if there exists an $O(n^{\gamma})$-time algorithm that correctly computes the matrix product on a constant fraction of all inputs. The main drawback of their reduction was the fact that it requires $2^{\polylog(1/\alpha)}$ oracle queries to $\mathcal{C}$. This was improved by Hirahara and Shimizu to just $\polylog(1/\alpha)/\alpha$ oracle queries to $\mathcal{C}$~\cite{HS23}. This is clearly tight up to the polylogarithmic factor,\footnote{If $\mathcal{C}$ succeeds on a random subset of inputs $(A,B) \in \F^{n \times n} \times \F^{n \times n}$ with density $\alpha$ and outputs $0$ on all other inputs, then an algorithm making fewer than roughly $1/\alpha$ queries to $\mathcal{C}$ is likely to only see $0$ as a response to its queries.} but leaves open the question of whether truly optimal overhead of $O(1/\alpha)$ oracle queries is possible.

Interestingly, Vaikuntanathan and Zamir showed how to obtain such a reduction using just $O(1/\alpha)$ oracle queries to $\mathcal{C}$, but only under cryptographic assumptions~\cite{VZ26}. (In particular, they run $\mathcal{C}$ on carefully chosen \emph{pseudorandom} input, rather than truly uniform input, and argue that if $\mathcal{C}$ cannot be used to distinguish these pseudorandom matrices from truly uniform input, then their reduction succeeds with high probability.)

\paragraph{Worst-case to approximate average-case reductions for matrix multiplication.} In a different direction, a number of works have studied worst-case to \emph{approximate} average-case reductions for matrix multiplication. In these works, one is given access to an algorithm $\mathcal{C}$ with the property that
\[
    \E_{A,B \sim \F^{n \times n}}[\agr(\mathcal{C}(A,B),AB)] \geq \alpha
    \; ,
\]
where $\agr(X,Y)$ represents the fraction of entries on which the matrices $X$ and $Y$ agree. Again, the goal is to use $\mathcal{C}$ to produce an algorithm that correctly multiplies matrices in the worst case.

This problem was introduced by Gola, Shinkar, and Singh~\cite{GSS24}, who showed such a reduction in the regime where $\alpha \approx 0.9$ is large, or over $\F_2$ in the regime where $\alpha = 1/2 + \eps$, assuming that $\mathcal{C}$ only has one-sided error. Hirahara and Shimizu~\cite{HS25i,HS25b} then showed a reduction that works for any $\alpha \geq 1/p + \eps$ over $\F_p$ (which is clearly optimal), but they required $\exp(\exp(\poly(1/\eps)))$ queries to $\mathcal{C}$. Shinkar and Singh \cite{SS25} simplified their approach and brought the number of queries down to $\exp(\poly(1/\eps))$. It was left open whether it is possible to achieve such a reduction using only $\poly(1/\eps)$ queries to $\mathcal{C}$. (One cannot hope to do better than roughly $1/\eps^2$ queries here.) 

Again, \cite{VZ26} showed that $\poly(1/\eps)$ queries \emph{is} possible under cryptographic assumptions.

\paragraph{Other related problems.} 
The literature discussed above also considers a handful of other closely related problems. For example, Hirahara and Shimizu \cite{hiraharaErrorCorrectionMatrixMultiplication2026} gave a non-uniform worst-case to approximate average-case reduction for matrix multiplication, where the input matrices are boolean and the multiplication is performed over $\Z$. Of particular interest to us are the following problems. 

\cite{BBB21,goldreich2025counting,DLSV25} showed worst-case to average-case reductions for the problem of determining whether a graph has an even or odd number of triangles, but their reductions only work if the average-case algorithm has rather large success probability $\alpha = 1-\eps$. (This is perhaps best viewed as a linear-algebraic problem with the graph represented by its adjacency matrix, as we will see.) Goldreich~\cite{goldreich2025counting} asked whether such a reduction exists for smaller success probabilities. \cite{HS23} showed how to use the same techniques that they used for matrix multiplication to obtain a non-uniform reduction that works even in the hardest possible regime when $\alpha = 1/2 + \eps$, answering Goldreich's question, but only in the non-uniform setting. (See also \cite{GR18,shimizuHardnessAmplificationBoolean2026} for worst-case to average-case reductions for the problem of actually counting the number of triangles.)

Much more generally, note that in the worst-case setting many different computational problems related to linear algebra are known to be equivalent. For example, Strassen's seminal paper that introduced fast matrix multiplication~\cite{saaaa1969gaussian} also observed that the problem of computing the inverse $A^{-1}$ of an invertible matrix $A$ is equivalent to the problem of computing the product of two matrices, in a suitable precise sense. Analogous results are known, e.g., about the problem of computing the square $A^2$ of a given matrix and many other basic linear algebraic problems. (As a minor contribution of the present work, we prove in \cref{sec:wc-to-wc-prelims} a very general such equivalence result, correcting a gap in the literature.)

However, Vaikuntanathan and Zamir~\cite{VZ26} note that very little is known about the associated average-case problems. In particular, they note that it is not known whether the average-case problem of inverting a random (invertible) matrix with decent probability is equivalent to the problem of average-case matrix multiplication. Given what is known about worst-case to average-case reductions for matrix multiplication, to prove such a result, it is necessary and sufficient to show a worst-case to average-case reduction for matrix inversion. \cite{BlumLR90} showed a weak version of such a reduction in which they assumed that they have access to an average-case matrix multiplication oracle, and they asked whether a reduction was possible without such an oracle.  \cite{GGHKR08} then showed such a reduction where the average-case oracle works over a non-uniform distribution. \cite{VZ26} showed a worst-case to average-case reduction for the uniform distribution, but only under cryptographic assumptions. 

\cite{VZ26} also showed similar results for computing the determinant and solving systems of linear equations. However, they leave open whether such reductions can be achieved without cryptographic assumptions, and more generally, whether the many known equivalences of linear algebraic problems in the worst-case setting carry over to the average-case setting.

\subsection{Our contributions}

\subsubsection{Worst-case to average-case reductions for matrix polynomials via low-rank shifts}

Our first main contribution is a simple and general technique for greatly increasing the success probability of average-case algorithms for a wide range of linear-algebraic problems.

The high-level idea behind our technique is as follows. Suppose that we have an algorithm $\mathcal{C} : \F_p^{n \times n} \to \F_p^{n \times n}$ that correctly computes $A^2$ on input $A \sim \F_p^{n \times n}$ with some small probability $\alpha$, say $\alpha = 1/100$. (This example of matrix squaring is in some sense the simplest non-trivial example. We will soon generalize to a much wider class of problems.) 

Consider the algorithm $\mathcal{D} : \F_p^{n \times n} \to \F_p^{n \times n}$ that attempts to use $\mathcal{C}$ to compute $A^2$ on, say, a $99/100$ fraction of input matrices $A$ as follows. On input $A \sim \F_p^{n \times n}$, $\mathcal{D}$ does the following $O(1/\alpha)$ times. It samples some cleverly chosen shift matrix $L \in \F_p^{n \times n}$ and computes $M := \mathcal{C}(A+L)$. It then uses Freivalds' verification algorithm \cite{freivalds1977probabilistic} (see~\cref{thm:Freivald_for_polynomials}) to check if $M = (A+L)^2$. If so, it outputs $M -\Delta= A^2$, where $\Delta := AL + LA + L^2 = (A+L)^2 - A^2$ is the error term introduced by shifting $A$ by $L$.

In order for this idea to work, the shift matrix $L$ has to be chosen very carefully. For example, if we naively chose $L$ to be uniformly random from $\F_p^{n \times n}$, then this procedure would certainly boost our success probability (since $A+L$ would itself be a uniformly random matrix, independent of $A$), but computing the error term $\Delta$ would be about as hard as the original problem. On the other hand, if we chose $L$ to be some very structured matrix, e.g., the identity matrix or a random very sparse matrix, then we could compute the error term $\Delta$ efficiently, but we would have no reason to expect this procedure to boost our success probability much. We therefore must choose $L$ from some very carefully chosen distribution such that \begin{inparaenum}[(i)]
    \item we can multiply efficiently by $L$; but 
    \item $L$ is ``sufficiently random'' so that $\Pr_L[\mathcal{C}(A+L) = (A+L)^2] \gtrsim \alpha$ holds for at least $99\%$ of input matrices $A$.
\end{inparaenum}

Our idea is to take $L = UV^T$ for $U,V \sim \F_p^{n \times r}$ for small $r$, say $r = 10$. In other words, $L$ is a \emph{low-rank shift} with known low-rank decomposition $L = UV^T$. Then, clearly we can compute the error term $\Delta = AL + LA + L^2 = (AU)V^T + U(V^TA) + U(V^TU)V^T$ in time $O(n^2 r)$. However, it is not immediately obvious whether such a choice of $L$ is ``sufficiently random'' in the sense that we needed above. Our first main technical contribution is a proof that this is indeed the case, as in the following lemma.\footnote{\cite{AGGS22} used a similar idea with a sparse matrix $L$ instead of a low-rank matrix $L$. However, sparse matrices are not actually ``sufficiently random'' in the sense that we need here, which introduces additional complications in \cite{AGGS22} and eventually results in much worse dependence on the success probability $\alpha$.}

\begin{lemma}[Low-rank shift lemma; see \cref{sec:low-rank-shift-lemma-and-stuff}]
\label{lem:row-rank-shift-intro}
    For any prime $p$, subset $S \subseteq \F_p^{n \times m}$ with $|S| \geq \alpha p^{nm}$, and rank bound $r$, we have that
    \[
        \Pr_{U \sim \F_p^{n \times r}, V \sim \F_p^{m \times r}}[A + UV^T \in S] \geq \alpha/2
        \; 
    \]
    for at least 
    a $1-4p^{-2r}/\alpha$ fraction of matrices $A \in \F_p^{n \times m}$.
\end{lemma}

To see how this lemma is useful in our setting, take $S := \{ A \in \F_p^{n \times n} \ : \ \mathcal{C}(A) = A^2\}$ to be the set of matrices that $\mathcal{C}$ squares correctly.\footnote{Here we are assuming for simplicity that $\mathcal{C}$ is deterministic. The more general version of this lemma, as stated in \cref{lem:random-low-rank-shift-general}, applies not only to sets $S$ but to functions $f$ such that $\expect_{A \sim \F_p^{n \times m}}[f(A)] \geq \alpha$. This in particular allows us to handle randomized algorithms $\mathcal{C}$ by taking $f(A)$ to be the probability that $\mathcal{C}$ outputs the correct answer on input~$A$.} Then, the lemma says that for a $1-4p^{-2r}/\alpha \geq 99/100$ fraction of input matrices $A$, our algorithm $\mathcal{D}$ will successfully compute the square with decent probability.

Once we boost the fraction of matrices on which our algorithm succeeds from $\alpha$ to $99\%$, we can use the standard techniques (like those in \cite{BlumLR90}; see \cref{sec:wc-to-sac-prelims}) to obtain a truly worst-case algorithm.

This idea is so simple and modular that it works not just for the problem of computing the square of a matrix (for which no worst-case to average-case reduction was previously known) but also for matrix multiplication itself.%
\footnote{
To see how this works, notice that we can think of the input matrices $A,B \in \F_p^{n \times n}$ for a matrix multiplication algorithm as a larger rectangular matrix $(A,B) \in \F_p^{n \times 2n}$, and we can write $(A,B) + UV^T = (A+UV_1^T, B+UV_2^T)$. Then, we notice that we can compute $\Delta := (A+UV_1^T)(B+UV_2^T) - AB = UV_1^T B + AUV_2^T + UV_1^T UV_2^T$ efficiently, and the same argument goes through.}

More generally, this basic idea works for the problem of computing \emph{any} constant-degree (non-commutative) polynomial $P$ in constantly many matrix variables $A_1,\ldots, A_\ell \in \F_p^{n \times n}$ and their transposes $A_1^T,\ldots, A_\ell^T \in \F_p^{n \times n}$. For example, we obtain a worst-case to average-case reduction for the problems of computing the matrix cube $P(A_1) = A_1^3$, a large matrix product like $P(A_1,\ldots,A_\ell) = A_1 \cdots A_\ell$, the Gram matrix $P(A_1) = A_1^T A_1$, the commutator $P(A_1, A_2) = A_1 A_2 - A_2 A_1$, and more exotic polynomials like $P(A_1,\ldots, A_\ell) = A_1\cdots A_\ell - 3A_1^T A_2^2 + A_3^4 A_3^T A_3^3$.

\begin{theorem}[See \cref{thm:wc-ac-for-matrix-polynomials}]
    \label{thm:wc-ac-for-matrix-polynomials-intro}
    For any prime $p$ and (non-commutative) polynomial $P$ in matrices $A_1,\ldots, A_\ell, A_1^T, \ldots, A_\ell^T \in \F_p^{n \times n}$ with degree $d \geq 2$, if there is a (possibly randomized) algorithm $\mathcal{C}$ running in time $T(n)$ such that
    \[
        \Pr_{A_1,\ldots, A_\ell \sim \F_p^{n \times n}}[\mathcal{C}(A_1,\ldots, A_\ell) = P(A_1,\ldots, A_\ell)]  \geq \alpha
        \; ,
    \]
    then there is a randomized algorithm $\mathcal{D}$ that computes $P$ in the worst case with $99\%$ probability in time $O_{\ell, d}(T/\alpha + n^2 \log(1/\alpha)/\alpha)$.
\end{theorem}

For any such polynomial $P$, the reduction is simple and uniform and has optimal dependence on $\alpha$. Matrix squaring is simply the special case when $\ell = 1$  and the polynomial is $P(A_1) = A_1^2$, and matrix multiplication is simply the special case when $\ell = 2$ and the polynomial is $P(A_1, A_2) = A_1 A_2$. In particular, this gives the first unconditional worst-case to average-case reduction for matrix multiplication with optimal $O(1/\alpha)$ dependence on $\alpha$---improving on the $\polylog(1/\alpha)/\alpha$ dependence of \cite{HS23} without relying on cryptographic assumptions as in \cite{VZ26}. (For ease of reference, we state special cases of our general result in \cref{sec:corollaries}, including the special cases of matrix multiplication and matrix squaring. Admittedly, the reduction in \cite{HS23} works over arbitrary finite rings, while our reduction only works over prime fields.)

In fact, essentially the same proof immediately gives a worst-case to average-case reduction for the problem of computing the \emph{trace} $\Tr(P(A_1,\ldots, A_\ell))$ of such a polynomial $P$.\footnote{See \cref{thm:wc-ac-for-matrix-polynomials-trace}. Here, because we do not know how to verify whether a given number is actually equal to this trace, we require our underlying average-case algorithm $\mathcal{C}$ to have success probability $1/2 + \eps$. For the important special case of $p = 2$, this is the best that one can hope for. But, for larger $p$, we might hope to do better.}
By applying this to the problem of computing $\Tr(A^3)$ over $\F_2$ and interpreting $A$ as the adjacency matrix of a graph, we more-or-less immediately obtain a worst-case to average-case reduction for the problem of determining whether a directed graph has an odd or an even number of triangles, again with optimal dependence on the success probability of the average-case algorithm. (See \cref{thm:directed_triangles}.) This resolves a directed variant of a problem posed by Goldreich in \cite{goldreich2025counting}. (We also answer Goldreich's original question for undirected graphs below.)

\subsubsection{Additional applications of low-rank shifts}

After developing the low-rank shift machinery and applying it to matrix polynomials as above, we show that these techniques are flexible enough to carry over to additional computational linear algebra problems.

First, we show an analogous worst-case to average-case reduction for matrix inversion, as follows.\footnote{We follow \cite{VZ26} in defining our average-case algorithm's success probability in terms of the probability that it inverts a uniformly random \emph{invertible} matrix $A \sim \GL_n(\F_p)$. We could instead ask for an algorithm that takes as input a uniformly random matrix $A \sim \F_p^{n \times n}$ and with probability at least $\alpha'$ either outputs an inverse of $A$ \emph{or} correctly says that $A$ is not invertible. However, working with such algorithms is far less elegant, since, e.g., when $p = 2$, the algorithm that always declares that its input is not invertible will be correct with roughly $71\%$ probability.} Prior to this work, the only techniques that seemed capable of such a reduction were those of \cite{VZ26}, which require cryptographic assumptions.

\begin{theorem}[See \cref{theorem:WC-to-AC-inverse}]
    \label{thm:wc-ac-inverse-intro}
    For any prime $p$, if there is a (possibly randomized) algorithm $\mathcal{C}$ running in time $T(n)$ such that
    \[
        \Pr_{A \sim \GL_n(\F_p)}[\mathcal{C}(A) = A^{-1}] \geq \alpha
        \; ,
    \]
    then there is a randomized algorithm $\mathcal{D}$ that computes $A^{-1}$ for \emph{any} invertible matrix $A \in \GL_n(\F_p)$ with $99\%$ probability in time  $O(T/\alpha + n^2\log(1/\alpha)/\alpha)$.
\end{theorem}

We note in passing that combining \cref{thm:wc-ac-for-matrix-polynomials-intro,thm:wc-ac-inverse-intro} together with known equivalences in the worst case (as in \cite{bunchTriangularFactorizationInversion1974} and \cref{thm:worst-case-reduction-polynomials}) implies that any matrix polynomial with degree $2 \leq d \leq O(1)$ in  $\ell \leq O(1)$ variables can be computed in time $\widetilde{O}(n^\gamma)$ in the worst case for some constant $\gamma$ if and only if there exists a matrix polynomial with such parameters that can be correctly computed on a $1/\polylog(n)$ fraction of inputs in time $\widetilde{O}(n^\gamma)$, which in turn holds if and only if the same holds for matrix inversion. So, we obtain a very large equivalence class of worst-case and average-case linear algebra problems.

Our proof of \cref{thm:wc-ac-inverse-intro} again starts by using the low-rank shift lemma to move from an average-case algorithm that succeeds with some small probability $\alpha$ to an average-case algorithm that succeeds with high probability. Here, the main additional idea is noticing that if $A$ is invertible, then $A(I_n + UV^T)$ for $U,V \sim \F_p^{n \times r}$ is distributed identically to $A + U'V^T$ for $U',V \sim \F_p^{n \times r}$. This allows us to use our low-rank shift lemma to argue that we can use our algorithm $\mathcal{C}$ to compute $(A(I_n + UV^T))^{-1} = (I_n + UV^T)^{-1} A^{-1}$ for some $U,V \in \F_p^{n \times r}$, from which we can recover $A^{-1}$ efficiently. This allows us to go from inverting an $\alpha$ fraction of all invertible matrices to inverting $99\%$ of all invertible matrices by making just $O(1/\alpha)$ oracle queries. (See \cref{thm:inverse-99-percent-to-1-percent}.)

However, unlike in the case of matrix polynomials, it is not immediately obvious how to use an algorithm that inverts $99\%$ of all invertible matrices to obtain a worst-case algorithm for matrix inversion. Indeed, no prior work had managed to do this. (\cite{BlumLR90} considered this problem, but they only showed how to solve it with additional access to an average-case matrix multiplication oracle. \cite{VZ26} alternatively showed such a reduction under cryptographic assumptions.)

We show how to use a well-known identity of Woodbury~\cite{woodbury1949stability} (and a careful conditioning argument) to reduce the problem of computing the function $ABA$ correctly on $1\%$ of all input matrices $A, B \in \F_p^{n \times n}$ to the problem of inverting $99\% $ of invertible matrices. We then invoke \cref{thm:wc-ac-for-matrix-polynomials-intro}, which in particular implies a worst-case to average-case reduction for computing $ABA$. We then use a worst-case algorithm for computing $ABA$ to obtain a worst-case algorithm for matrix multiplication, which then yields a worst-case algorithm for inverses.

Next, we show how to obtain a worst-case to average-case reduction for determining whether an \emph{undirected} graph has an odd or an even number of triangles.

\begin{theorem}[See \cref{thm:undirected_triangles}]
    \label{thm:wc-ac-triangles-intro}
    Suppose there is a (possibly randomized) algorithm $\mathcal{C}$ that takes as input a graph $G$ and runs in time $T(n)$ with the property that
    \[
        \Pr_{G \sim \mathcal{G}(n,1/2)}[\mathcal{C}(G) = \Delta(G) \bmod 2] \geq 1/2+\eps
        \; ,
    \]
    where $\Delta(G)$ denotes the number of triangles in $G$.
    Then, there is a randomized algorithm $\mathcal{D}$ that computes $\Delta(G) \bmod 2$ for \emph{all} graphs $G$ with $99\%$ probability in time $O(T/\eps^2 + n^2 \log(1/\eps)/\eps^2)$.
\end{theorem}

Goldreich had asked whether this was possible in \cite{goldreich2025counting}. Hirahara and Shimizu showed a similar reduction, but only in the non-uniform setting~\cite{HS23}. (We also achieve optimal dependence $O(1/\eps^2)$ on the success probability $1/2 + \eps$ of the average-case algorithm, whereas \cite{HS23} has an extra factor of $\log(1/\eps)$.) Our proof of this result is rather involved, as unlike in the directed case, the parity of the number of triangles in an undirected graph cannot be written as the trace of a polynomial in the adjacency matrix over $\F_2$. Instead, we write this quantity as $\Tr(A_\downarrow^2 A_\downarrow^T)$ where $A_\downarrow$ is ``the lower triangular part'' of the adjacency matrix $A$. We show that our low-rank shift machinery is (just barely) robust enough to give a worst-case to average-case reduction for the problem of computing $\Tr(A_\downarrow^2 A_\downarrow^T)$.

Finally, as a minor additional contribution, we include in \cref{sec:appendix} reductions for the problems of computing the determinant and solving systems of linear equations. These results again follow immediately from our low-rank shift lemma (\cref{lem:random-low-rank-shift-general}). However, for these problems, we only obtain hardness amplification results, rather than full worst-case to average-case reductions. (That is, we show how to convert an algorithm that successfully solves one of these problems on a relatively small fraction of inputs into an algorithm that solves the same problem on \emph{nearly} all inputs.)

\subsubsection{Worst-case to approximate average-case reductions}

Next, we describe our results showing worst-case to \emph{approximate} average-case reductions for matrix multiplication, matrix inversion and matrix polynomials. In order to describe the results, recall that for two $n \times n$ matrices $A$ and $B$, we define their \emph{agreement} as 
\[
    \agr(A,B) = \frac{\abs{\{(i,j) : A_{i,j} = B_{i,j} \}}}{n^2} \; ,
\]
i.e., the fraction of entries on which $A$ and $B$ agree.
We show a worst-case to \emph{approximate} average-case reduction for matrix multiplication with parameters significantly better than the previous results,
the first such result for matrix inversion, as well as a reduction for an arbitrary matrix polynomial in $O(1)$ variables. We summarize the results below.

\begin{itemize}
    \item \textbf{Matrix multiplication:} We have a worst-case to $1/p+\eps$ approximate average-case reduction that runs in  $\widetilde{O}(n^2)/\eps^2$ time and makes $O(1/\eps^2)$ oracle queries.
    \item \textbf{Matrix inversion:} We have a worst-case to $1/p+\eps$ approximate average-case reduction that runs in  $\widetilde{O}(n^2)/\eps^2$ time and makes $O(1/\eps^2)$ oracle queries.
    \item \textbf{Arbitrary matrix polynomials:} For an arbitrary matrix polynomial    $P \colon (\F_p^{n \times n})^\ell \to \F_p^{n \times n}$ of degree $d = O(1)$ and $\ell = O(1)$ (without transpose), we show a worst-case to $1/p+\eps$ approximate average-case reduction that runs in $\widetilde{O}(n^2)/\eps^2$ time and makes $O(1/\eps^2)$ oracle queries.
\end{itemize}
The result for matrix multiplication of course follows as an immediate corollary of our more general result for matrix polynomials. Our presentation here reflects our proof, which uses the result for the special case of matrix multiplication to prove the result for more general polynomials. (An earlier version of this work included weaker results of this form. Specifically, these results applied only for matrix multiplication and inversion and had notably worse---though still polynomial---dependence on $\eps$. One of the main ideas that we used to further improve the dependence on $\eps$ also appeared in concurrent work of \cite{couteauHardnessSelfAmplificationLinear2026}. \cite{couteauHardnessSelfAmplificationLinear2026} should be given primary credit for this idea, as we discuss further in \cref{sec:concurrent}.)

Below we provide some details about these results.

\begin{theorem}[See~\cref{theorem:approx-MM}]
    \label{thm:wc-approx-avg-case-mm-intro}
    Let $p$ be a fixed prime and $\eps\in (0,1-1/p)$. Suppose there is a (possibly randomized) algorithm $\mathcal{C}$ that takes as input two matrices $A,B \in \F_p^{n \times n}$, runs in time $T(n)$, and has the guarantee that
    \[
        \E_{A,B \sim \F_p^{n \times n}}[\agr(\mathcal{C}(A,B), AB)] \geq \frac{1}{p} + \eps\;.
    \]
    Then, there is a randomized algorithm $\mathcal{D}$ that computes $AB$ for \emph{all} inputs $(A,B)$ with $99\%$ probability in time $O(1/\eps^2)(T(n) + \widetilde{O}(n^2))$.
\end{theorem}

The reduction makes $O(1/\eps^2)$ queries to $\mathcal{C}$, which significantly improves the parameters of prior work \cite{HS25i,HS25b,SS25}, where the best number of queries achieved was $\exp(\poly(1/\eps))$. From a technical perspective, at a high level we first use the low-rank shift lemma to go from $(1/p+\eps)$-agreement to $(1-\eta)$-agreement for some small constant $\eta>0$, and then use the idea from previous papers, where given two matrices $A$ and $B$ we apply an error-correcting code on the rows/columns of the matrices (which is called left-right encoding). The main source of improvement comes from the efficiency of the reduction using the low-rank shift lemma, which allows us to go from $1/p+\eps$-agreement to $(1-\eta)$-agreement. Then, for the worst-case to $(1-\eta)$-agreement reduction we use significantly simpler error-correcting codes, where we only need fast decoding algorithms in the unique-decoding regime, as opposed to the list-decoding regime required in prior work.

\medskip

We prove the analogous result for the matrix inversion problem.

\begin{theorem}[See~\cref{theorem:approx-inverse}]
    \label{thm:wc-approx-avg-case-inversion-intro}
    Let $p$ be a fixed prime and $\eps\in (0,1-1/p)$. 
    Suppose there is a (possibly randomized) algorithm $\mathcal{C}$ that takes as input a matrix $A \in \GL_n(\F_p)$, runs in time $T(n)$, and has the guarantee that
    \[
        \E_{A \sim \GL_n(\F_p)}[\agr(\mathcal{C}(A), A^{-1})] \geq \frac{1}{p} + \eps\;.
    \]
    Then, there is a randomized algorithm $\mathcal{D}$ that computes $A^{-1}$ for \emph{any} invertible input matrix $A$ with $99\%$ probability in time $O(1/\eps^2)(T(n) + \widetilde{O}(n^2))$.
\end{theorem}

We also show a worst-case to approximate average-case reduction for the problem of computing an arbitrary matrix polynomial.

\begin{theorem}[See~\cref{theorem:approx-matrix-polynomials}]
    \label{thm:wc-approx-avg-case-polynomials}
    Let $p$ be a fixed prime and $\eps\in (0,1-1/p)$. 
    Fix a polynomial $P \colon (\F_p^{n \times n})^\ell \to \F_p^{n \times n}$ of degree $d=O(1)$ with $s=O(1)$ monomials in the matrices $A_1,\dots,A_\ell \in \F_p^{n \times n}$ (with no transposes).
    Suppose there is a (possibly randomized) algorithm $\mathcal{C}$ that takes as input an $\vec{A} = (A_1,\dots,A_\ell) \in (\F_p^{n \times n})^\ell$, runs in time $T(n)$, and has the guarantee that
    \[
        \E_{\vec{A} \sim (\F_p^{n \times n})^\ell}[\agr(\C(\vec{A}), P(\vec{A}))] \geq \frac{1}{p} + \eps\;.
    \]
    Then, there is a randomized algorithm $\D$ that computes $P(\vec{A})$ for \emph{all} inputs $\vec{A}$ with $99\%$ probability in time $O(1/\eps^2)( T(n) + \widetilde{O}(n^2))$.
\end{theorem}

The three proofs share some similarity, e.g., all three use the low-rank shift lemma in a similar way, and the first two results use the idea of left-right encoding. However, the exact details differ. For example, \cref{thm:wc-approx-avg-case-inversion-intro} crucially (and necessarily) relies on our new worst-case to average-case reduction for matrix inversion in \cref{thm:wc-ac-inverse-intro}. \cref{thm:wc-approx-avg-case-polynomials} works by showing first that an approximate average-case algorithm for an arbitrary matrix polynomial $P$ implies an approximate average-case algorithm for matrix multiplication, which implies a worst-case algorithm for matrix multiplication by \cref{thm:wc-approx-avg-case-mm-intro}. (A worst-case algorithm for computing the polynomial $P$ then follows from the trivial observation that any constant-degree polynomial in constantly many variables can be computed using constantly many matrix multiplications and additions.)
\medskip

Note that the approximate average-case settings in \cref{thm:wc-approx-avg-case-inversion-intro} and \cref{thm:wc-approx-avg-case-mm-intro} are more challenging than their exact average-case counterparts in \cref{thm:wc-ac-inverse-intro} and \cref{thm:wc-ac-for-matrix-polynomials-intro}.\footnote{Indeed, any algorithm $\mathcal{C}$ satisfying $\Pr[\mathcal{C}(A) = A^{-1}] = \eps$ can be converted into an algorithm $\mathcal{B}$ with $\E_A[\agr(\mathcal{B}(A),A^{-1})] = 1/p + \Theta(\eps)$ and comparable running time. For this, verify the output of $\mathcal{C}(A)$ using Freivalds' algorithm, and return a uniformly random matrix on rejection. The same argument applies to matrix multiplication and other efficiently verifiable problems.}

\subsection{Concurrent work}
\label{sec:concurrent}

Here, we discuss two concurrent works~\cite{zamirWorstCaseAverageCaseReductions2026,couteauHardnessSelfAmplificationLinear2026} that contain results that are closely related to those in the present work. We became aware of these works after we had submitted an earlier version~\cite{STOC-version} of the present work to STOC 2027. In particular, \cite{zamirWorstCaseAverageCaseReductions2026,couteauHardnessSelfAmplificationLinear2026} both contain essentially the same low-rank shift lemma, which is the main technical tool behind the present work, and like us, they apply this lemma to obtain various kinds of worst-case to average-case reductions for computational problems in linear algebra.\footnote{In fact, \cite{zamirWorstCaseAverageCaseReductions2026,couteauHardnessSelfAmplificationLinear2026} both prove their analogues of the low-rank shift lemma more generally over arbitrary finite fields, while we only claim the result for prime fields.} We provide more detail below, but we do not attempt to provide a full detailed accounting of the results in these concurrent works.

First, Zamir's work~\cite{zamirWorstCaseAverageCaseReductions2026} contains a worst-case to average-case reduction for matrix inversion that is very similar to \cref{thm:wc-ac-inverse-intro}, with a very similar proof.\footnote{Specifically, the low-rank shift step in the proof is essentially identical. The reduction from worst-case inversion to the problem of inverting $99\%$ of all invertible matrices is at least superficially different and yields slightly different parameters.} 
Zamir also proves beautiful results that we do not. Perhaps most notably, \cite{zamirWorstCaseAverageCaseReductions2026} uses cryptographic assumptions to show worst-case to average-case reductions for deciding invertibility, computing the rank, and computing the determinant, all under cryptographic assumptions in the style of \cite{VZ26}.

Second, Couteau, Melissaris, and Sajith~\cite{couteauHardnessSelfAmplificationLinear2026} showed a number of worst-case (or high-probability average-case) to average-case (or approximate average-case) reductions for various linear algebra problems as well, with an emphasis on applications to fine-grained cryptography. In particular, again using low-rank shifts, they showed an optimal worst-case to average-case reduction for matrix multiplication that is essentially identical to our own; a similar reduction for computing the parity of triangles, as in \cref{thm:wc-ac-triangles-intro}; and hardness amplification of solving linear systems, as in \cref{app:systems}.
And, \cite{couteauHardnessSelfAmplificationLinear2026} showed a worst-case to approximate average-case reduction for matrix multiplication that is very similar to \cref{thm:wc-approx-avg-case-mm-intro}. Here, we wish to be very clear that the earlier version  \cite{STOC-version} of our work contained a weaker version of \cref{thm:wc-approx-avg-case-mm-intro} with a number of oracle calls proportional to $1/\eps^C$ for an unspecified large constant $C$, and \cite{couteauHardnessSelfAmplificationLinear2026} should be given primary credit for showing an optimal dependence on $\eps$ of $1/\eps^2$.\footnote{In more detail, after \cite{couteauHardnessSelfAmplificationLinear2026} and \cite{STOC-version} were made public, we realized that combining our low-rank shift ideas with certain permuting and scaling ideas from \cite{VZ26} as in \cref{lemma:MM-.01-agr-to-.99-agr} yields this better dependence on $\eps$. Though we arrived at these ideas independently, it is clear that \cite{couteauHardnessSelfAmplificationLinear2026} published them before we even thought of them.} Our final result also applies to inversion and arbitrary matrix polynomials and improves on \cite{couteauHardnessSelfAmplificationLinear2026} by a factor of $\log n$ in the number of oracle calls because we use error-correcting codes in \cref{lemma:MM-.99-agr-to-worst-case}, inspired by \cite{HS25b}, while \cite{couteauHardnessSelfAmplificationLinear2026} take a majority.
Couteau, Melissaris, and Sajith~\cite{couteauHardnessSelfAmplificationLinear2026} also prove a number of beautiful results that we do not, including a worst-case to average-case reduction for OMv, a worst-case to approximate average-case reduction for solving systems of linear equations, and applications to fine-grained cryptography.

Our worst-case to average-case and worst-case to approximate average-case reductions for matrix polynomials are not contained in \cite{zamirWorstCaseAverageCaseReductions2026,couteauHardnessSelfAmplificationLinear2026}, nor is our worst-case to approximate average-case reduction for matrix inversion.

\subsubsection{OpenAI's \texorpdfstring{proof that $\omega = 9/4$}{resolution of the matrix multiplication exponent} and its relationship to our work}

Finally, we note that since an earlier version \cite{STOC-version} of the present work appeared, the value of the matrix multiplication exponent $\omega$ has been fully determined by OpenAI~\cite{OAI:MM26}! Namely, OpenAI showed that $\omega = 9/4$. This means that the smallest \emph{algebraic circuit} for matrix multiplication, matrix inversion, or the problem of computing any non-trivial matrix polynomial has size $n^{9/4 + o(1)}$. This is of course a groundbreaking result---particularly the proof that $\omega \geq 9/4$. We note, however, that this has surprisingly little impact on the interpretation of our work because of the crucial distinction between the algebraic-circuit model of computation (in which the circuit must correctly compute a formal polynomial or rational function) and boolean models (such as the RAM model that we formally work in).\footnote{Note that the algebraic-circuit model is rather subtle. E.g., it is not clear whether basic techniques such as Freivalds' algorithm (which we use extensively in this work; see \cref{thm:Freivald_for_polynomials}) can be made to work in the algebraic-circuit model.} Indeed, our worst-case to average-case reductions can still be interpreted as evidence of hardness of the average-case problems or as a route to finding faster algorithms for the worst-case problems. In particular, if one believes that the \emph{boolean} complexity of matrix multiplication is at least $n^{9/4 + o(1)}$ (which is stronger than the statement that $\omega \geq 9/4$), then our results immediately imply that the same holds for average-case matrix multiplication, inversion, and the problem of computing any non-trivial matrix polynomial (even approximately). On the other hand, if one wishes to find faster boolean algorithms for linear algebra problems, then our results show that it suffices to find such an algorithm that works on a small fraction of inputs (even approximately, or for inversion or any non-trivial matrix polynomial of your choice).

\section{Preliminaries}

We work mostly with prime finite fields $\F_p$, and state the running time of our algorithms in terms of numbers of arithmetic operations in the underlying fields. In particular, assuming an efficient representation of $\F_p$, an algorithm performing $T$ arithmetic operations runs in time $T\cdot\poly(\log{p})$ in the RAM model.

For a matrix $M \in \F^{m\times n}$, and a subset of (the indices of) its rows $X\subseteq[m]$, we denote by $M_X$ the submatrix $M'\in\F^{\abs{X} \times n}$ of $M$ restricted to the rows with indices from~$X$.

\subsection{Basic probability}
We collect a few basic probability results that we will use.

\begin{lemma}[Markov's Inequality]\label{lem:Markov}
    Let $X$ be a non-negative random variable with finite expectation. Then for all $\a>0$,
    \[
    \Pr\left[\,X\geq \alpha \,\right] \leq \E[X] / \alpha \;.
    \]
\end{lemma}
\begin{lemma}[Chebyshev's Inequality]\label{lem:Chebyshev}
    Let $X$ be a random variable with finite variance $\Var[X]$ (and, thus, finite expectation $\E[X]$). Then for all $\delta>0$,
    \[
    \Pr\left[\,|X-\E[X]|\geq \delta\,\right] \leq \Var[X] / \delta^2 \;.
    \]
\end{lemma}

\begin{lemma}[Chernoff Bound]\label{lem:Chernoff}
Let $X_1, \dots, X_n \in \{0, 1\}$ be independent random variables.
Let $X = X_1 + \dots + X_n$ and $\mu = \E[X]$. For all $\delta \geq 0$, 
    \[\Pr[X \geq (1+\delta) \mu] \leq e^{-\frac{\delta^2}{(2+\delta)}\mu}\;,\]
    and
    \[
        \Pr[X \leq (1-\delta) \mu] \leq e^{-\frac{\delta^2}{2}\mu}
    \; .
    \]
\end{lemma}

\subsection{Worst-case to worst-case reductions}
\label{sec:wc-to-wc-prelims}

We write $\F\langle X_1,\ldots, X_\ell \rangle$ for the set of all non-commutative polynomials in matrix variables over the field $\F$. We write $\F\langle X_1, \ldots, X_\ell, \cdot^T \rangle$ for the set of all non-commutative polynomials in matrix variables \emph{and} their transposes $X_1,\ldots, X_\ell, X_1^T,\ldots, X_\ell^T$.  For example, $X_1 X_2^T X_1^2 - X_1^2 X_2^2 - 3X_3^T\in \F\langle X_1,\ldots, X_3, \cdot^T \rangle$ (for any field with $3 \in \F$). We assume that such polynomials $P \in \F\langle X_1, \ldots, X_\ell, \cdot^T \rangle$ are represented as lists of monomials, and we ignore bit-level considerations such as the time that it takes to parse such a list.

We show a reduction between the time complexities of computing different polynomials $P \in \F\langle X_1,\ldots, X_\ell, \cdot^T \rangle$ in the $n \times n$ matrices. Clearly if for given $A,B \in \F^{n \times n}$ we can compute $AB$ in time $T(n)$, then any polynomial of degree $d$ in $\ell$ matrices can be computed in time $O_{\ell,d}(T(n))$ as we can compute each monomial in time at most $O(d T(n))$ and the total number of monomials is upper bounded by $O(\ell^d)$. Below we show the reduction in the other direction.\footnote{This result seems to have first been claimed by~\cite{limUbiquityExponentMatrix2020} without a proof (and also without transposes). \cite{juComputationTensorFunctions2026} observed that~\cite{limUbiquityExponentMatrix2020} did not contain a proof, and wrote a very nice and simple reduction. Unfortunately, the reduction in \cite{juComputationTensorFunctions2026} fails for many polynomials $P$ because it assumes that if $P(X_1,\ldots, X_\ell)$ is a matrix polynomial with degree at least two, then $P(X_1,\ldots, X_1)$ is a univariate matrix polynomial of degree at least two. This fails. E.g., it is false for $P(X_1,X_2) = X_1 X_2 - X_2 X_1$ for which $P(X_1, X_1) = 0$.}

\begin{theorem}\label{thm:worst-case-reduction-polynomials}
    Let $P \in \F\langle X_1,\ldots, X_\ell, \cdot^T \rangle$ be a matrix polynomial of degree $d \geq 2$ with coefficients in some field $\F$.
    There exists a reduction from the problem of computing the product of two $n \times n$ matrices to computing $P \colon (\F^{n \times n})^\ell \to \F^{n \times n}$ that runs in time $O(\ell d^4 n^2)$ and makes $O(d^3)$ oracle queries to an algorithm computing $P$.

    In particular, if $P$ is computable in time $T(n)$, then computing the product of two $n \times n$ matrices can be done in time $O(d^3 T(n)+\ell d^4 n^2)$.
\end{theorem}

\begin{proof}
    Fix such a polynomial $P(X_1,X_2,\dots,X_\ell)$ that can be computed in time $T(n)$ in the worst case.
    Suppose first that one of the monomials of degree $d$ has no repeated coordinates, i.e., it is of the form $c \cdot M_{1} \cdots M_d$ where $M_j \in \{X_{i_j}, X_{i_j}^T\}$ for some $i_1, i_2,\ldots, i_{d}$ all distinct.
    By renaming the coordinates, dividing by $c$, and possibly taking transposes, we may assume for simplicity that the monomial is $X_1 X_2 \cdots X_d$.
    
    We show below how given two matrices $A,B \in \F^{n \times n}$ we can compute $AB$ in time $O_{\ell,d}(T(n))$. Partition the matrices $A$ and $B$ into $(d+1) \times (d+1)$ blocks. (We assume for simplicity that $n$ is divisible by $d+1$, as otherwise, we can temporarily replace the last $\leq d$ rows and columns of $A$ and $B$ with zeros, solve the problem for the remaining submatrices, and separately compute the last $\leq d$ rows and columns of $AB$ in $O(dn^2)$ time.)
\begin{equation*}\label{eq:ab-block-decomposition}
    A = 
    \begin{bmatrix}
        A_{1,1} & A_{1,2} & \dots & A_{1,d+1} \\
        A_{2,1} & A_{2,2} & \dots & A_{2,d+1} \\
         \vdots  & \vdots  & \ddots  & \vdots \\
        A_{d+1,1} & A_{d+1,2} & \dots & A_{d+1,d+1}
    \end{bmatrix}
    \quad
    B = 
    \begin{bmatrix}
        B_{1,1} & B_{1,2} & \dots & B_{1,d+1} \\
        B_{2,1} & B_{2,2} & \dots & B_{2,d+1} \\
         \vdots  & \vdots  & \ddots  & \vdots \\
        B_{d+1,1} & B_{d+1,2} & \dots & B_{d+1,d+1}
    \end{bmatrix}
\end{equation*}

Each of the $X_i$'s is a $(d+1) \times (d+1)$ block matrix that is zero almost everywhere except for one non-zero block. 
Specifically, we define the inputs in $P$ as
\begin{itemize}
    \item $X_1[1,2] = A_{i,j}$
    \item $X_2[2,3] = B_{j,k}$
    \item $X_r[r,r+1] = I_{n/(d+1)}$ for all $3 \leq r \leq d$.
\end{itemize}
That is,
\begin{equation*}\label{eq:polynomial-input-blocks}
    X_1 = 
    \begin{bmatrix}
        0 & A_{i,j} & 0 & 0 & \dots & 0 \\
        0 & 0 & 0 & 0 & \dots & 0 \\
        0 & 0 & 0 & 0 & \dots & 0 \\
         \vdots & \vdots & \vdots & \vdots  & \ddots & \vdots \\
        0 & 0 & 0 & 0 & \dots & 0 \\
    \end{bmatrix}
    \quad
    X_2 = 
    \begin{bmatrix}
        0 & 0 & 0 & 0 & \dots & 0 \\
        0 & 0 & B_{j,k} & 0 & \dots & 0 \\
        0 & 0 & 0 & 0 & \dots & 0 \\
         \vdots & \vdots & \vdots & \vdots  & \ddots & \vdots \\
        0 & 0 & 0 & 0 & \dots & 0 \\
    \end{bmatrix}
    \quad
    X_3 = 
    \begin{bmatrix}
        0 & 0 & 0 & 0 & \dots & 0 \\
        0 & 0 & 0 & 0 & \dots & 0 \\
        0 & 0 & 0 & I_{n/(d+1)} & \dots & 0 \\
         \vdots & \vdots & \vdots & \vdots  & \ddots & \vdots \\
        0 & 0 & 0 & 0 & \dots & 0 \\
    \end{bmatrix}
    \cdots
\end{equation*}

All other variables are set to the all-zero matrices.

It is straightforward to verify that
\begin{equation*}\label{eq:polynomial-product-blocks}
    X_1 \cdots X_d
    =
    \begin{bmatrix}
        0 & 0 & 0 & \dots & A_{i,j}B_{j,k} \\
        0 & 0 & 0 & \dots & 0 \\
        0 & 0 & 0 & \dots & 0 \\
         \vdots  & \vdots & \vdots  & \ddots & \vdots \\
        0 & 0 & 0 & \dots & 0 \\
    \end{bmatrix},
\end{equation*}
and furthermore, all other monomials will be zero in the top-right block. Indeed, note that $X_i X_j = 0$ unless $j = i+1$ and $X_i X_j^T = X_i^T X_j = 0$ for all $i \neq j$. So the only (non-constant) monomials that do not evaluate to zero are monomials of the form $Y_1 \cdots Y_k$ where for each $i$ we have $(Y_i, Y_{i+1}) \in \{(X_j, X_{j+1}), (X_{j+1}^T,X_{j}^T), (X_j, X_j^T), (X_j^T, X_j)\}$. Such monomials have at most one non-zero block, which is in the position $(a,b)$ where $b-a$ is the total number of untransposed factors minus the number of transposed factors (which is trivial to see by induction). In particular, the top-right corner is non-zero only if the degree is $d$ and $Y_i = X_i$ for all $i$. Therefore, for $i,j,k$ we can compute each $A_{i,j} B_{j,k}$ using one oracle call to $P$, and hence we can compute $AB$ in time $O(\ell d^3 n^2)$ plus $O(d^3)$ calls to $P$.

This completes the reduction for polynomials $P$ that have a monomial with no repeated coordinates.

\medskip

In order to get rid of the assumption that $P$ has a monomial with no repeated coordinates, given a polynomial $P \colon (\F^{n \times n})^\ell \to \F^{n \times n}$ we define the polynomial $Q \colon (\F^{n \times n})^{\ell \cdot d} \to \F^{n \times n}$ such that
  \begin{inparaenum}[(i)]
  \item $Q$ is computable using one oracle call to $P$ in time $O(\ell d \cdot n^2)$,
  and
  \item $Q$ has a monomial with no repeated coordinates that is computable from the representation of $P$ in $O_{\ell,d}(1)$ operations.
\end{inparaenum}
Specifically, we define
\begin{equation*}
    Q(X_1^1,X_1^2,\dots,X_1^d; \ X_2^1,X_2^2,\dots,X_2^d \ ;\dots; \ X_\ell^1,\dots,X_\ell^d) = P(\sum_{j=1}^d X_1^j,\dots,\sum_{j=1}^d X_\ell^j).
\end{equation*}
It is clear that $Q$ is computable in time $O(\ell d n^2)$ plus one oracle call to $P$.

In order to show that $Q$ has a monomial with no repeated coordinates, consider some monomial of $P$, say $X_{i_1}X_{i_2} \cdots X_{i_d}$.
In $Q$ it corresponds to the product $(\sum_{j=1}^d X_{i_1}^j)(\sum_{j=1}^d X_{i_2}^j) \cdots (\sum_{j=1}^d X_{i_d}^j)$. Opening up the product, one of the terms will be $X_{i_1}^1 \cdot X_{i_2}^2 \cdots X_{i_d}^d$ whose coordinates are all distinct. Note that there will be no cancellations with other product terms as each monomial of $P$ induces distinct monomials in $Q$. The number of variables in $Q$ is $\ell \cdot d$, and so, the running time is $O(\ell d^4 n^2)$ plus the $O(d^3)$ oracle calls to $Q$, each corresponding to one oracle call to $P$.

This completes the proof of \cref{thm:worst-case-reduction-polynomials}.
\end{proof}

\subsection{Matrix multiplication and matrix polynomials}

 Here, we show a simple generalization of Freivalds' algorithm~\cite{freivalds1977probabilistic}. In particular, recall that Freivalds' algorithm shows a simple way to verify that a matrix $C$ happens to be the product of two matrices $A$ and $B$. Here, we observe that we can more generally verify that $C = P(A_1,\ldots, A_\ell)$ for some matrix polynomial $P$.

\begin{theorem}[Generalization of Freivalds' Algorithm~\cite{freivalds1977probabilistic}]\label{thm:Freivald_for_polynomials}
Fix a finite field $\F$.
There exists a randomized algorithm $R$ that takes as input a polynomial $P \in \F\langle X_1,\ldots, X_\ell,\cdot^T \rangle$ with degree $d$ and $s$ monomials, a positive integer $k$, and matrices $\vec{A} := (A_1,\ldots, A_\ell) \in (\F^{n \times n})^\ell$ and $C \in \F^{n \times n}$, runs in $O(k sd n^2)$ time, and satisfies the following correctness and soundness requirements for all positive integers $k$, $\vec{A}  \in (\F^{n \times n})^\ell, C\in\mathbb \F^{n\times n}$.
\begin{itemize}
    \item (Correctness.) If \(P(\vec{A})=C\), then
    $$
  \Pr[R(P,k,\vec{A},C)=\mathrm{YES}]=1.
  $$
  \item (Soundness.) If $P(\vec{A})\neq C$, then $$
  \Pr[R(P,k,\vec{A},C)=\mathrm{NO}]
  \ge1-|\F|^{-k}.
  $$
\end{itemize}
\end{theorem}
\begin{proof}
The algorithm is similar to Freivalds' Algorithm, which works in the special case of matrix multiplication when $P(X_1, X_2) = X_1 X_2$~\cite{freivalds1977probabilistic}. In particular, on input $P$, $k$, $\vec{A}$, and $C$, the algorithm $R$ behaves as follows. It samples $\vec{z}_1,\ldots, \vec{z}_k \sim \F^n$. For each $i$, it computes $P(\vec{A})\vec{z}_i - C \vec{z}_i$ using at most $sd+1$ matrix-vector multiplications (by computing, e.g., $A_{j_1} A_{j_2}\cdots A_{j_d} \vec{z}_i$ as $A_{j_1} (A_{j_2}(\cdots (A_{j_d} \vec{z}_i) \cdots) )$).

The algorithm returns \(\mathrm{YES}\) if all of these values are $\vec0$, and \(\mathrm{NO}\) otherwise.

Clearly, the running time of each check is $O(n^2 sd)$, and the total running time is therefore $O(k n^2 sd)$.
Furthermore, notice that if \(P(\mathbf A)=C\), then every check passes, so correctness holds. 

To prove soundness, suppose that $P(\vec{A}) \neq C$. Then, let
$
D:=P(\mathbf A)-C\neq0
$. It suffices to show that
\[
    \Pr_{\vec{z} \sim \F^n}[D\vec{z} = \vec0] \leq \frac{1}{|\F|}
    \; .
\]
Indeed, let $i,j$ be such that $D_{i,j} \neq 0$.
After fixing all coordinates of \(\vec{z}\) except \(z_j\), the equation
$$
(D\vec{z})_i=D_{ij}z_j+\sum_{h\neq j}D_{ih}z_h=0
$$
holds for  exactly one choice of $z_j\in\F$. Hence,
$$
\Pr_{\vec{z} \sim \F^n}[D\vec{z}=\vec{0}] \leq \frac{1}{|\F|} \; ,
$$
as needed.
\end{proof}

We will use the following result by Williams~\cite{williamsFasterAllPairsShortest2018} that shows that for a sufficiently small constant $\beta>0$, an $n\times n^\beta$ matrix can be multiplied by an $n^\beta\times n$ matrix in $\widetilde{O}(n^2)$ time. (For much larger values of $\beta$, such products can be computed in $n^{2+o(1)}$ time~\cite{VXXZ24}).
\begin{theorem}[{\cite[Lemma C.1]{williamsFasterAllPairsShortest2018}}]\label{thm:rectangular-matrix-multiplication}
    For all $\beta\leq0.172$, and matrices $A\in\F^{n\times n}$, $B\in\F^{n\times n^\beta}$, $C\in\F^{n^\beta\times n}$, the products $AB$, $BC$, and $CA$ can be computed using $\widetilde{O}(n^2)$ arithmetic operations over~$\F$ for any field $\F$.
\end{theorem}

We will also need the following simple but technical lemma. 

\begin{lemma}
    \label{lem:low_rank_error_term_computation_before_transposes}
    For any field $\F$, there is an algorithm that takes as input a non-commutative polynomial $P \in \F\langle X_1,\ldots, X_\ell \rangle$ consisting of $s$ monomials each with degree at most $d$, matrices $\mathbf{A} := (A_1,\ldots, A_\ell) \in (\F^{n \times n})^\ell$, $\vec{U} := (U_1,\ldots, U_\ell) \in (\F^{n \times r})^\ell$, and  $\vec{V} := (V_1,\ldots, V_\ell) \in (\F^{n \times r})^\ell$ and outputs
    \[
        \Delta_P(\vec{A}, \vec{U}, \vec{V}) := P(A_1 + U_1 V_1^T, \ldots, A_\ell + U_\ell V_\ell^T) - P(A_1,\ldots, A_\ell)
    \]
    in time $O(r n^2 sd 2^d )$.
\end{lemma}
\begin{proof}
    The key (simple) observation is that we can compute a product of the form $M_1 \cdots M_{k} U_i V_i^T M_{k+1} \cdots M_{d-1}$ for $M_i \in \F^{n \times n}$ in time $O(rn^2 d)$. Indeed, this follows by noting that such a product can be written as 
    \[M_1 (M_2 (M_3 \cdots (M_{k-1}(M_k U_i)) \cdots )) (( \cdots ((V_i^T M_{k+1})M_{k+2}) \cdots M_{d-3}) M_{d-2}) M_{d-1}
    \; ,
    \]
    where each of the $d$ products in this expression is either a product of an $n \times n$ matrix with an $n \times r$ matrix or a product of an $r \times n$ matrix with an $n \times n$ matrix. Each such product can trivially be computed in time $O(r n^2)$.

    To see how to apply this in our use case, first notice that it suffices to consider the case when $P$ is a monomial of the form $Y_1\cdots Y_d$ where $Y_i \in \{X_1,\ldots, X_\ell\}$. Then, notice that 
    \[  
        \Delta_P(\vec{A}, \vec{U},\vec{V}) =  (Y_1 + B_1) \cdots (Y_d + B_d)- Y_1 \cdots Y_d 
        \; ,
    \]
    where $B_i \in \{U_1 V_1^T,\ldots, U_\ell V_\ell^T\}$. Expanding out the product, we see that the monomial $Y_1\cdots Y_d$ cancels out, and we are left with $2^d-1$ monomials, each with at least one $B_i$ term. So, each monomial is of the form $M_1\cdots M_k U_i V_i^T M_{k+1}\cdots M_{d-1}$ for some $i$ and $M_j \in \{A_1,\ldots, A_\ell, U_1 V_1^T,\ldots, U_\ell V_\ell^T \}$. The result follows.
\end{proof}

In our direct applications, we will need a slightly different version of the above. The difference between the below corollary and \cref{lem:low_rank_error_term_computation_before_transposes} is simply that we allow transposes and that we take $\vec{U} = (U,\ldots,U)$ for a fixed $U \in \F^{n \times r}$, which is convenient for our application.

\begin{corollary}
    \label{cor:low_rank_error_term_exactly_what_we_need-2}
    For any field $\F$, there is an algorithm that takes as input a polynomial $P \in \F\langle X_1,\ldots, X_\ell, \cdot^T \rangle$ consisting of $s$ monomials each with degree at most $d$, matrices 
    $\vec{A} := (A_1,\ldots, A_\ell) \in (\F^{n \times n})^\ell$, $U \in \F^{n \times r}$, and  $\vec{V} := (V_1,\ldots, V_\ell) \in (\F^{n \times r})^\ell$ and outputs
    \[
        \Delta_P(\vec{A}, U, \vec{V}) := P(\vec{A} + U \vec{V}^T) - P(\vec{A}) = P(A_1 + U V_1^T, \ldots, A_\ell + U V_\ell^T) - P(A_1,\ldots, A_\ell)
    \]
    in time $O(r n^2sd 2^d)$.
\end{corollary}
\begin{proof}
    Let $P' \in \F\langle X_1,\ldots, X_{2\ell} \rangle$ be such that $P'(X_1,\ldots, X_\ell, X_{1}^T,\ldots, X_\ell^T) = P(X_1,\ldots, X_\ell)$. Then, the result is immediate from running the algorithm from \cref{lem:low_rank_error_term_computation_before_transposes} on input $P'$, $(A_1,\ldots, A_\ell, A_1^T,\ldots, A_\ell^T)$, $(U,\ldots, U, V_1,\ldots, V_\ell)$, and $(V_1,\ldots, V_\ell, U,\ldots, U)$.
\end{proof}

\subsection{A worst-case to \texorpdfstring{($1-\epsilon$)-}{(1-e)-}average-case reduction for (matrix) polynomials}
\label{sec:wc-to-sac-prelims}

In this section, we show a worst-case to average-case reduction for computing $P \in \F\langle X_1,\ldots, X_\ell, \cdot^T \rangle$ (and $\Tr(P)$) that works in the special case when the success probability of the average-case algorithm is very large---larger than $1-2^{-d}$, where $d$ is the degree of $P$. (In the sequel, we will combine this simple reduction with much more sophisticated reductions that boost the success probability from an arbitrarily small $\alpha>0$.) The key idea is simply to observe that each of the entries of $P(A_1,\ldots, A_\ell) \in \F^{n \times n}$ is a polynomial of degree at most $d$ in the entries of $A_1,\ldots, A_\ell \in \F^{n \times n}$. 

With this observation, we obtain the desired worst-case to average-case reduction quite easily from the below identity for (normal everyday commutative) polynomials, which implies a similar worst-case to average-case reduction for families of (normal, everyday, commutative) polynomials. 
This identity and its application to worst-case to average-case reductions and closely related problems appears throughout the literature in the context of locally-correctable codes, e.g., in \cite{BlumLR90,AKKLR05}.

\begin{fact}\label{fact: evaluation of multioutput polynomials over all points is zero}
    For any field $\F$, any (commutative) polynomial $f \in \F[x_1,\ldots, x_\ell]$ with degree at most $d$, and any $\vec{x}, \vec{a}_1,\ldots, \vec{a}_{d+1} \in \F^\ell$,
   \begin{align*}
       \sum_{S \subseteq [d+1]}(-1)^{|S|}f\bigg(\vec{x}+\sum_{i \in S}\vec{a}_i\bigg)=0
       \; .
   \end{align*}
\end{fact}

From this, we immediately derive the following worst-case to average-case reduction for any function $f : \F^\ell \to \F^m$ where each coordinate of $f(\vec{x})$ is a degree-$d$ polynomial in the entries of $\vec{x}$.

\begin{lemma}\label{lemma:WC-to-SAC-polynomials-2}
    Fix a function $f : \F^\ell \to \F^m$, where each entry of $f$ is a polynomial of degree at most $d$ over a finite field $\F$.
    There is a randomized oracle algorithm $\mathcal{B}$ that takes as input a vector $\vec{x} \in \F^\ell$ and a degree bound $d$, and behaves as follows. $\B$ runs in time $O(2^d (m+\ell))$ and makes $2^{d+1}-1$ queries to a (possibly randomized) oracle $\mathcal{C} : \F^\ell \to \F^{m}$ such that if
    \[
        \Pr_{\vec{a} \sim \F^\ell}[\mathcal{C}(\vec{a}) = f(\vec{a})] \geq 1-2^{-d}/10
        \; ,
    \]
   then for \emph{any} $\vec{x} \in \F^\ell$, we have
    \[
        \Pr[\mathcal{B}(\vec{x}) = f(\vec{x})] \geq 2/3
        \; .
    \]
    \end{lemma}
    \begin{proof}
    On input $\vec{x} \in \F^\ell$, the algorithm $\mathcal{B}$ first samples $\vec{a}_1,\ldots, \vec{a}_{d+1} \sim (\F^\ell)^{d+1}$. Then, for every \emph{non-empty} $S \subseteq [d+1]$, it sets 
    \[
        \vec{y}_S \leftarrow \mathcal{C}( \vec{x}_S) \in \F^{m}
        \; ,
    \]
    where
    \[
        \vec{x}_S :=  \vec{x} + \sum_{i \in S} \vec{a}_i
        \; .
    \]
    Finally, the algorithm outputs
    \[
        \vec{y} := -\sum_{S \neq \varnothing} (-1)^{|S|} \vec{y}_S
        \; .
    \]

    It is immediate that the algorithm runs in the claimed time and makes the claimed number of oracle queries. In particular, computing all of the $\vec{x}_S \in \F^\ell$ takes time $O(2^d \ell)$, computing all of the $\vec{y}_S$ from the $\vec{x}_S$ takes $2^{d+1}-1$ oracle queries, and computing $\vec{y} \in \F^m$ from the $\vec{y}_S \in \F^m$ takes time $O(2^d m)$.

    To see that the algorithm is correct, first notice that the marginal distribution of $\vec{x}_S$ is uniform for each $S$. So, by assumption, we see that the probability that $\vec{y}_S = f(\vec{x}_S)$ is at least $1-2^{-d}/10$ for each $S$. So, by union bound, with probability at least $2/3$ we have that
    $\vec{y}_S = f(\vec{x}_S)$
    simultaneously for all non-empty $S \subseteq [d+1]$. Therefore, it suffices to show that 
    \[
         \sum_{S \neq \varnothing} (-1)^{|S|} f(\vec{x}_S) = -f(\vec{x})
        \; .
    \]

    Indeed, by applying \cref{fact: evaluation of multioutput polynomials over all points is zero} entry-wise, we have 
    \[
        \sum_{S \subseteq [d+1]} (-1)^{|S|} f(\vec{x}_S) = \vec{0}
        \; .
    \]
    Bringing the $S = \varnothing$ term to the other side gives the result.
\end{proof}
   
    The following corollary follows immediately by noting that for any matrix polynomial $P \in \F\langle X_1,\ldots, X_\ell, \cdot^T \rangle$ with degree $d$, the entries of $P(\vec{M})$ are (commutative) polynomials in the entries of $\vec{M}$ with degree at most $d$.
    
    \begin{corollary}
    \label{cor:WC-to-SAC-matrix-polynomials}
    Fix a polynomial $P \in \F\langle X_1,\ldots, X_\ell, \cdot^T \rangle$ of degree $d$ over a finite field $\F$.
    There is a randomized oracle algorithm $\mathcal{B}$ that takes as input matrices $\vec{M} := (M_1,\ldots, M_\ell) \in (\F^{n \times n})^\ell$ and behaves as follows. $\mathcal{B}$ runs in time $O(2^d \ell n^2)$ and makes $2^{d+1}-1$ oracle queries to (a possibly randomized oracle) $\mathcal{C}$ such that if
    \[
        \Pr_{\vec{A} \sim (\F^{n \times n})^\ell}[\mathcal{C}(\vec{A}) = P(\vec{A})] \geq 1-2^{-d}/10
        \; ,
    \]
    then for \emph{any} $\vec{M} \in (\F^{n \times n})^\ell$, we have
    \[
        \Pr[\mathcal{B}(\vec{M}) = P(\vec{M})] \geq 2/3
        \; .
    \]
\end{corollary}

The following analogous corollary applies for traces of matrix polynomials.

\begin{corollary}
    \label{cor:WC-to-SAC-matrix-trace-polynomials}
    Fix a polynomial $P \in \F\langle X_1,\ldots, X_\ell, \cdot^T \rangle$ of degree $d$ over a finite field $\F$.
    There is a randomized oracle algorithm $\mathcal{B}$ that takes as input matrices $\vec{M} := (M_1,\ldots, M_\ell) \in (\F^{n \times n})^\ell$ and behaves as follows. $\mathcal{B}$ runs in time $O(2^d \ell n^2)$ and makes $2^{d+1}-1$ oracle queries to (a possibly randomized oracle) $\mathcal{C}$ such that if
    \[
        \Pr_{\vec{A} \sim (\F^{n \times n})^\ell}[\mathcal{C}(\vec{A}) = \Tr(P(\vec{A}))] \geq 1-2^{-d}/10
        \; ,
    \]
    then for \emph{any} $\vec{M} \in (\F^{n \times n})^\ell$, we have
    \[
        \Pr[\mathcal{B}(\vec{M}) = \Tr(P(\vec{M}))] \geq 2/3
        \; .
    \]
\end{corollary}

\subsection{The Fourier transform}

For a function $f : \F_p^n \to \Complex$, we define its Fourier transform $\widehat{f} : \F_p^n \to \Complex$ as
\[
    \widehat{f}(w) := \sum_{x \in \F_p^n} f(x)\omega_p^{- \langle w, x \rangle}
    \; ,
\]
where $\omega_p := e^{2\pi i/p}$ is a $p$th root of unity. In particular, notice that $\widehat{f}(0) = \sum_{x \in \F_p^n} f(x)$.

We extend this definition to functions over matrices $f : \F_p^{n \times m} \to \Complex$ in the natural way by simply identifying $\F_p^{n \times m}$ with $\F_p^{n m}$. Specifically,
\[
    \widehat{f}(W) := \sum_{X \in \F_p^{n \times m}} f(X)\omega_p^{- \langle W, X \rangle}
    \; ,
\]
where for two matrices $W, X \in \F_p^{n \times m}$, we write $\langle W, X \rangle := \Tr(W^T X) = \sum_{i,j} W_{i,j} X_{i,j}$ for the Frobenius inner product (which is just the inner product induced by identifying $\F_p^{n \times m}$ with $\F_p^{nm}$). 

In particular, in the important special case when $f(X) \equiv 1/p^{nm}$ is the probability mass function of the uniform distribution on $\F_p^{n \times m}$, we have that $\widehat{f}(W) = 0$ if $W \neq 0$ and $\widehat{f}(0) = 1$.

The convolution theorem tells us that if $h(A) := \sum_{X \in \F_p^{n \times m}} f(A-X) g(X)$ for two functions $f, g : \F_p^{n \times m} \to \Complex$, then 
\[
    \widehat{h}(W) = \widehat{f}(W) \widehat{g}(W)
    \; .
\]
In particular, if $q(A) := \expect_{X \sim D}[f(A-X)]$ for some probability distribution $D$, then
\begin{equation}
    \label{eq:convolution_theorem}
    \widehat{q}(W) = \widehat{f}(W) \widehat{\mu}(W)
    \; ,
\end{equation}
where $\mu(X) := \Pr_{Y \sim D}[Y = X]$ is the probability mass function of $D$.

Parseval's identity tells us that for any $f : \F_p^{n \times m} \to \Complex$,
\begin{equation*}
    \label{eq:parsevals}
    \expect_{W \sim \F_p^{n \times m}} [|\widehat{f}(W)|^2] = \sum_{X \in \F_p^{n \times m}} |f(X)|^2
    \; .
\end{equation*}
From this, we see that for any real-valued function $q : \F_p^{n \times m} \to \R$, we have
\begin{equation}
    \label{eq:variance_parsevals}
    \Var_{A \sim \F_p^{n \times m}}[q(A)] = p^{-2nm}  \sum_{W \neq 0} |\widehat{q}(W)|^2
    \; .
\end{equation}

\section{Low-rank shifts and applications}

\subsection{Low-rank shifts}
\label{sec:low-rank-shift-lemma-and-stuff}
In this section, we prove our key technical lemma and show how it allows us to get several worst-case to average-case reductions for problems in linear algebra. 

The key to the lemma is the following simple claim, which gives the Fourier transform of the distribution of $U V^T$ where $U, V \sim \F_p^{n \times r}$ (or, more generally, $U \sim \F_p^{n \times r}, V \sim \F_p^{m \times r}$).

\begin{claim}
    \label{claim:fourier_transform_of_low_rank_matrices}
    For a prime $p$, define $\mu : \F_p^{n \times m} \to [0,1]$ as 
    \[
        \mu(L) := \Pr_{U \sim \F_p^{n \times r}, V \sim \F_p^{m \times r}}[UV^T = L]
        \; .
    \]
    Then, for any $W \in \F_p^{n \times m}$, we have
    \[
        \widehat{\mu}(W) = p^{-r \rank(W)}
        \; .
    \]
    In particular, $|\widehat{\mu}(W)| \leq p^{-r}$ for all $W \neq 0$.
\end{claim}
\begin{proof}
    We have
    \begin{align*}
        \widehat{\mu}(W) 
            = \expect_{U \sim \F_p^{n \times r}, V \sim \F_p^{m \times r}}\big[\omega_p^{-\langle W, UV^T \rangle}\big]
            = \expect_{U \sim \F_p^{n \times r}, V \sim \F_p^{m \times r}}\big[\omega_p^{-\langle U^T W, V^T \rangle}\big]
            = \expect_{U \sim \F_p^{n \times r}}\big[\widehat{f}(U^T W)\big]
            \; ,
    \end{align*}
    where $f : \F_p^{r \times m} \to \Complex$ is simply the probability mass function of the uniform distribution $f(X) \equiv 1/p^{rm}$. Therefore, $\widehat{f}(W') = 0$ if $W ' \neq 0$ and $\widehat{f}(0) = 1$. So,
    \[
        \widehat{\mu}(W) = \expect_{U \sim \F_p^{n \times r}}\big[\widehat{f}(U^T W)\big] = \Pr_{U \sim \F_p^{n \times r}}[U^T W = 0] = p^{-r \rank(W)}
        \; ,
    \]
    as claimed,
    where we have used the fact that each row of $U^T$ is in the (left) kernel of $W$ with probability $p^{-\rank(W)}$ and that the rows are independent.
\end{proof}

From this, we derive the following technical lemma.
\begin{lemma}
    \label{lem:random-low-rank-shift-general}
    For any prime $p$, any function $f : \F_p^{n \times m} \to \R$, and any $\delta > 0$, we have
    \[
        \Pr_{A \sim \F_p^{n \times m}}\Big[ \abs{ \expect_{U \sim \F_p^{n \times r}, V \sim \F_p^{m \times r}} \big[ f(A + UV^T) \big]  - \alpha} \leq \delta  \Big] \geq 1-\frac{p^{-2r}\beta}{\delta^2}
        \; ,
    \]
    where $\alpha := \expect_{X \sim \F_p^{n \times m}}[f(X)]$ and $\beta := \expect_{X \sim \F_p^{n \times m}} [f(X)^2]$.

    In particular, the following hold.
    \begin{enumerate}
        \item If $f(X) \in [0,1]$ for all $X \in \F_p^{n \times m}$, then
    \[
    \Pr_{A \sim \F_p^{n \times m}}\Big[\expect_{U \sim \F_p^{n \times r}, V \sim \F_p^{m \times r}}\big[ f(A + UV^T) \big]  \geq \alpha/2  \Big] \geq 1-\frac{4p^{-2r}}{\alpha} \;.
    \]
    \label{item:alpha_version_thingy}
    \item \label{item:eps_version_thingy} If $f(X) \in [0,1]$ for all $X \in \F_p^{n \times m}$
    and if $\alpha \geq 1/2 + \eps$ for some $\eps > 0$ then
    \[
    \Pr_{A \sim \F_p^{n \times m}}\Big[\expect_{U \sim \F_p^{n \times r}, V \sim \F_p^{m \times r}}\big[ f(A + UV^T) \big]  \geq 1/2 + \eps/2 \Big] \geq 1-\frac{4p^{-2r}}{\eps^2} \;.
    \]
    \end{enumerate}
\end{lemma}
\begin{proof}
    For $A \in \F_p^{n \times m}$, let 
    \[
        q(A) := \expect_{U \sim \F_p^{n \times r}, V \sim \F_p^{m \times r}}\big[ f(A + UV^T) \big] = \expect_{U \sim \F_p^{n \times r}, V \sim \F_p^{m \times r}}\big[ f(A - UV^T) \big]
        \; ,
    \]
    where the last equality uses the fact that the distribution of $U V^T$ is symmetric.
    Notice that we trivially have
    \[
        \expect_{A \sim \F_p^{n \times m}}[q(A)] = \alpha
        \; .
    \]
    So, we wish to show that $q(A)$ is concentrated around its mean when $A \sim \F_p^{n \times m}$. 
    
    To that end, notice that by the convolution theorem (\cref{eq:convolution_theorem}), we have that
    \[
        \widehat{q}(W) = \widehat{f}(W) \widehat{\mu}(W)
        \; ,
    \]
    where $\mu$ is defined as in \cref{claim:fourier_transform_of_low_rank_matrices}, and in particular $|\widehat{\mu}(W)| \leq p^{-r}$ for $W \neq 0$.
    Applying the version of Parseval's identity in \cref{eq:variance_parsevals}, we have that 

    \begin{align*}
        \Var_{A \sim \F_p^{n \times m}}[q(A)] 
            &= p^{-2nm}\sum_{W \neq 0} |\widehat{q}(W)|^2\\
            &= p^{-2nm}\sum_{W \neq 0} |\widehat{\mu}(W)|^2 |\widehat{f}(W)|^2\\
            &\leq p^{-2r-2nm}\sum_{W \in \F_p^{n\times m}} |\widehat{f}(W)|^2\\
            &= p^{-2r} \beta
            \; ,
    \end{align*}
    where the inequality uses \cref{claim:fourier_transform_of_low_rank_matrices}, and in the last step we have applied Parseval's identity again. The result then follows by Chebyshev's inequality (\cref{lem:Chebyshev}).

    For the ``in particular'' part, note that if $f(X) \in [0,1]$ for all $X$, then $\beta \leq \alpha \leq 1$. Then, \cref{item:alpha_version_thingy} follows by plugging in $\delta = \alpha/2$ and \cref{item:eps_version_thingy} is obtained by letting $\delta = \eps/2$.
\end{proof}

We will make extensive use of the following immediate corollary of \cref{lem:random-low-rank-shift-general}.  Intuitively, this corollary says the following. Let $g$ be some function on the space of matrices that we want to compute, e.g., the matrix inverse $g(X) = X^{-1}$ or the determinant $g(X) = \det(X)$ or matrix multiplication $g(M_1, M_2) = M_1 M_2$. And, suppose that $\mathcal{D}$ correctly computes $g(X)$ on uniformly random input matrices $X$ with probability $\alpha$, where the probability is over $X$ and the randomness of $\mathcal{D}$. Then, for almost all matrices $A$, if we give $\mathcal{D}$ the input $A+L$, where $L := UV^T$ is a low-rank matrix sampled appropriately, then $\mathcal{D}$ will output $g(A+L)$ with probability at least $\alpha/2$.\footnote{One can be more general and consider arbitrary search problems here. In other words, one can allow for a set $S_X$ of correct outputs. But, all of the problems that interest us are function problems that have a single correct answer given by $g(X)$ for some function $g$.} Roughly speaking, in our applications, we will be able to use the ability to compute $g(A+L)$ together with the low-rank decomposition $L = UV^T$ to compute $g(A)$. After running this $O(1/\alpha)$ times together with some verification procedure to determine when we have found the correct answer, this will allow us to  ``boost'' an algorithm that succeeds on an $\alpha$ fraction of all $A$ to one that succeeds on a very large fraction of all $A$. We also give a version of the result that maintains probability larger than $1/2$ when the success probability of the initial algorithm $\mathcal{D}$ is larger than $1/2$.

\begin{corollary}
    \label{cor:random-low-rank-shift-algorithmic-version}
    For any prime $p$, any (possibly randomized) algorithm $\mathcal{D} : \F_p^{n \times m} \to R$, and any function $g : \F_p^{n \times m} \to R$, we have 
    \[
        \Pr_{A \sim \F_p^{n \times m}}\Big[\Pr_{U \sim \F_p^{n \times r}, V \sim \F_p^{m \times r}}\big[ \mathcal{D}(A + UV^T) = g(A+UV^T) \big]  \geq \alpha/2  \Big] \geq 1-4p^{-2r}/\alpha \;,
    \]
    where 
    \[
        \alpha := \Pr_{X \sim \F_p^{n \times m}}[\mathcal{D}(X) = g(X)]
        \; .
    \]

    Furthermore, if $\alpha \geq 1/2 + \eps$ for some $\eps > 0$, then
    \[
        \Pr_{A \sim \F_p^{n \times m}}\Big[\Pr_{U \sim \F_p^{n \times r}, V \sim \F_p^{m \times r}}\big[ \mathcal{D}(A + UV^T) = g(A+UV^T) \big]  \geq 1/2 + \eps/2  \Big] \geq 1-4p^{-2r}/\eps^2 \;.
    \]
\end{corollary}
\begin{proof}
    Let
    \[
        f(X) := \Pr[\mathcal{D}(X) = g(X)]
        \; ,
    \]
    where the probability is over the randomness of $\mathcal{D}$. The result is then exactly the ``in particular'' part of \cref{lem:random-low-rank-shift-general}.
\end{proof}

\subsection{Low-degree matrix polynomials}\label{section:Low-degree matrix polynomials}

Recall that we write $\F_p\langle X_1,\ldots, X_\ell,\cdot^T\rangle$ for the set of all (non-commutative) polynomials in matrices $X_1,\ldots, X_\ell$ and their transposes $X_1^T,\ldots, X_\ell^T$. In this section, we will show a worst-case to average-case reduction for the problem of computing any such polynomial $P \in \F_p\langle X_1,\ldots, X_\ell,\cdot^T\rangle$. That is, we show that an efficient algorithm that computes $P(A_1,\ldots, A_\ell)$ with not-too-small probability for uniformly random $A_i$ implies a similarly efficient algorithm that computes $P(M_1,\ldots, M_\ell)$ for any matrices $M_i$. As special cases, we obtain worst-case to average-case reductions for matrix multiplication $M_1 M_2$ and matrix squaring $M_1^2$, as well as problems like computing the Gram matrix $M_1^T M_1$, the commutator $M_1 M_2 - M_2 M_1$, the self-commutator $M_1^T M_1 - M_1 M_1^T$, etc.

\begin{theorem}
    \label{thm:wc-ac-for-matrix-polynomials}
    For any prime $p$ and polynomial $P \in \F_p\langle X_1,\ldots, X_\ell, \cdot^T \rangle$ with degree $d \geq 2$ and $s$ monomials, there is a randomized oracle algorithm $\mathcal{B}$ that takes as input matrices $\vec{M} := (M_1,\ldots, M_\ell) \in (\F_p^{n \times n})^\ell$ and a success probability lower bound $\alpha \in (0,1/2]$ and behaves as follows. $\mathcal{B}$ runs in time $\poly(\ell, s, d) 2^{2d} n^2\log(1/\alpha)/\alpha = O_{\ell ,d}(n^2\log(1/\alpha)/\alpha)$ and makes $O(d 2^d/\alpha) = O_d(1/\alpha)$ oracle queries to (a possibly randomized oracle) $\mathcal{D} : (\F_p^{n \times n})^\ell \to \F_p^{n \times n}$ such that if 
    \[
        \Pr_{\vec{A} \sim (\F_p^{n \times n})^\ell}[\mathcal{D}(\vec{A}) = P(\vec{A})] \geq \alpha
        \; ,
    \]
     then for \emph{any} $\vec{M} := (M_1,\ldots, M_\ell) \in (\F_p^{n \times n})^\ell$, 
    \[
        \Pr[\mathcal{B}(\vec{M},\alpha) = P(\vec{M})] \geq 2/3
        \; .
    \]
    
\end{theorem}

To prove \cref{thm:wc-ac-for-matrix-polynomials}, we first show a reduction from the problem of computing $P$ with high probability to the problem of computing $P$ with some small probability $\alpha$. For reasonable parameters, the running time of this algorithm is dominated by $O(d/\alpha)$ oracle calls to the low-success-probability oracle, where $d$ is the degree of $P$. 

The reduction itself is presented in \cref{alg:ac-ac-polynomials} as $\mathcal{C}$, and its analysis is presented in \cref{thm:sac-to-ac-for-polynomials}. In particular, the reduction merely instantiates the ideas that we discussed in the introduction. We note that the reduction and its analysis as presented have some rather arbitrary parameter choices. Specifically, we set parameters so that the reduction succeeds with probability a bit better than $1-2^{-d}$, which is simply because our worst-case to average-case reduction in \cref{cor:WC-to-SAC-matrix-polynomials} requires such a success probability.

\begin{theorem}
    \label{thm:sac-to-ac-for-polynomials}
    For any prime $p$ and polynomial $P \in \F_p\langle X_1,\ldots, X_\ell, \cdot^T \rangle$ with degree $d \geq 2$ and $s$ monomials, there is a randomized oracle algorithm $\mathcal{C}$ that takes as input matrices $\vec{A} := (A_1,\ldots, A_\ell) \sim (\F_p^{n \times n})^\ell$ and a success probability lower bound $\alpha \in (0,1/2]$ and behaves as follows. $\mathcal{C}$ runs in time $\poly(\ell, s,d) \cdot 2^d n^2 \log(1/\alpha)/\alpha$ and makes $O(d/\alpha)$ oracle queries to (a possibly randomized oracle) $\mathcal{D} : (\F_p^{n \times n})^\ell \to \F_p^{n \times n}$ such that if 
    \[
        \Pr_{\vec{A} \sim (\F_p^{n \times n})^\ell}[\mathcal{D}(\vec{A}) = P(\vec{A})] \geq \alpha
        \; ,
    \]
     then 
    \[
        \Pr_{\vec{A} \sim (\F_p^{n \times n})^\ell}[\mathcal{C}(\vec{A},\alpha) = P(\vec{A})] \geq 1-2^{-d}/10
        \; .
    \]
    
\end{theorem}
\begin{proof}
    The oracle algorithm $\mathcal{C}$ is presented in \cref{alg:ac-ac-polynomials}.

\begin{algorithm}[H]
\caption{$\mathcal{C} : (\F_p^{n \times n})^\ell \to \F_p^{n \times n}$, average-case amplification for matrix polynomials\label{alg:ac-ac-polynomials}}
\begin{algorithmic}[1]
    \Setup A prime $p$ and polynomial $P \in \F_p\langle X_1, \ldots, X_\ell, \cdot^T \rangle$ with degree $d \geq 2$, and oracle access to an algorithm $\mathcal{D} : (\F_p^{n \times n})^\ell \to \F_p^{n \times n}$ (which is meant to compute $P$ with success probability $\alpha$).
    \Require A list of matrices $\mathbf{A}:=(A_1,\ldots,A_\ell) \in (\F_p^{n \times n})^\ell$ and $\alpha \in (0,1/2]$.
    \Ensure A candidate for $P(\mathbf{A})$, or $\bot$.

    \For{$i = 1,\ldots, \ceil{10 d/\alpha}$}
        \State Sample $U\sim\F_p^{n\times r}$ and $\vec{V} := (V_1,\ldots,V_\ell) \sim (\F_p^{n \times r})^\ell,
        $ where $r := \ceil{10 d \log(1/\alpha)}$. \label{line:polynomial-ac-to-ac-sampling}

        \State Compute
        $\widetilde{\mathbf A} := \mathbf{A} + U \mathbf{V}^T = (A_1 + UV_1^T,\ldots,A_\ell + UV_\ell^T)$.
         
        \label{line:polynomial-ac-to-ac-low-rank-shift}

        \State Compute
        $\Delta := \Delta_P(\mathbf A;U,\mathbf V) :=P(\widetilde{\mathbf A})-P(\mathbf A)$ as in \cref{cor:low_rank_error_term_exactly_what_we_need-2}. \label{line:polynomial-ac-to-ac-Delta}

        \State Compute
        $M :=\mathcal{D}(\widetilde{\mathbf A})
        - \Delta$. \label{line:polynomial-ac-to-ac-C}

        \State Test if
        $M=P(\mathbf A)$ using Freivalds' algorithm from \cref{thm:Freivald_for_polynomials}  with $k := \ceil{20d\log_p(d/\alpha)}$. \label{line:polynomial-ac-to-ac-freivald}
        \If{the test accepts}
            \State \Return $M$
        \EndIf
    \EndFor

    \State \Return $\bot$
\end{algorithmic}
\end{algorithm}

    Clearly the number of oracle calls made by $\mathcal{C}$ is $O(d/\alpha)$. We must show that the running time of $\mathcal{C}$ is $\poly(\ell, s,d) \cdot 2^d n^2 \log(1/\alpha)/\alpha$. Since the for loop runs $O(d/\alpha)$ times, it suffices to show that the running time of each step inside the for loop is bounded by $\poly(\ell, d,s) \cdot 2^d n^2 \log(1/\alpha) = \poly(\ell,s,d) 2^d n^2 r$. Indeed, this is immediate from what we have already proven about the relevant subprocedures.
    
    In more detail, sampling the matrices $U$ and $\vec{V}$ in \lineref{line:polynomial-ac-to-ac-sampling} trivially takes time $O(n(\ell+1)r)$. Computing $\widetilde{\vec{A}}$ in \lineref{line:polynomial-ac-to-ac-low-rank-shift} takes time $O(rn^2 \ell)$. Computing $\Delta$ in \lineref{line:polynomial-ac-to-ac-Delta} takes time  $O(rn^2 s d 2^d)$ by \cref{cor:low_rank_error_term_exactly_what_we_need-2}. Computing $M$ in \lineref{line:polynomial-ac-to-ac-C} trivially takes time $O(n^2)$ (plus an oracle call, which we have already accounted for). And, Freivalds' test in \lineref{line:polynomial-ac-to-ac-freivald} takes time $O(kn^2 sd ) = O(n^2 sd^2  \log(d/\alpha))$ by \cref{thm:Freivald_for_polynomials}.

    It remains to show that the resulting algorithm $\mathcal{C}$ succeeds with probability $1-2^{-d}/10$, provided that the oracle $\mathcal{D}$ succeeds with probability at least $\alpha$ as in the theorem statement.
    
    First, notice that by the soundness of the algorithm in \cref{thm:Freivald_for_polynomials}, if $M \neq P(\vec{A})$, then the test in \lineref{line:polynomial-ac-to-ac-freivald} will (correctly) fail except with probability at most $p^{-k} \leq (\alpha/d)^{20d}$. By union bound, the probability that we output $M \neq P(\vec{A})$ in \emph{any} iteration is at most $\ceil{10d/\alpha} (\alpha/d)^{20d} < 2^{-d}/200$. On the other hand, by the correctness of the algorithm in \cref{thm:Freivald_for_polynomials}, if $M = P(\vec{A})$ in any iteration, then the algorithm will output $M$ (with probability $1$).

    So, to prove correctness, it suffices to argue that in at least one iteration of the for loop we will have $M = P(\vec{A})$, except with probability at most $2^{-d}/15$, where the probability is over the choice of $\vec{A}$, $U,\vec{V}$, and the randomness of $\mathcal{D}$. Indeed, notice that $M = P(\vec{A})$ if (and only if) $\mathcal{D}(\widetilde{\vec{A}}) = P(\widetilde{\vec{A}})$. So, it suffices to show that $\mathcal{D}(\widetilde{\vec{A}}) = P(\widetilde{\vec{A}})$ in at least one iteration of the for loop with the desired probability.

    To that end, let 
    \[
        \mathsf{GOOD} := \left\{ \vec{A} \in (\F_p^{n \times n})^\ell \ : \ \Pr_{U \sim \F_p^{n \times r}, \vec{V} \sim (\F_p^{n \times r})^\ell}[\mathcal{D}(\vec{A} + U\vec{V}^T) = P(\vec{A} + U\vec{V}^T)] \geq \alpha/2 \right\}
        \; .
    \]
    By \cref{cor:random-low-rank-shift-algorithmic-version}, we see that 
    \[
    \Pr_{\vec{A} \sim (\F_p^{n \times n})^\ell}[\vec{A} \notin \mathsf{GOOD}] \leq 4p^{-2r}/\alpha \leq 2^{-d}/20
    \; .
    \]
    And, for any fixed $\vec{A}$, if $\vec{A} \in \mathsf{GOOD}$, it follows immediately that in each iteration of the for loop we have that $M = P(\vec{A})$ with probability at least $\alpha/2$, where the probability is over the randomness of $\mathcal{D}$ and the choice of $U, \vec{V}$. Since the choice of $U,\vec{V}$ and the randomness of $\mathcal{D}$ are independent in each iteration, it follows that the probability that $M \neq P(\vec{A})$ for all such iterations is at most $(1-\alpha/2)^{10d/\alpha} < e^{-5d} < 2^{-d}/200$.
    The result then follows by union bound.
\end{proof}

We can now combine the above with \cref{cor:WC-to-SAC-matrix-polynomials} (which shows how to reduce computing $P$ in the worst case to computing $P$ with \emph{high} probability in the average case) to obtain a true worst-case to average-case reduction for any matrix polynomial $P$ (with essentially optimal parameters), as in \cref{thm:wc-ac-for-matrix-polynomials}.

\begin{proof}[Proof of \cref{thm:wc-ac-for-matrix-polynomials}]
    On input $\mathbf{M}$ and $\alpha \in (0,1/2]$, the algorithm $\mathcal{B}$ simply runs the procedure from \cref{cor:WC-to-SAC-matrix-polynomials}, but on each oracle query $\vec{A}$, it computes the response as $\mathcal{C}(\vec{A},\alpha)$, where $\mathcal{C}$ is the procedure from \cref{thm:sac-to-ac-for-polynomials} (which itself makes oracle calls to $\mathcal{D}$). The correctness of the algorithm follows immediately from \cref{thm:sac-to-ac-for-polynomials,cor:WC-to-SAC-matrix-polynomials}. The running time of the algorithm is dominated by the $2^{d+1}-1 = O(2^d)$ simulated oracle queries. Indeed, by \cref{thm:sac-to-ac-for-polynomials}, together these simulated oracle queries cost $O(d 2^d/\alpha)$ queries to $\mathcal{D}$ and time $\poly(s,d,\ell) 2^{2d} n^2 \log(1/\alpha)/\alpha$, as claimed.
\end{proof}

A nearly identical proof shows the following analogous worst-case to average-case reduction for computing the trace of a matrix polynomial $P \in \F_p\langle X_1,\ldots, X_\ell, \cdot^T\rangle$. Note that here we require the success probability of the average-case oracle $\mathcal{D}$ to be strictly greater than $1/2$. At a technical level, this is because we do not know how to verify the trace of a matrix polynomial. (Indeed, for small fields, an efficient algorithm for verifying $\Tr(P)$ would imply a similarly efficient algorithm for computing $\Tr(P)$ by a simple guess-and-check approach.) As a result, we require more than half of our oracle's outputs to be correct so that we can find a correct answer with high probability by taking a majority. (Notice also that for $p = 2$, an algorithm with success probability $1/2$ is trivial, so that at least for $p = 2$, a reduction that works when the success probability is $1/2 + \eps$ is the best one can hope for.)

\begin{theorem}
    \label{thm:wc-ac-for-matrix-polynomials-trace}
    For any prime $p$ and polynomial $P \in \F_p\langle X_1,\ldots, X_\ell, \cdot^T \rangle$ with degree $d \geq 2$ and $s$ monomials, there is a randomized oracle algorithm $\mathcal{B}$ that takes as input matrices $\vec{M} := (M_1,\ldots, M_\ell) \in (\F_p^{n \times n})^\ell$ and an advantage lower bound $\eps \in (0,1/2)$ and behaves as follows. $\mathcal{B}$ runs in time $\poly(\ell,s,d) \cdot 2^{2d} n^2 \log(1/\eps)/\eps^2 = O_{\ell ,d}(n^2 \log(1/\eps)/\eps^2)$ and makes $O(d 2^d/\eps^2) = O_d(1/\eps^2)$ oracle queries to (a possibly randomized oracle) $\mathcal{D} : (\F_p^{n \times n})^\ell \to \F_p$ such that if 
    \[
        \Pr_{\vec{A} \sim (\F_p^{n \times n})^\ell}[\mathcal{D}(\vec{A}) = \Tr(P(\vec{A}))] \geq 1/2 + \eps
        \; ,
    \]
     then for \emph{any} $\vec{M} := (M_1,\ldots, M_\ell) \in (\F_p^{n \times n})^\ell$, 
    \[
        \Pr[\mathcal{B}(\vec{M},\eps) = \Tr(P(\vec{M}))] \geq 2/3
        \; .
    \]
\end{theorem}

As the proof of \cref{thm:wc-ac-for-matrix-polynomials-trace} is nearly identical to the proof of \cref{thm:wc-ac-for-matrix-polynomials}, we put it in \cref{app:trace}.

\subsection{Immediate corollaries---matrix multiplication, matrix squaring, etc.}
\label{sec:corollaries}

Here, we collect some immediate corollaries of the very general worst-case to average-case reduction in \cref{thm:wc-ac-for-matrix-polynomials}.

We first plug in the polynomials $P(X_1,X_2) = X_1 X_2$ and $P(X) = X^2$, to obtain the following worst-case to average-case reduction for matrix multiplication and matrix squaring, which are clearly optimal up to the small additive $n^2 \log(1/\alpha)/\alpha$ term.

\begin{corollary}[Optimal worst-case to average-case reduction for matrix multiplication]\label{corollary:exact-MM}
    For any prime $p$, there is a randomized oracle algorithm $\mathcal{B}$ that takes as input matrices $M_1, M_2 \in \F_p^{n \times n}$ and $\alpha \in (0,1/2]$ and behaves as follows. $\mathcal{B}$ runs in time $O(n^2 \log(1/\alpha)/\alpha)$, makes $O(1/\alpha)$ oracle queries to an average-case matrix multiplication oracle $\mathcal{D} : (\F_p^{n \times n})^2 \to \F_p^{n \times n}$ such that if 
    \[
        \Pr_{M_1,M_2 \sim \F_p^{n \times n}}[\mathcal{D}(M_1,M_2) = M_1 M_2] \geq \alpha
    \]
    then for any matrices $M_1, M_2 \in \F_p^{n \times n}$,
    \[
        \Pr[\mathcal{B}(M_1,M_2,\alpha) = M_1 M_2] \geq 2/3
        \; .
    \]

    In particular, if there exists an algorithm $\mathcal{D}$ that runs in time $T(n)$ and correctly multiplies uniformly random matrices with probability at least $\alpha(n)$, then there exists a randomized algorithm $\mathcal{B}$ that multiplies matrices in the worst case that runs in time $O(T/\alpha+n^2 \log(1/\alpha)/\alpha)$.
\end{corollary}

\begin{corollary}[Optimal worst-case to average-case reduction for matrix squaring]
    For any prime $p$, there is a randomized oracle algorithm $\mathcal{B}$ that takes as input a matrix $M \in \F_p^{n \times n}$ and $\alpha \in (0,1/2]$ and behaves as follows. $\mathcal{B}$ runs in time $O(n^2 \log(1/\alpha)/\alpha)$, makes $O(1/\alpha)$ oracle queries to an average-case matrix squaring oracle $\mathcal{D} : \F_p^{n \times n} \to \F_p^{n \times n}$ such that if 
    \[
        \Pr_{A \sim \F_p^{n \times n}}[\mathcal{D}(A) =A^2] \geq \alpha
    \]
    then for any matrix $M \in \F_p^{n \times n}$,
    \[
        \Pr[\mathcal{B}(M,\alpha) = M^2] \geq 2/3
        \; .
    \]

    In particular, if there exists an algorithm $\mathcal{D}$ that runs in time $T(n)$ and correctly squares a uniformly random matrix with probability at least $\alpha(n)$, then there exists a randomized algorithm $\mathcal{B}$ that squares a matrix in the worst case that runs in time $O(T/\alpha + n^2 \log(1/\alpha)/\alpha)$.
\end{corollary}

And, combining \cref{thm:wc-ac-for-matrix-polynomials} with \cref{thm:worst-case-reduction-polynomials} shows an essentially optimal reduction from worst-case matrix multiplication to the average-case problem of computing any fixed matrix polynomial 
$P \in \F_p\langle X_1,\ldots, X_\ell, \cdot^T  \rangle$ with constant degree $d \geq 2$. 

\begin{corollary}[Worst-case matrix multiplication to average-case computation of any non-trivial polynomial]
    \label{cor:mm_to_any_average_case_polynomial}
    For any prime $p$ and polynomial  
    $P \in \F_p\langle X_1,\ldots, X_\ell , \cdot^T \rangle$ with degree $d \geq 2$ and $s$ monomials, there is a randomized oracle algorithm $\mathcal{B}$ that takes as input matrices $M_1,M_2 \in \F_p^{n \times n}$ and a success probability lower bound $\alpha \in (0,1/2]$ and behaves as follows. $\mathcal{B}$ runs in time $\poly(\ell,s,d) \cdot 2^{2d}n^2 \log(1/\alpha)/\alpha = O_{\ell ,d}(n^2 \log(1/\alpha)/\alpha)$ and makes $2^d \poly(d)/\alpha = O_d(1/\alpha)$ oracle queries to (a possibly randomized oracle) $\mathcal{D} : (\F_p^{n \times n})^\ell \to \F_p^{n \times n}$ such that if 
    \[
        \Pr_{\vec{A} \sim (\F_p^{n \times n})^\ell}[\mathcal{D}(\vec{A}) = P(\vec{A})] \geq \alpha
        \; ,
    \]
     then for \emph{any} $M_1,M_2 \in \F_p^{n \times n}$, 
    \[
        \Pr[\mathcal{B}(M_1,M_2,\alpha) = M_1M_2] \geq 2/3
        \; .
    \]

    In particular, if there exists an algorithm $\mathcal{D}$ that runs in time $T(n)$ and correctly computes $P$ on uniformly random input with probability at least $\alpha(n)$, then there exists a randomized algorithm $\mathcal{B}$ for worst-case matrix multiplication that runs in time $O_{\ell,d}(T(n)/\alpha + n^2 \log(1/\alpha)/\alpha)$.
\end{corollary}

\subsection{Computing the parity of the number of directed triangles}

Here, we present a worst-case to average-case reduction for the problem of computing the parity of the number of triangles in directed graphs. This problem and closely related problems are quite well studied. For example, Goldreich showed (for the analogous problem for undirected graphs) that the problem of computing this parity is as hard as the problem of determining whether there exists a triangle~\cite{goldreich2025counting}. Goldreich also showed a weak worst-case to average-case reduction for this problem (i.e., one in which the average-case algorithm must succeed with very high probability) and asked whether a stronger such reduction exists~\cite[Open Problem 4]{goldreich2025counting}. We show that it does. (Here, we show the result for directed graphs, which is not quite what Goldreich asked. We prove the analogous result for undirected graphs in \cref{sec:big_triangles_section}, which requires quite a bit more work.)

In fact, our worst-case to average-case reduction for this problem follows as an immediate corollary of \cref{thm:wc-ac-for-matrix-polynomials-trace} after some minor bookkeeping.  So, the main task of this section is rather easy: to define the problem and observe that it fits into the larger framework of \cref{thm:wc-ac-for-matrix-polynomials-trace}.

We naturally identify a (labeled) directed graph $G$ on $n$ vertices with the adjacency matrix $A_G \in \{0,1\}^{n \times n}$, where the entry $(A_G)_{i,j}$ is set to $1$ if $G$ has an edge from  $i$ to $j$, and zero otherwise. Our graphs do not contain self loops, by definition, so by definition the diagonal entries $(A_G)_{i,i}$ must be zero in the adjacency matrix.\footnote{The only significant technical hurdle that we will encounter in this section will be related to self loops. It might seem that we are therefore making our lives much harder for ourselves by disallowing self loops. However, our choice to exclude self loops here does not make this technical hurdle any more substantial. The real issue is that we simply do not wish to count a self loop as a triangle.}

We write $\directedTriangle(G)$ for the number of directed triangles in $G$---that is, the number of sets $\{(i,j), (j,k), (k,i)\}$ of three edges forming a cycle that are in the graph.\footnote{The notation $\directedTriangle$ is meant to make clear that we are considering directed triangles---we use $\Delta$ later for the number of triangles in an \emph{undirected} graph. Notice a minor subtlety here: we count the number of triples of \emph{edges}, rather than the number of triples of vertices. E.g., if the graph contains the edges $(i,j), (j,k), (k,i)$, \emph{and} $(i,k), (k,j), (j,i)$, then this counts as \emph{two} directed triangles.} The problem that we are interested in is the problem of computing $\directedTriangle(G) \bmod 2$ given $A_G$.

To that end, notice that the matrix $A_G^3$ records the walks of length three in $G$, in the sense that $(A_G^3)_{i,j}$ is the number of walks of length three from $i$ to $j$. Therefore, $\Tr(A_G^3)$ records the total number of walks of length three in $G$ that start and end at the same vertex. It follows that $\Tr(A_G^3) = 3\directedTriangle(G)$. (The factor of $3$ simply comes from the fact that for every such triangle there are three such paths, one for each possible starting vertex in the triangle.) So, 
\[\Tr(A_G^3) = \directedTriangle(G) \bmod 2
\; ,
\]
and therefore the problem that we are interested in is closely related to the problem of computing $\Tr(P(A))$, where $P(X) = X^3 \in \F_2\langle X \rangle$. Indeed, in the worst case it is easy to see that these problems are equivalent.

We define $\mathcal{D}(n,1/2)$ as the uniform distribution over the set of such (labeled) directed graphs. Equivalently, $\mathcal{D}(n,1/2)$ is the probability distribution obtained by flipping an independent fair coin for each $(i,j)$ for $i \neq j$ to determine whether $(i,j)$ is an edge in the graph. Then, if $G \sim \mathcal{D}(n,1/2)$, we see that $A_G$ is a uniformly random matrix in $\{0,1\}^{n \times n}$ except that its diagonal entries are zero.  

So, a worst-case to average-case reduction for the problem of computing $\directedTriangle(G) \bmod 2$ is almost the same as a worst-case to average-case reduction from the problem of computing $\Tr(A^3)$ for $A \in \F_2^{n \times n}$. The only difference is that in the average-case problem for graphs, the matrix $A_G$ has zeros along the diagonal, whereas if $A \sim \F_2^{n \times n}$, then its diagonal will not typically be zero. The solution is to notice that we can efficiently move between the two distributions via the simple identity 
\[
\Tr((A+D)^3)-\Tr(A^3) = \Tr(DA^2) + \Tr(ADA) + \Tr(A^2D) + \Tr(AD^2) + \Tr(DAD) + \Tr(D^2A) + \Tr(D^3)
\; .
\] 
We can efficiently compute all the terms on the right-hand side for a diagonal matrix $D$, since we can multiply by $D$ efficiently and compute $\Tr(M_1M_2)$ efficiently for any matrices $M_1$ and $M_2$. (Of course, we have used analogous ideas already in many places, and we will use essentially the same idea again in \cref{sec:big_triangles_section}.)

The following makes this precise.

\begin{theorem}[Worst-case to average-case reduction for parity of the number of directed triangles]
\label{thm:directed_triangles}
    There is a randomized oracle algorithm $\mathcal{B}$ that takes as input the adjacency matrix $A_H \in \{0,1\}^{n \times n}$ for a directed graph $H$ and $\eps \in (0,1/2)$ and behaves as follows. $\mathcal{B}$ runs in time $O(n^2 \log(1/\eps)/\eps^2)$ and makes $O(1/\eps^2)$ oracle queries to an oracle $\mathcal{C} : \{0,1\}^{n \times n} \to \F_2$ such that if
    \[
        \Pr_{G \sim \mathcal{D}(n,1/2)}[\mathcal{C}(A_G) = \directedTriangle(G) \bmod 2] \geq 1/2 + \eps
        \; ,
    \]
    then for \emph{any} directed graph $H$,
    \[
        \Pr[\mathcal{B}(A_H,\eps) = \directedTriangle(H) \bmod 2] \geq 2/3
        \; .
    \]
\end{theorem}
\begin{proof}
    For a matrix $A \in \F_2^{n \times n}$, let $\widehat{A} \in \{0,1\}^{n \times n}$ be the matrix obtained by setting its diagonal entries to zero (and identifying $\F_2$ with $\{0,1\}$ in the obvious way). 
    
    Let $\mathcal{D} : \F_2^{n \times n} \to \F_2$ be the simple algorithm that behaves as follows. On input $A \in \F_2^{n \times n}$, it computes the diagonal matrix $T := A-\widehat{A} \bmod 2$ and in $O(n^2)$ time computes\footnote{This can be done in $O(n^2)$ time by noticing that we can multiply by $T$ in time $O(n^2)$ and we can compute $\Tr(M_1 M_2)$ in time $O(n^2)$ for any two matrices $M_1, M_2 \in \F_2^{n \times n}$. For example, we can compute the term $\Tr(ATA)$ by first computing $M := TA$ and then computing $\Tr(AM)$. Some further simplification can be done by noticing that $T^2 = T \bmod 2$ and that the trace is cyclic, but this does not affect the asymptotic running time.}
    \begin{align*}
        \delta :=& \Tr(A^3)-\Tr(\widehat{A}^3)\\
        =& \Tr(TA^2) + \Tr(ATA) + \Tr(A^2T) + \Tr(AT^2) + \Tr(TAT) + \Tr(T^2A) + \Tr(T^3) \bmod 2\;,
    \end{align*}
    
    and outputs $\mathcal{C}(\widehat{A}) + \delta \bmod 2$. Notice that $\mathcal{D}(A) = \Tr(A^3) \in \F_2$ if and only if $\mathcal{C}(\widehat{A}) = \Tr(\widehat{A}^3) \bmod 2 = \directedTriangle(G) \bmod 2$ where $G$ is the graph whose adjacency matrix is $\widehat{A}$. Furthermore, notice that if $A \sim \F_2^{n \times n}$, then $\widehat{A}$ is distributed identically to $A_G$ for $G \sim \mathcal{D}(n,1/2)$.

    The result then follows by plugging $\mathcal{D}$ into \cref{thm:wc-ac-for-matrix-polynomials-trace}. (More specifically, this yields an algorithm that computes $\Tr(M^3)$ for any matrix $M \in \F_2^{n \times n}$, including $A_H$.)
\end{proof}

\section{Matrix Inversion}\label{sec:inversion}

In this section, we prove a worst-case to average-case reduction for the Matrix Inversion Problem.
Specifically, we prove the following theorem.

\begin{theorem}\label{theorem:WC-to-AC-inverse}
    For any prime $p$, there is a randomized oracle algorithm 
    $\mathcal{B}$
    that takes an invertible matrix $M \in \GL_n(\F_p)$ and $\alpha \in (0,1/2]$, runs in time $O(n^2 \log(1/\alpha)/\alpha)$, makes $O(1/\alpha)$ oracle calls to (a possibly randomized oracle) $\mathcal{E} \colon \GL_n(\F_p) \to \F_p^{n \times n}$, and behaves as follows.
    If $\mathcal{E}$ satisfies
    \begin{equation*}
        \Pr_{A \sim \GL_n(\F_p)}[\mathcal{E}(A)=A^{-1}] \geq \alpha,
    \end{equation*}
    then for \emph{any} $M \in \GL_n(\F_p)$ we have 
    \begin{equation*}
        \Pr[\mathcal{B}(M,\alpha)=M^{-1}] \geq 2/3.
    \end{equation*}
    
    In particular, if there exists a randomized algorithm $\mathcal{E}$ that runs in time $T(n)$ and correctly computes the inverse of a uniformly random invertible matrix with probability at least $\alpha(n)$, then there exists a randomized algorithm for worst-case matrix inversion that runs in time $O(T/\alpha + n^2 \log(1/\alpha)/\alpha)$.
\end{theorem}

\subsection{Proof overview}

The reduction works in three steps. First, given the algorithm $\mathcal{E}$, we design $\mathcal{D}$ that on a random input $A \in \GL_n(\F_p)$ computes $A^{-1}$ for 99\% of the matrices. (See \cref{thm:inverse-99-percent-to-1-percent}.) This is analogous to \cref{thm:sac-to-ac-for-polynomials}, but with matrix inversion instead of a matrix polynomial. Indeed, given the machinery that we built in \cref{sec:low-rank-shift-lemma-and-stuff}, this step is relatively straightforward. (In more detail, this reduction requires one additional idea on top of what we proved in \cref{sec:low-rank-shift-lemma-and-stuff}, which is simply the observation that if $A$ is invertible, then $A(I + UV^T)$ has the same distribution as $A + UV^T$. The analysis then requires some careful bookkeeping in order to move between the set of all matrices and the set of invertible matrices.)

Then, we convert $\mathcal{D}$ into an average-case algorithm $\mathcal{C}$ for the problem of computing $ABA$. (See \cref{thm:ABA-1-percent-to-inverse-99-percent}.) Specifically, $\mathcal{C}$ takes as input a pair of matrices $(A,B)$ and computes $ABA$ correctly on at least an $\eps$-fraction of inputs for some absolute constant $\eps$ (say, $\eps = 1/100$). This works via a variant of the Woodbury identity~\cite{woodbury1949stability}, which lets us write $ABA$ as an expression that only involves inverses, sums, and differences, with no multiplications. (See \cref{eq:woodbury-2}. This identity is closely related to the Schur complement.)

Finally, using \cref{cor:mm_to_any_average_case_polynomial}, $\mathcal{C}$ can be converted into a worst-case algorithm for the matrix multiplication problem, which we then use to obtain a worst-case algorithm for matrix inversion.
The full reduction runs in $O(n^2 \log(1/\alpha)/\alpha)$ time and makes $O(1/\alpha)$ oracle calls to $\mathcal{E}$.

Below, we formally state each step of the reduction.

\begin{theorem}\label{thm:inverse-99-percent-to-1-percent}
    For any prime $p$, there is a randomized oracle algorithm $\mathcal{D}$ that takes as input an invertible matrix $A \in \GL_n(\F_p)$ and $\alpha \in(0,1/2]$, runs in time $O(n^2 \log(1/\alpha)/\alpha)$, makes $O(1/\alpha)$ oracle calls to (a possibly randomized oracle) $\mathcal{E} \colon \GL_n(\F_p) \to \F_p^{n \times n}$, and behaves as follows.
    If $\mathcal{E}$ satisfies
    \begin{equation*}
        \Pr_{A \sim \GL_n(\F_p)}[\mathcal{E}(A)=A^{-1}] \geq \alpha,
    \end{equation*}
    then we have
    \begin{equation*}
        \Pr_{A \sim \GL_n(\F_p)}[\mathcal{D}(A,\alpha)=A^{-1}] \geq 99/100
        \; .
    \end{equation*}
 
\end{theorem}

\begin{theorem}\label{thm:ABA-1-percent-to-inverse-99-percent}
    For any prime $p$ and sufficiently large $n$, there is a randomized oracle algorithm $\mathcal{C}$ that takes as input two matrices $A,B \in \F_p^{n \times n}$, runs in time $O(n^2)$, makes $4$ oracle calls to $\mathcal{D} \colon \GL_n(\F_p) \to \F_p^{n \times n}$, and has the following guarantee.
    If $\mathcal{D}$ is a randomized algorithm satisfying
    \begin{equation*}
        \Pr_{A \sim \GL_n(\F_p)}[\mathcal{D}(A)=A^{-1}] \geq 99/100,
    \end{equation*}
    then
    \begin{equation*}
        \Pr_{A,B \sim \F_p^{n \times n}}[\mathcal{C}(A,B)=ABA] \geq 1/100
        .
    \end{equation*}
 
\end{theorem}

Combining \cref{thm:inverse-99-percent-to-1-percent,thm:ABA-1-percent-to-inverse-99-percent} with \cref{cor:mm_to_any_average_case_polynomial} (which shows how to reduce worst-case matrix multiplication to the average-case problem of computing any polynomial, including $ABA$) gives us a reduction from worst-case matrix multiplication to average-case matrix inversion. With one additional trick (which originally appeared in \cite{BlumLR90}), we show our worst-case to average-case reduction for matrix inversion, as follows.

\begin{proof}[Proof of \cref{theorem:WC-to-AC-inverse}]\label{Proof-of-Theorem-4.1}
    \cref{thm:inverse-99-percent-to-1-percent} shows how to use our average-case matrix inversion oracle $\mathcal{E}$ to build an oracle algorithm $\mathcal{D}$ that inverts a random invertible matrix with probability $99/100$, running in time $O(n^2\log(1/\alpha)/\alpha)$ and using $O(1/\alpha)$ oracle calls to $\mathcal{E}$. Combining this with \cref{thm:ABA-1-percent-to-inverse-99-percent} and \cref{cor:mm_to_any_average_case_polynomial} gives an algorithm $\mathcal{C}'$ for worst-case matrix multiplication that runs in time $O(n^2 \log(1/\alpha)/\alpha)$ and makes $O(1/\alpha)$ calls to our average-case matrix inversion oracle $\mathcal{E}$. 
    
    Our algorithm $\mathcal{B}$ for worst-case matrix inversion given an invertible matrix $M \in \GL_n(\F_p)$ repeats the following subroutine $O(1)$ times:  it samples $R \sim \F_p^{n \times n}$ and uses $\mathcal{C}'$ to compute $M' := MR$. It then runs $\mathcal{D}$ on input $M'$, receiving as output $T$, a purported inverse of $M'$. Finally, it computes $T' := RT$ using $\mathcal{C}'$ and uses Freivalds' algorithm (\cref{thm:Freivald_for_polynomials}, with an appropriate constant choice of the parameter $k$) to check that $T'M = I_n$. If the test succeeds, it outputs $T'$.

    It is clear that $\mathcal{B}$ runs in time $O(n^2\log(1/\alpha)/\alpha)$ and makes $O(1/\alpha)$ oracle calls to $\mathcal{E}$. Its correctness follows immediately from the correctness of the subprocedures $\mathcal{C}'$ and $\mathcal{D}$ together with the fact that $MR$ will be invertible with probability at least $1/4$. Indeed, conditioned on the event that $R$ is invertible, the matrix $MR$ is a uniformly random invertible matrix, which implies that $T = \mathcal{D}(MR)$ is equal to $(MR)^{-1}$ with constant probability, and hence 
    $\mathcal{C}'(R,T)$ returns $R(MR)^{-1} = M^{-1}$ with constant probability.
    Therefore, each iteration of $\mathcal{B}$ outputs $M^{-1}$ with constant probability, and by repeating it $O(1)$ times, we get the correct answer with probability $\geq 2/3$, as required.
\end{proof}

\subsection{Proof of \texorpdfstring{\cref{thm:inverse-99-percent-to-1-percent}}{the inversion amplification theorem}}

    The proof of \cref{thm:inverse-99-percent-to-1-percent} is very similar to the proof of \cref{thm:sac-to-ac-for-polynomials}, which showed the analogous result for computing matrix polynomials. In particular, the main technical tool in the proof is the low-rank shift machinery that we developed in \cref{sec:low-rank-shift-lemma-and-stuff}, though we encounter additional technical difficulties related to the distinction between $\F_p^{n \times n}$ and $\GL_n(\F_p)$.

    The oracle algorithm $\mathcal{D}$ is presented in \cref{algo:99-percent-to-1-percent-inversion-2}.

    \begin{algorithm}[H]
\caption{$\mathcal{D} :\GL_n(\F_p) \to \F_p^{n \times n}$, average-case amplification for matrix inversion\label{algo:99-percent-to-1-percent-inversion-2}}
\begin{algorithmic}[1]
    \Setup Oracle access to an algorithm $\mathcal{E} : \GL_n(\F_p) \to \F_p^{n \times n}$ (which is meant to compute matrix inverses with probability $\alpha$).
    \Require An invertible matrix $A \in \GL_n(\F_p)$ and $\alpha \in (0,1/2]$.
    \Ensure A candidate for $A^{-1}$, or $\bot$.

    \For{$i = 1,\ldots, \ceil{100/\alpha}$}
        \State Sample $U,V\sim\F_p^{n\times r}$, where $r := \ceil{20 \log(1/\alpha)}$. \label{line:inverse-ac-to-ac-sampling}

        \State Compute
        $\widetilde{A} := A(I_n + U V^T) = A + AUV^T$. \label{line:inverse-ac-to-ac-low-rank-shift}

        \State Compute
        $\widetilde{M} := \mathcal{E}(\widetilde{A})$. \label{line:inverse-ac-to-ac-C}
        \State Compute $M := (I_n+UV^T) \widetilde{M} = \widetilde{M} + UV^T \widetilde{M}$.
        \State Test if
        $AM = I_n$ using Freivalds' algorithm from \cref{thm:Freivald_for_polynomials}  with $k := \ceil{20\log_p(100/\alpha)}$. \label{line:inverse-ac-to-ac-freivald}

        \If{the test accepts}
            \State \Return $M$
        \EndIf
    \EndFor

    \State \Return $\bot$
\end{algorithmic}
\end{algorithm}

It is immediate that \cref{algo:99-percent-to-1-percent-inversion-2} makes $O(1/\alpha)$ oracle calls to $\mathcal{E}$ and that it runs in time $O(n^2 \log(1/\alpha)/\alpha)$. (Indeed, the argument is essentially identical to the argument in the proof of \cref{thm:sac-to-ac-for-polynomials}.) So, it remains to prove correctness.

First, note that by correctness and soundness of Freivalds' algorithm as in \cref{thm:Freivald_for_polynomials} and a union bound, it suffices to show that with probability at least, say $399/400$, we have that $M = A^{-1}$ in at least one iteration of the for loop. And, for that, it suffices to show that with the desired probability, we have $\widetilde{M} = \widetilde{A}^{-1}$ in at least one such iteration.\footnote{Throughout the analysis, we interpret the event $\mathcal E(\widetilde{A})=\widetilde{A}^{-1}$ as false whenever $\widetilde{A}$ is singular, regardless of the oracle's output. Thus, the oracle may return an arbitrary matrix on singular inputs without affecting our argument.}

To that end, we need to deal with the issue that $\mathcal{E}$ and $\mathcal{D}$'s success probabilities are (crucially) defined in terms of $A \sim \GL_n(\F_p)$, while \cref{cor:random-low-rank-shift-algorithmic-version} is (necessarily) defined in terms of $A \sim \F_p^{n \times n}$. For this, we first notice that
\[
    \alpha' := \Pr_{A \sim \F_p^{n \times n}}[\mathcal{E}(A) = A^{-1}] = \Pr_{A \sim \F_p^{n \times n}}[A \in \GL_n(\F_p)] \cdot \Pr_{A \sim \GL_n(\F_p)}[\mathcal{E}(A) = A^{-1}] > \alpha/4
    \; ,
\]
where we have used the fact that
\[
    \Pr_{A \sim \F_p^{n \times n}}[A \in \GL_n(\F_p)] = \Big(1-\frac{1}{p} \Big) \Big( 1-\frac{1}{p^2} \Big) \cdots \Big(1- \frac{1}{p^n} \Big) > \frac{1}{4}
    \; .
\]
Notice also that when $A \in \GL_n(\F_p)$ is invertible, the distribution of $A(I_n+UV^T)$ is the same as the distribution of $A+U'V^T$ for $U,V, U' \sim \F_p^{n \times r}$.

So, let
\begin{align*}
    \mathsf{GOOD} 
        &:= \left\{A \in \F_p^{n \times n} \ : \  \Pr_{U',V \sim \F_p^{n \times r}}[\mathcal{E}(A+ U'V^T) = (A+U'V^T)^{-1}] \geq \alpha/8 \right\}.
\end{align*}
By \cref{cor:random-low-rank-shift-algorithmic-version}, we have that
\[
    \Pr_{A \sim \GL_n(\F_p)}[A \notin \mathsf{GOOD}] \leq \frac{\Pr_{A \sim \F_p^{n \times n}}[A \notin \mathsf{GOOD}]}{\Pr_{A \sim \F_p^{n \times n}}[A \in \GL_n(\F_p)]} \leq \frac{64p^{-2r}}{\alpha} < \frac{1}{500}
    \; .
\]
And, as we discussed above, for any fixed $A \in \GL_n(\F_p) \cap \mathsf{GOOD}$, then 
\[
    \Pr_{U, V \sim \F_p^{n \times r}}[\mathcal{E}(A(I_n+ UV^T)) = (A(I_n+ UV^T))^{-1}] = \Pr_{U',V \sim \F_p^{n \times r}}[\mathcal{E}(A+ U'V^T) = (A+U'V^T)^{-1}] \geq \alpha/8
    \; ,
\]
where the probability is over $U$, $V$, and the random coins of $\mathcal{E}$. Since the choices of $U$, $V$, and the random coins of $\mathcal{E}$ are independent across iterations of the for loop, it follows that for any $A \in \GL_n(\F_p) \cap \mathsf{GOOD}$, we have that $\widetilde{M} = \widetilde{A}^{-1}$ except with probability at most $(1-\alpha/8)^{100/\alpha} < 1/10000$. The result then follows by union bound.

\subsection{Proof of \texorpdfstring{\cref{thm:ABA-1-percent-to-inverse-99-percent}}{the reduction from ABA to matrix inversion}}

    Recall that to prove \cref{thm:ABA-1-percent-to-inverse-99-percent}, we must show how to use an algorithm $\mathcal{D}$ that inverts a uniformly random \emph{invertible} matrix $A \sim \GL_n(\F_p)$ with high probability into an algorithm that computes $ABA$ for random $A, B \in \F_p^{n \times n}$ with not-too-small probability. The idea behind our reduction is the following variant of the Woodbury identity~\cite{woodbury1949stability}. (See also~\cite{wiki:woodbury}.)
        \begin{equation}\label{eq:woodbury-2}
            ABA = (A^{-1}- (B^{-1}+A)^{-1})^{-1} - A \; .
        \end{equation}
    Indeed, \cref{eq:woodbury-2} immediately suggests the following algorithm.

    \begin{algorithm}[H]
        \caption{$\mathcal{C} : \F_p^{n \times n} \times \F_p^{n \times n} \to \F_p^{n \times n}$, a reduction from average case for $ABA$ to average-case inversion}\label{alg:ABA-to-inversion-avg-case-2}
        \begin{algorithmic}[1]
            \Setup Oracle access to an algorithm $\mathcal{D} : \GL_n(\F_p) \to \F_p^{n \times n}$ (which is meant to compute matrix inverses with high probability)
            \Require $A,B \in \F_p^{n \times n}$.
            \Ensure A candidate for $ABA$.
            \State Compute $M_A := \mathcal{D}(A)$.
            \State Compute $M_B := \mathcal{D}(B)$.
            \State Compute $M_{B^{-1}+A} := \mathcal{D}(M_B+A)$.
            \State Compute $M_{A^{-1} - (B^{-1}+A)^{-1}} := \mathcal{D}(M_A - M_{B^{-1}+A})$.
            \State \Return $M_{A^{-1} - (B^{-1}+A)^{-1}} - A$.
        \end{algorithmic}
        \end{algorithm}

    It is immediate that $\mathcal{C}$ runs in time $O(n^2)$ and makes $4$ oracle queries. So, we only need to prove correctness.

    By \cref{eq:woodbury-2}, we see that $\mathcal{C}$ will succeed if we happen to have $M_A = A^{-1}$, $M_B = B^{-1}$, $M_{B^{-1} + A} = (M_B+A)^{-1}$, and $M_{A^{-1} - (B^{-1} + A)^{-1}} = (M_A - M_{B^{-1}+A})^{-1} = (A^{-1} - (B^{-1} + A)^{-1})^{-1}$. We would love to simply say that $\mathcal{D}$ successfully inverts each of these matrices with high probability so that by a union bound it inverts all of them successfully with high probability. But, we run into the unfortunate subtlety that the matrices $A$, $B$, $B^{-1} +A$, and $A^{-1} - (B^{-1}+A)^{-1}$ might simply not be invertible. This issue is particularly acute when $p$ is small, since, e.g., for $p = 2$ most matrices are \emph{not} invertible.

    To get around this issue, we show that after conditioning on the right event $E$, the marginal distributions of all the matrices $A$, $B$, $B^{-1} +A$, and $A^{-1} - (B^{-1}+A)^{-1}$ are uniform in $\GL_n(\F_p)$, where the event $E$ itself happens with reasonably high probability. The next claim makes this precise.

    \begin{claim}\label{claim:two-matrix-identities-2}
            For $A,B \in \F^{n \times n}$ for some finite field $\F$, let $C = BA$. If $A,B$, and $I+C$ are invertible, then
            \begin{itemize}
                \item $B^{-1} + A = B^{-1}(I + C)$.
                \item $A^{-1}- (B^{-1}+A)^{-1} = C^{-1}(I+C)^{-1} \cdot B$.
            \end{itemize}
            If $A,B$ are distributed uniformly in $\GL_n(\F)$ independently, then the matrices $A,B,C$ are \emph{pairwise independent}. In particular, for any fixing of $C$ such that $C$ and $I+C$ are invertible, it holds that each matrix $A,B,B^{-1} + A$ and $A^{-1}- (B^{-1}+A)^{-1}$ is distributed uniformly in $\GL_n(\F)$.
        \end{claim}
        \begin{proof}
            For the first identity we have $B^{-1}(I + C) = B^{-1}(I +BA) = B^{-1} + A$.
            
            For the second identity
            \begin{eqnarray*}
                C^{-1} \cdot (I+C)^{-1} \cdot B
                & = & (BA)^{-1} \cdot (I+C)^{-1} \cdot B \\
                & = & A^{-1} \cdot B^{-1}\cdot (B^{-1}(I+C))^{-1} \\
                & = & A^{-1} \cdot ((B^{-1}+A) - A) \cdot (B^{-1} + A)^{-1} \\
                & = & A^{-1} - (B^{-1} + A)^{-1}.
            \end{eqnarray*}
            
            For the last part of the claim, if $A,B$ are distributed uniformly in $\GL_n(\F)$ independently, then the matrices $A,B,C$ are \emph{pairwise independent} due to the fact that $\GL_n(\F)$ is a multiplicative group.
            In particular, for any fixing of $C$, each of the matrices $A,B$ are distributed uniformly in $\GL_n(\F)$.
            
            And if $I+C$ is invertible, then multiplying on the left by a uniformly random $B^{-1}$ gives a uniformly random element of the group $B^{-1} + A = B^{-1}(I_n + C)$. Similarly if $C$ and $I+C$ are invertible, then multiplying $C^{-1}(I_n+C)^{-1}$ on the right by $B$ gives a uniformly random invertible matrix $A^{-1}- (B^{-1}+A)^{-1} = C^{-1}(I_n+C)^{-1} \cdot B$.
        \end{proof}

        So, the event that we condition on will be the event that $A$, $B$, and $I_n+BA$ are all invertible. The following claim allows us to bound the probability of this event.

        \begin{claim}\label{claim:Pr-I+C-invertible}
            Let $p$ be a prime. Then
            \begin{equation*}
                \Pr_{C \sim \GL_n(\F_p)}[I_n+C\in \GL_n(\F_p)] \geq \delta - O(p^{-n}),
            \end{equation*}
            where $\delta := \frac{|\GL_n(\F_p)|}{p^{n^2}}$ is the density of invertible matrices in $\F_p^{n\times n}$.
        \end{claim}
    
        We defer the proof of the claim to \cref{sec:proof_of_I+C_invertible_thing}. From the claim, we obtain the following corollary, which is exactly what we need to analyze \cref{alg:ABA-to-inversion-avg-case-2}.

         \begin{corollary}\label{cor:woodbury-alg-corectness-2}
            Let $p$ be a prime, and let $\delta := \frac{\abs{\GL_n(\F_p)}}{p^{n^2}} > 1/4$ be the density of invertible matrices in $\F_p^{n\times n}$.
            For uniformly random matrices $A,B \sim \F_p^{n \times n}$ we have $\Pr[A,B,I_n+BA \in \GL_n(\F_p)] \geq \delta^3 - O(p^{-n}) > 1/64 - O(p^{-n})$.
            Furthermore, if we condition on the event that $A$, $B$, and $I_n+BA$ are all invertible, then the marginal distributions of $A$, $B$, $B^{-1} + A$, and  
            $A^{-1} - (B^{-1} + A)^{-1}$ are all uniform in $\GL_n(\F_p)$.
        \end{corollary}
        \begin{proof}
            We have 
            \[\Pr[A,B,I_n+BA \in \GL_n(\F_p)] = \Pr[A,B \in \GL_n(\F_p)] \cdot \Pr[I_n+BA \in \GL_n(\F_p) \mid A,B \in \GL_n(\F_p)]
            \; .
            \]
            The first term is equal to $\delta^2$, and by \cref{claim:Pr-I+C-invertible} the second term is at least $\delta - O(p^{-n})$.
            Therefore, $\Pr[A,B,I_n+BA \in \GL_n(\F_p)] \geq \delta^2 \cdot (\delta - O(p^{-n})) \geq \delta^3 - O(p^{-n})$.
    
            Furthermore, if we condition on the event that $A,B,I_n+BA \in \GL_n(\F_p)$,
            then by the last part of \cref{claim:two-matrix-identities-2} each of the  matrices 
            $A,B,B^{-1} + A,A^{-1} - (B^{-1} + A)^{-1}$ are distributed uniformly in $\GL_n(\F_p)$, 
            as claimed.
        \end{proof}

        We can now complete the proof of \cref{thm:ABA-1-percent-to-inverse-99-percent}. Let $E$ be the event that the matrices $A, B \sim \F_p^{n \times n}$ in the input to \cref{alg:ABA-to-inversion-avg-case-2} happen to satisfy that $A, B, I_n + BA$ are invertible. By \cref{cor:woodbury-alg-corectness-2}, we have that $\Pr[E] > 1/64 - O(p^{-n}) > 1/80$ (for $n$ sufficiently large). And, conditioned on this event, we have that each of the matrices $A$, $B$, $B^{-1} + A$, $A^{-1} - (B^{-1}+A)^{-1}$ is invertible and marginally uniform in $\GL_n(\F_p)$. It follows immediately that 
        \begin{align*}
            \Pr[\mathcal{D}(A) = A^{-1} \ | \ E] 
                &= \Pr[\mathcal{D}(B) = B^{-1} \ | \ E] \\
                &= \Pr[\mathcal{D}(B^{-1} + A) = (B^{-1} + A)^{-1} \ | \ E] \\
                &=  \Pr[\mathcal{D}(A^{-1} - (B^{-1}+A)^{-1}) = (A^{-1} - (B^{-1}+A)^{-1})^{-1} \ | \ E] \\
                &\geq 99/100
                \; .
        \end{align*}
        By union bound, we see that conditioned on $E$, the probability that all of these events happen simultaneously is at least $96/100$. And it follows that $\mathcal{C}$ succeeds with probability at least $\Pr[E] \cdot 96/100 > 1/100$, as needed.

\subsection{Proof of \texorpdfstring{\cref{claim:Pr-I+C-invertible}}{the invertibility probability claim}}
\label{sec:proof_of_I+C_invertible_thing}

Our goal is to show that $\Pr_{C \sim \GL_n(\F)}[I+C\in \GL_n(\F)] \geq \delta - O(p^{-n})$,
where $\delta = \frac{\abs{\GL_n(\F_p)}}{p^{n^2}}$ is the density of invertible matrices in $\F^{n\times n}$. This follows from the unpublished work of Rudvalis and Shinoda from 1988 (which is stated explicitly in~\cite{FS16}) and some rather straightforward calculation.

\begin{theorem}
[{\cite[Theorem 2.1(1)]{FS16} for the special case of $k=0$}]
    Let $p$ be a prime, $\F = \F_p$,
    and let $\delta = \frac{|\GL_n(\F_p)|}{p^{n^2}}$ be the density of invertible matrices in $\F^{n\times n}$.
    For a uniformly random $C \in \GL_n(\F)$ we have
    \begin{equation}\label{eq:rudvalis-shinoda}
        \Pr_{C \sim \GL_n(\F)}[I+C\in \GL_n(\F)] = \sum_{i=0}^n \frac{(-1)^i p^{\binom{i}{2}}}{\abs{\GL_i(\F)}}.
    \end{equation}
\end{theorem}

We will also use the standard fact that $\abs{\GL_n(\F_p)} = \prod_{i=0}^{n-1} (p^n-p^i)$, or equivalently
\begin{equation}
    \delta = \frac{|\GL_n(\F_p)|}{p^{n^2}} = \prod_{i=0}^{n-1} (1 - \frac{p^i}{p^n}).
\end{equation}

In particular $\abs{\GL_i(\F)} = \prod_{j=0}^{i-1} (p^i - p^j) = p^{\binom{i}{2}} \prod_{j=1}^{i} (p^j - 1)$.
Therefore, \cref{eq:rudvalis-shinoda} is equivalent to the expression
\begin{equation}\label{eq:i+c-eq}
    \Pr[I+C\in \GL_n(\F)] = \sum_{i=0}^n \frac{(-1)^i}{\prod_{j=1}^{i} (p^j - 1)}.
\end{equation}
We use the following claim to compare the two expressions.
\begin{claim}\label{claim:rudvalis-shinoda-ai-ci}
Denote $a_i = \frac{1}{\prod_{j=1}^{i} (p^j - 1)}$ and $c_i = \prod_{j=0}^{i-1}(1-\frac{p^j}{p^n})$ with $a_0=1$ and $c_0=1$. Then
\begin{itemize} 
    \item $a_i = \frac{p^{\binom{i}{2}}}{\abs{\GL_i(\F)}}$.
    \item $\Pr[I+C\in \GL_n(\F)] = \sum_{i=0}^n (-1)^i a_i$.
    \item $\sum_{i=0}^{n-1} a_i \leq 2.5$ for all $p \geq 2$.
    \item $1 - c_i \leq \sum_{j=0}^{i-1}\frac{p^j}{p^n}$ for all $i \geq 0$.
    \item $\delta = \sum_{i=0}^n (-1)^i a_i c_i$. 
\end{itemize}
\end{claim}
\begin{proof}
    The first item is immediate from the formula of the size of $\GL_i(\F)$.

    The second item is \cref{eq:i+c-eq}.
    For the third item note that $a_0=1$, $a_1 = \frac{1}{p-1}$, and $a_i \leq \frac{a_1}{(p^2-1)^{i-1}}$ for all $i \geq 2$. That is, starting from $a_1$, the sequence is upper bounded by a geometric series with ratio $\frac{1}{p^2-1}$. Therefore,
    \begin{equation*}
        \sum_{i=0}^{n-1} a_i \leq 1 + \frac{1}{p-1} \cdot \frac{1}{1-(p^2-1)^{-1}}
        =1 + \frac{p+1}{p^2-2} \leq 2.5.
    \end{equation*}
    
    The fourth item follows from the bound $c_i = \prod_{j=0}^{i-1}(1-\frac{p^j}{p^n}) \geq 1 - \sum_{j=0}^{i-1}\frac{p^j}{p^n}$.

    The last item requires using the Gaussian binomial theorem.
    \begin{equation*}
        \prod_{j=0}^{n-1}(1 + p^j \cdot z) = \sum_{i=0}^n p^{\binom{i}{2}} \binom{n}{i}_p z^i,
    \end{equation*}
    where $\binom{n}{i}_p = \frac{(p^n-1) (p^{n-1}-1) (p^{n-2}-1) \cdots (p^{n-i+1}-1)}{(p^i-1) (p^{i-1}-1) (p^{i-2}-1) \cdots (p-1)}$.
    Observe that 
    \begin{equation*}
        \binom{n}{i}_p
        = \frac{\prod_{j=0}^{i-1} (p^n - p^j)}{\prod_{j=0}^{i-1} (p^i - p^j)}
        = \frac{c_i \cdot p^{i \cdot n}}{\abs{\GL_i(\F)}}
        \; .
    \end{equation*}

    By applying the Gaussian binomial theorem with $z = -\frac{1}{p^n}$
    the left hand side equals $\prod_{j=0}^{n-1}(1 - \frac{p^{j}}{{p^n}}) = \delta$,
    and the right-hand side equals 
    \begin{equation*}
        \sum_{i=0}^n p^{\binom{i}{2}} \binom{n}{i}_p \cdot (-1)^i \cdot p^{-i \cdot n}
        = \sum_{i=0}^n (-1)^i \cdot c_i \cdot \frac{p^{\binom{i}{2}}}{\abs{\GL_i(\F)}}
        = \sum_{i=0}^n (-1)^i a_i c_i,
    \end{equation*}
    as required.    
\end{proof}

Given \cref{claim:rudvalis-shinoda-ai-ci}, we get that $\abs{\Pr[I+C\in \GL_n(\F)] - \delta}$ is upper bounded by
\begin{equation*}
     \sum_{i=1}^n a_i (1-c_i)
     \leq \sum_{i=1}^n a_i \cdot (\sum_{j=0}^{i-1} \frac{p^j}{p^n})
     = \frac{1}{p^n}\sum_{i=1}^n a_i \cdot \frac{p^i-1}{p-1}
     = \frac{1}{p^n(p-1)} \sum_{i=0}^{n-1} a_i
     \leq \frac{2.5}{p^n}.
\end{equation*}

We conclude that $\abs{\Pr[I+C\in \GL_n(\F)] - \delta} \leq \frac{2.5}{p^n}$, as required.

\section{A worst-case to average-case reduction for the parity of triangles in undirected graphs}

\label{sec:big_triangles_section}

In this section, we show a worst-case to average-case reduction for the problem of computing the parity of the number of triangles in an undirected graph. 

Specifically, for an undirected (labeled, simple) graph $G$, let $\Delta(G)$ be the number of triangles in the graph $G$, i.e., the number of distinct triples of vertices $\{i,j,k\}$ such that $\{i,j\}$, $\{j,k\}$, and $\{i,k\}$ are all edges in the graph.

The problem of computing $\Delta(G) \bmod 2$ is well studied. See, e.g., \cite{goldreich2025counting}, in which Goldreich showed that this problem is at least as hard as the problem of detecting a triangle in a graph (i.e., the problem of determining whether $\Delta(G) > 0$) and showed a weak worst-case to average-case reduction for it. Specifically, Goldreich showed an algorithm that computes $\Delta(H) \bmod 2$ for any graph $H$ given oracle access to an algorithm that computes $\Delta(G) \bmod 2$ correctly with \emph{high probability} on a random graph $G$.  Here, we show a similar reduction that works when the average-case algorithm succeeds with probability $1/2 + \eps$ (which is of course the best we can hope for). This in particular resolves an open problem posed by Goldreich~\cite[Open Problem 4]{goldreich2025counting}.

In more detail, for an undirected (labeled, simple) graph $G$, we write $A_G \in \{0,1\}^{n \times n}$ for the adjacency matrix---that is the symmetric matrix with $(A_G)_{i,j} = (A_G)_{j,i} = 1$ if $\{i,j\}$ is an edge in $G$ and $(A_G)_{i,j} = (A_G)_{j,i} = 0$ otherwise. (Since we do not allow self loops, we have by definition that the diagonal entries $(A_G)_{i,i}$ must be zero.) And, we define $\mathcal{G}(n,1/2)$ to be the uniform distribution over such graphs on $n$ vertices. Equivalently, $\mathcal{G}(n,1/2)$ is the distribution obtained by including the edge $\{i,j\} \in \binom{[n]}{2}$ in $G$ with probability $1/2$, independently of all other edges.

With this notation set up, we can state our result.

\begin{theorem}
    \label{thm:undirected_triangles}
    There is a randomized oracle algorithm $\mathcal{B}$ that takes as input the adjacency matrix $A_H \in \{0,1\}^{n \times n}$ for an undirected graph $H$ and $\eps \in (0,1/2)$ and behaves as follows. $\mathcal{B}$ runs in time $O(n^2 \log(1/\eps)/\eps^2)$ and makes $O(1/\eps^2)$ oracle queries to an oracle $\mathcal{C} : \{0,1\}^{n \times n} \to \F_2$ such that if
    \[
        \Pr_{G \sim \mathcal{G}(n,1/2)}[\mathcal{C}(A_G) = \Delta(G) \bmod 2] \geq 1/2 + \eps
        \; ,
    \]
    then for \emph{any} undirected graph $H$,
    \[
        \Pr[\mathcal{B}(A_H,\eps) = \Delta(H) \bmod 2] \geq 2/3
        \; .
    \]
\end{theorem}

 \cref{thm:undirected_triangles} is the analogue of~\cref{thm:directed_triangles} for undirected graphs. However, the proof for the undirected case is notably more difficult. Indeed, similarly to the directed case, a natural approach to proving \cref{thm:undirected_triangles} would be to compute $\Delta(G) \bmod 2$ using $\Tr(A_G^3)$, where $A_G$ is the adjacency matrix of an undirected graph $G$, and then apply our worst-case to average-case reduction for the polynomial $P(X)=X^3$.
 However, for undirected graphs we have the identity $\Tr(A_G^3) = 6 \Delta(G)$ over the integers, because each triangle corresponds to six different walks of length three in the graph, which means that $\Tr(A_G^3) = 0 \bmod 2$. (In fact, one can show that there is no polynomial $P \in \F_2\langle X \rangle$ such that $\Tr(P(A_G)) = \Delta(G) \bmod 2$.) This prevents us from directly applying our worst-case to average-case reduction for matrix polynomials in this setting.

\subsection{\texorpdfstring{Proof of \cref{thm:undirected_triangles}}{The reduction}}

 Since the naive idea discussed above does not work, we use the following subtler identity, which holds over the integers and therefore also modulo $2$. The identity says that
\begin{equation}
    \label{eq:triangles_in_terms_of_down_arrow}
    \Delta(G) = \Tr(A_\downarrow^2 A_\downarrow^T)
    \; ,
\end{equation}
for $A := A_G$. Here, we write $M_\downarrow$ for the ``strictly lower-triangular part'' of a matrix $M$ defined as
\[
(M_{\downarrow})_{i,j} := \begin{cases}
    M_{i,j} &i > j\\
    0 &\text{otherwise.}
\end{cases}
\]
(Our order of operations applies $\cdot_\downarrow$ first. So, e.g., $M_\downarrow^T := (M_\downarrow)^T$ and $M_\downarrow^2 := (M_\downarrow)^2$.)

To see why \cref{eq:triangles_in_terms_of_down_arrow} holds, notice that $A_\downarrow$ can be thought of as the adjacency matrix of the \emph{directed} graph obtained by including an edge $(i,j)$ in the directed graph if and only if $\{i,j\}$ is an edge in $G$ \emph{and} $i > j$. So, $A_\downarrow$ represents the graph of ``decreasing'' edges. $A_\downarrow^T$ represents the opposite: the graph of ``increasing'' edges. So, the $i$th diagonal entry $(A_\downarrow^2 A_\downarrow^T)_{i,i}$ is exactly the number of walks of length three in the graph from $i$ to $i$ such that the first two edges are decreasing edges and the last edge is an increasing edge. Equivalently, this is the number of paths $i \to j \to k \to i$ of length three in the graph where $i > j > k$, which is also equal to the number of triangles in $G$ in which $i$ is the largest node in the triangle. The trace of $A_\downarrow^2 A_\downarrow^T$ is therefore exactly the number of triangles in the graph, as claimed.

We would like to show a worst-case to average-case reduction for computing $\Tr(A_{\downarrow}^2 A_\downarrow^T)$ over $\F_2$. (Equivalently, we could show a worst-case to average-case reduction for the problem of computing $\Tr(L^2 L^T)$ for lower-triangular matrices $L$.) However, the presence of the $\cdot_\downarrow$ operator complicates things. 

Intuitively, the issue is the following. Our worst-case to average-case reductions in \cref{section:Low-degree matrix polynomials} for, say, computing $\Tr(A^3)$ worked by adding a low-rank shift $U V^T$ to our input matrix $A$ and using the simple fact that 
$A^3 - (A + UV^T)^3 
$
can be written as seven monomials in $A, UV^T$, each of which contains at least one $UV^T$ term, such as the term $AUV^T A$.%
\footnote{Specifically,
\[
    A^3 - (A+UV^T)^3 = -A^2 UV^T - A UV^T A - UV^T A^2 - A(UV^T)^2 - UV^T A UV^T - (UV^T)^2 A - (UV^T)^3
    \; .
\]
} 
We can compute each of these monomials efficiently. For example, the term $A UV^T A$ can be computed efficiently by writing $AUV^T A = (AU)(V^T A)$, and noticing that each term is a product with at least one thin matrix.
(See \cref{cor:low_rank_error_term_exactly_what_we_need-2} for the general statement.) So, if we can compute $(A+UV^T)^3$, then we can efficiently recover $A^3$.

Instead, we work with the function $A_\downarrow^2 A_\downarrow^T$ now, and the analogous ``error term'' is
\[
    A_{\downarrow}^2 A_\downarrow^T - (A + UV^T)_\downarrow^2 (A+UV^T)_\downarrow^T
    \;,
\]
which still has a relatively nice form. In particular, it again consists of $7$ monomials, now in the variables $A_\downarrow, (UV^T)_\downarrow, A_\downarrow^T, (UV^T)_\downarrow^T$, each of which contains at least one term of the form $(UV^T)_\downarrow$ or $(UV^T)_\downarrow^T$.%
\footnote{Specifically,
\begin{align*}
    &A_\downarrow^2 A_\downarrow^T - (A+UV^T)_\downarrow^2 (A+UV^T)_\downarrow^T \\
    &\quad = -A_\downarrow^2 (UV^T)_\downarrow^T - A_\downarrow (UV^T)_\downarrow A_\downarrow^T - (UV^T)_\downarrow A_\downarrow A_\downarrow^T - A_\downarrow (UV^T)_\downarrow (UV^T)_\downarrow^T  \\
    &\quad\quad- (UV^T)_\downarrow A_\downarrow (UV^T)_\downarrow^T - (UV^T)_\downarrow^2 A_\downarrow^T - (UV^T)_\downarrow^2 (UV^T)_\downarrow^T
    \; .
\end{align*}}
For example, one of these monomials is $A_\downarrow (UV^T)_\downarrow A_\downarrow^T$. 

Unfortunately, we do not know how to efficiently compute monomials $A_\downarrow(UV^T)_\downarrow A_\downarrow^T$. The issue is essentially that the $\cdot_\downarrow$ operator does not preserve low-rank matrices, so while we know how to efficiently compute things like $A(UV^T)A^T$, we do not know how to compute such a thing after applying the $\cdot_\downarrow$ operator to $(UV^T)$. 

However, the following lemma shows that we \emph{can} compute a \emph{single} matrix product of the form $(UV^T)_\downarrow M$ for any matrix $M$. This is just barely enough for what we need, in that we do not quite need to compute the full value of the product $A_\downarrow (UV^T)_\downarrow A_\downarrow^T$. Instead, we only need to compute its trace, which we can do by first computing $B := (UV^T)_\downarrow A_\downarrow^T$ efficiently and then using a generic algorithm to compute $\Tr(A_\downarrow B)$ efficiently. (Notice that this technique already fails for degree-four polynomials.)

\begin{lemma}\label{lem:computing-low-rank-down-is-easy}
    There is an efficient algorithm that takes as input matrices $U,V \in \F^{n \times r}$ and $M \in \F^{n \times n}$ for some field $\F$ and outputs $(UV^T)_\downarrow M$ in time $O(n^2r)$.

    In particular, there is an algorithm that takes as input $U,V \in \F^{n \times r}$ and $M_1,M_2 \in \F^{n \times n}$ and computes 
    $\Tr((UV^T)_\downarrow M_1  M_2) = \Tr(M_1 M_2 (UV^T)_\downarrow) = \Tr(M_2 (UV^T)_\downarrow M_1)$
    in time $O(n^2r)$.
\end{lemma}
\begin{proof}
We write $U := (\vec{u}_1,\ldots, \vec{u}_r)$ and $V := (\vec{v}_1,\ldots,\vec{v}_r)$ so that
\[
    UV^T = \sum_{i=1}^r \vec{u}_i \vec{v}_i^T
    \; ,
\]
and
\[
    (UV^T)_\downarrow M = \sum_{i=1}^r (\vec{u}_i \vec{v}_i^T)_\downarrow M
    \; .
\]
(Here, we have used the fact that the operator $\cdot_\downarrow$ is linear.)
It therefore suffices to show how to compute
\[
    (\vec{u} \vec{v}^T)_\downarrow M
\]
in time $O(n^2)$ for $\vec{u}, \vec{v} \in \F^n$. 

To that end, notice that 
\[
    (\vec{u}\vec{v}^T)_\downarrow = \diagMatrix(\vec{u}) T\diagMatrix(\vec{v})
    \; ,
\]
where $\diagMatrix(\vec{x}) \in \F^{n \times n}$ is the diagonal matrix whose $i$th diagonal entry is $x_i$ and $T := (1_{n \times n})_\downarrow$ is  the strictly lower-triangular matrix with all ones below the diagonal.\footnote{One can see this directly. But, an elegant way to see this is to notice the trivial identity $\vec{u}\vec{v}^T = \diagMatrix(\vec{u}) 1_{n \times n} \diagMatrix(\vec{v})$ and then to notice that for any diagonal matrix $D$ and any matrix $A$ we have $(DA)_\downarrow = D A_\downarrow$ and $(AD)_\downarrow = A_\downarrow D$---i.e., the operator $\cdot_\downarrow$ commutes with multiplication by a diagonal matrix on both the left and the right.} So, we can write
\[
    (\vec{u}\vec{v}^T)_\downarrow M = \diagMatrix(\vec{u}) (T(\diagMatrix(\vec{v}) M))
    \; .
\]

Finally, notice that we can in fact compute this product $\diagMatrix(\vec{u}) (T(\diagMatrix(\vec{v}) M))$ efficiently. We can first compute $M' := \diagMatrix(\vec{v})M$ in time $O(n^2)$ (by simply multiplying the $i$th row of $M$ by $v_i$ for each $i$). We can then compute $M'' := T M'$ in time $O(n^2)$ by noticing that $M''_{1,j} = 0$ for all $j$ and for $i > 1$ we have 
\[
M''_{i,j} = \sum_{k < i} M'_{k,j} = M''_{i-1,j} + M'_{i-1,j}
\; .
\]
So, we can compute the $i$th row of $M''$ in time $O(n)$ after having computed the $(i-1)$st row, yielding an $O(n^2)$-time algorithm to compute all of $M''$.

Finally, we compute our final product as $\diagMatrix(\vec{u})M''$, which can again be computed in time $O(n^2)$, as needed.

The ``in particular'' follows by noting that we can compute $\Tr(AB)$ for any $A,B \in \F^{n \times n}$ in time $O(n^2)$. So,  to compute $\Tr((UV^T)_\downarrow M_1 M_2)$, it suffices to first compute $M' := (UV^T)_{\downarrow} M_1$ in time $O(n^2 r)$ and then to compute $\Tr(M'M_2)$ in time $O(n^2)$.

\end{proof}

From this together with the low-rank shift machinery that we developed in \cref{sec:low-rank-shift-lemma-and-stuff}, we can prove the following result. We introduce the notation $\F\langle X_1,\ldots, X_\ell, \cdot_\downarrow, \cdot^T\rangle$ for the set of all non-commutative polynomials in variables $X_i$, $(X_i)_\downarrow$ and their transposes, e.g., $X_1 (X_2)_\downarrow^T X_3 + 3(X_1)_\downarrow^2 X_1^T \in \F\langle X_1,\ldots, X_\ell, \cdot_\downarrow, \cdot^T \rangle$.

\begin{theorem}
    \label{thm:sac-to-ac-for-degree-three-polynomials-with-downs}
    For any fixed prime $p$ and polynomial $P \in \F_p\langle X_1,\ldots, X_\ell, \cdot_\downarrow, \cdot^T \rangle$ \emph{of degree 3}, there is a randomized oracle algorithm $\mathcal{C}$ that takes as input matrices $\vec{A} := (A_1,\ldots, A_\ell) \sim (\F_p^{n \times n})^\ell$ and an advantage lower bound $\eps \in (0,1/2)$ and behaves as follows. $\mathcal{C}$ runs in time $O( n^2 \ell^3 \log(1/\eps)/\eps^2)$ and makes $O(1/\eps^2)$ oracle queries to (a possibly randomized oracle) $\mathcal{D} : (\F_p^{n \times n})^\ell \to \F_p$ such that if 
    \[
        \Pr_{\vec{A} \sim (\F_p^{n \times n})^\ell}[\mathcal{D}(\vec{A}) = \Tr(P(\vec{A}))] \geq 1/2 + \eps
        \; ,
    \]
     then 
    \[
        \Pr_{\vec{A} \sim (\F_p^{n \times n})^\ell}[\mathcal{C}(\vec{A},\eps) = \Tr(P(\vec{A}))] \geq 99/100
        \; .
    \]
\end{theorem}
\begin{proof}
    The oracle algorithm $\mathcal{C}$ is presented in \cref{alg:ac-ac-polynomials-trace-downs}.

       \begin{algorithm}[H]
\caption{$\mathcal{C} : (\F_p^{n \times n})^\ell \to \F_p$, average-case amplification for the trace of matrix polynomials with $\cdot_\downarrow$'s\label{alg:ac-ac-polynomials-trace-downs}}
\begin{algorithmic}[1]
    \Setup A fixed prime $p$ and polynomial $P \in \F_p\langle X_1, \ldots, X_\ell, \cdot_\downarrow, \cdot^T \rangle$ with degree three, and oracle access to an algorithm $\mathcal{D} : (\F_p^{n \times n})^\ell \to \F_p$ (which is meant to compute $\Tr(P)$ with probability at least $1/2 + \eps$).
    \Require A list of matrices $\mathbf{A}:=(A_1,\ldots,A_\ell) \in (\F_p^{n \times n})^\ell$ and $\eps \in (0,1/2)$.
    \Ensure A candidate for $\Tr(P(\mathbf{A}))$.
    \For{
    $i=1,\ldots, \ceil{100/\eps^2}$}
        \State Sample $U\sim\F_p^{n\times r}$ and $\vec{V} := (V_1,\ldots,V_\ell) \sim (\F_p^{n \times r})^\ell,
        $ where $r := \ceil{10 \log(1/\eps)}$. \label{line:polynomial-ac-to-ac-trace-downs-sampling}

        \State Compute
        $\widetilde{\mathbf A} := \mathbf{A} + U \mathbf{V}^T = (A_1 + UV_1^T,\ldots,A_\ell + UV_\ell^T)$. \label{line:polynomial-ac-to-ac-trace-downs-low-rank-shift}

        \State Compute
        $\delta := \Tr(P(\widetilde{\mathbf A})-P(\mathbf A))$ as described below. \label{line:polynomial-ac-to-ac-trace-downs-Delta}

        \State Compute
        $t_i :=\mathcal{D}(\widetilde{\mathbf A})
        - \delta$. \label{line:polynomial-ac-to-ac-trace-downs-C}
    \EndFor

    \State \Return the most common value among the $t_i$.
\end{algorithmic}
\end{algorithm}

    Clearly the number of oracle calls made by $\mathcal{C}$ is $O(1/\eps^2)$. We want to show that the running time of $\mathcal{C}$ is $O(\ell^3 r n^2 /\eps^2)$. Since the for loop runs $O(1/\eps^2)$ times, it suffices to show that the running time of each step inside the for loop is bounded by $O(\ell^3 r n^2)$. For sampling $U$ and $\vec{V}$, computing $\widetilde{\vec{A}}$, and computing $t_i$, this is very clear. But, we must specify how to compute $\delta$. The key observation is that, as we discussed above, we can write $\delta = \sum_{j=1}^{O(\ell^3)} \Tr(M_{i_{1,j}} M_{i_{2,j}} M_{i_{3,j}})$ for some matrices $M_{k} \in \F_p^{n \times n}$ with the property that for each $j$ at least one of the matrices $M_{i_{1,j}}, M_{i_{2,j}}, M_{i_{3,j}}$ is equal to either $UV_a^T$ or $(UV_a^T)_\downarrow$  for some $a$ or one of their transposes. If one of these matrices is equal to $UV_a^T$ or its transpose, we can compute $\Tr(M_{i_{1,j}} M_{i_{2,j}} M_{i_{3,j}})$ in time $O(n^2 r)$ as in \cref{cor:low_rank_error_term_exactly_what_we_need-2}. If one of these matrices is equal to $(U V_a^T)_\downarrow$ or its transpose, we can compute $\Tr(M_{i_{1,j}} M_{i_{2,j}} M_{i_{3,j}})$ as in \cref{lem:computing-low-rank-down-is-easy} in time $O(n^2 r)$, as needed.

    It remains to show that the resulting algorithm $\mathcal{C}$ succeeds with probability $99/100$, provided that the oracle $\mathcal{D}$ succeeds with probability at least $1/2 + \eps$, as in the theorem statement.
    
    To that end, it suffices to argue that with probability at least $99/100$, we have that $t_i = \Tr(P(\vec{A}))$ for the majority of the values of $i$, where the probability is over the choice of $\vec{A}$, $U$, and $\vec{V}$.

    To that end, let 
    \[
        \mathsf{GOOD} := \left\{ \vec{A} \in (\F_p^{n \times n})^\ell \ : \ \Pr_{U \sim \F_p^{n \times r}, \vec{V} \sim (\F_p^{n \times r})^\ell}[\mathcal{D}(\vec{A} + U\vec{V}^T) = \Tr(P(\vec{A} + U\vec{V}^T))] \geq 1/2 + \eps/2 \right\}
        \; .
    \]
    By \cref{cor:random-low-rank-shift-algorithmic-version}, we see that 
    \[
    \Pr_{\vec{A} \sim (\F_p^{n \times n})^\ell}[\vec{A} \notin \mathsf{GOOD}] \leq 4p^{-2r}/\eps^2 \leq 1/1000
    \; .
    \]
    And, for any fixed $\vec{A}$, if $\vec{A} \in \mathsf{GOOD}$, then it follows immediately that in each iteration of the for loop, we have that $t_i = \Tr(P(\vec{A}))$ with probability at least $1/2 + \eps/2$, where the probability is over the randomness of $\mathcal{D}$ and the choice of $U, \vec{V}$. Since the choice of $U,\vec{V}$ and the randomness of $\mathcal{D}$ are independent in each iteration, it follows from the Chernoff-Hoeffding bound (\cref{lem:Chernoff}) that the probability that $t_i = \Tr(P(\vec{A}))$ for fewer than half of the values of $i$ is at most
    \[
        e^{- \delta^2 \mu/2} < 1/200
        \; ,
    \]
    where 
    $\mu := \ceil{100/\eps^2}(1/2+\eps/2) \geq 50/\eps^2$ is a lower bound on the expected number of correct answers and 
    $\delta := \eps/(1+\eps) \geq \eps/2$ is such that $(1-\delta)(1/2+\eps/2) = 1/2$ . The result then follows by union bound.
\end{proof}

Combining \cref{thm:sac-to-ac-for-degree-three-polynomials-with-downs} with the generic worst-case to average-case reduction for any polynomial in \cref{lemma:WC-to-SAC-polynomials-2} immediately gives the following result.

\begin{theorem}
    \label{thm:wc-ac-for-degree-three-polys-with-downs}
    For any fixed prime $p$ and polynomial $P \in \F_p\langle X_1,\ldots, X_\ell, \cdot_\downarrow, \cdot^T \rangle$ \emph{with degree three}, there is a randomized oracle algorithm $\mathcal{B}$ that takes as input matrices $\vec{M} := (M_1,\ldots, M_\ell) \in (\F_p^{n \times n})^\ell$ and an advantage lower bound $\eps \in (0,1/2)$ and behaves as follows. $\mathcal{B}$ runs in time $O(n^2 \ell^3 \log(1/\eps)/\eps^2)$ and makes $O(1/\eps^2)$ oracle queries to (a possibly randomized oracle) $\mathcal{D} : (\F_p^{n \times n})^\ell \to \F_p$ such that if 
    \[
        \Pr_{\vec{A} \sim (\F_p^{n \times n})^\ell}[\mathcal{D}(\vec{A}) = \Tr(P(\vec{A}))] \geq 1/2 + \eps
        \; ,
    \]
     then for \emph{any} $\vec{M} := (M_1,\ldots, M_\ell) \in (\F_p^{n \times n})^\ell$, 
    \[
        \Pr[\mathcal{B}(\vec{M},\eps) = \Tr(P(\vec{M}))] \geq 2/3
        \; .
    \]
\end{theorem}

\cref{thm:undirected_triangles} now follows as an immediate corollary.

\begin{proof}[Proof of \cref{thm:undirected_triangles}]
    Let $P(X) := X_\downarrow^2 X_\downarrow^T \in \F_2\langle X, \cdot_\downarrow, \cdot^T \rangle$. 
    
    We first make a (trivial) conversion from our algorithm $\mathcal{C}$ that computes $\Delta(G) \bmod 2$ for $G \sim \mathcal{G}(n,1/2)$ to an algorithm $\mathcal{C}'$ that computes $\Tr(P(A))$ for $A \sim \F_2^{n \times n}$ with the same probability. To that end, let $\mathcal{C}'$ be the algorithm that takes as input a matrix $A \sim \F_2^{n \times n}$, and does the following. It sets $A_G$ to be the unique adjacency matrix of an undirected graph $G$ with the property that $A_{\downarrow} = (A_G)_{\downarrow}$ (i.e., by setting the diagonal to be zero and setting the upper-triangular part of $A_G$ to be equal to the transpose of the lower-triangular part of $A$). Notice that if $A \sim \F_2^{n \times n}$, then $A_G$ is distributed exactly as the adjacency matrix of $G \sim \mathcal{G}(n,1/2)$. And, notice that $\Tr(P(A)) = \Tr(P(A_G)) = \Delta(G) \bmod 2$. It follows that $\mathcal{C}'$ correctly computes $\Tr(A_\downarrow^2 A_\downarrow^T)$ with probability at least $1/2 + \eps$ for $A \sim \F_2^{n \times n}$.

    The result then follows by plugging $p = 2$, $P$, and $\mathcal{C}'$ into \cref{thm:wc-ac-for-degree-three-polys-with-downs} to obtain a worst-case algorithm for computing the trace of $P$ and recalling that $\Tr(P(A_H)) = \Delta(H) \bmod 2$ for any undirected graph $H$.
\end{proof}

\section{Worst-Case to Approximate Average-Case Reductions}
In this section, we show worst-case to approximate average-case reductions for the problems of matrix multiplication, matrix inversion, and computing an arbitrary matrix polynomial in $O(1)$ variables. All three reductions run in $\widetilde{O}(n^2)/\eps^2$ field operations and make $O(1/\eps^2)$ oracle queries.

\subsection{Matrix multiplication}\label{app:fast-approx-reduction-mm}

\begin{theorem}[Optimal worst-case to approximate average-case reduction for matrix multiplication]\label{theorem:approx-MM}
    Fix a prime $p$, and let $\F = \F_p$.
    There is a randomized oracle algorithm $\B$ that takes as input matrices $M_1, M_2 \in \F^{n \times n}$ and $\eps \in (0,1-1/p)$ and behaves as follows. $\B$ runs in time $\widetilde{O}(n^2) \cdot \log(p)/\eps^2$ and makes $O(\log(p)/\eps^2)$ oracle queries to an average-case matrix multiplication oracle $\D : \F^{n \times n}\times \F^{n \times n} \to \F^{n \times n}$. If $\D$ satisfies
    \begin{equation*}
        \E_{M_1,M_2 \sim \F^{n \times n}}[\agr(\D(M_1,M_2), M_1M_2)] \geq \frac{1}{p} + \eps\;,
    \end{equation*}
    then for all inputs $M_1, M_2 \in \F^{n \times n}$ to $\B$ we have
    \begin{equation*}
        \Pr[\B(M_1,M_2) = M_1 M_2] \geq 2/3 \;.
    \end{equation*}
    In particular, if there exists an algorithm $\D$ that runs in time $T(n)$ and satisfies 
    $\E_{M_1,M_2 \sim \F^{n \times n}}[\agr(\D(M_1,M_2), M_1M_2)] \geq \frac{1}{p} + \eps$,
    then there exists a randomized algorithm $\B$ that multiplies matrices in the worst case that runs in time $O(T(n) \log(p) /\eps^2)+\widetilde{O}(n^2) \cdot \log(p) /\eps^2$.
\end{theorem}

We present the reduction in two steps, described below. For the remainder of the section let $\tau \geq 1/200$ be the parameter from \cref{thm:decodable-code}, and let $\eta = \tau^2/2$.

\begin{lemma}\label{lemma:MM-.01-agr-to-.99-agr}
    There is a randomized oracle algorithm $\C$ that takes as input matrices $M_1,M_2 \in \F_p^{n \times n}$ and $\eps \in (0,1-1/p)$ and behaves as follows. The algorithm $\C$ runs in time $O(n^2 \log(p) \log(1/\eps)/\eps^2)$, makes $O(\log(p) /\eps^2)$ oracle queries to an average-case matrix multiplication oracle $\D : \F^{n \times n}\times \F^{n \times n} \to \F^{n \times n}$. If $\D$ satisfies
    \begin{equation*}
        \E_{M_1,M_2 \sim \F^{n \times n}}[\agr(\D(M_1,M_2), M_1M_2)] \geq \frac{1}{p} + \eps\;,
    \end{equation*}
    then
    \begin{equation*}
        \E_{M_1,M_2 \sim \F^{n \times n}}[\agr(\C(M_1,M_2), M_1M_2)] \geq 1-\eta \;.
    \end{equation*}
\end{lemma}

\begin{lemma}\label{lemma:MM-.99-agr-to-worst-case}
    There is a randomized oracle algorithm $\B$ that takes as input matrices $M_1,M_2 \in \F^{n \times n}$ and behaves as follows. The algorithm $\B$ runs in time $\tilde{O}(n^2)$ and makes $O(1)$ oracle queries to an average-case matrix multiplication oracle $\C : \F^{n \times n}\times \F^{n \times n} \to \F^{n \times n}$. If $\C$ satisfies
    \begin{equation*}
        \E_{M_1,M_2 \sim \F^{n \times n}}[\agr(\C(M_1,M_2), M_1M_2)] \geq 1-\eta \;,
    \end{equation*}
    then for all inputs $M_1, M_2 \in \F_p^{n \times n}$ to $\B$ we have
    \begin{equation*}
        \Pr[\B(M_1,M_2) = M_1 M_2] \geq 2/3 \;.
    \end{equation*}
\end{lemma}

Clearly, \cref{theorem:approx-MM} follows from \cref{lemma:MM-.01-agr-to-.99-agr} and \cref{lemma:MM-.99-agr-to-worst-case}. Below we prove the two lemmas.

\begin{proof}[Proof of \cref{lemma:MM-.01-agr-to-.99-agr}]
A natural idea for constructing $\C$ is for an input $(M_1,M_2)$ to run $\D(M_1,M_2)$ (or its BLR-style self correction) several times, and take the plurality vote in each entry. Intuitively, the guarantee about $\D$ says that for a random entry $(i,j)$ the output matrix satisfies $\Pr_{M_1,M_2}[\D(M_1,M_2)_{i,j} = (M_1M_2)_{i,j}] \geq 1/p+\eps$, which, we could hope, implies that $\D(M_1,M_2)_{i,j}$ outputs the correct answer $(M_1M_2)_{i,j}$ with a higher probability than any incorrect answer.
While this works for $p=2$, for $p\geq 3$ this naive attempt is not quite true in general. For example, it could be that $\D(M_1,M_2)$ returns the correct answer in each entry $(i,j)$ with probability $1/p+\eps$ and returns zero with probability $1-1/p-\eps$ which is greater than $1/p+\eps$.

We implement the idea above, by showing that $\D$ can be converted into an oracle algorithm $\D'$ in a way that in each entry $(i,j)$ the algorithm $\D'$ outputs the correct answer with probability $1/p+\eps$, and outputs any incorrect answer with probability less than $1/p$.

\begin{claim}[Random Permutations and scalar multiplications~\cite{GSS24}~\cite{VZ26}]\label{claim:MM-random-permutations}
    There is a randomized oracle algorithm $\D'$ that takes as input matrices $M_1,M_2 \in \F^{n \times n}$ and $\eps \in (0,1-1/p)$ , runs in time $O(n^2)$ makes one oracle query to $\D$ from \cref{lemma:MM-.01-agr-to-.99-agr}, and for every $(i,j)$ has the following guarantees:
    \begin{itemize}
        \item $\Pr_{M_1,M_2 \sim \F^{n \times n}}[\D'(M_1,M_2)_{i,j} = (M_1M_2)_{i,j}] \geq \frac{1}{p} + \eps$,
        \item $\Pr_{M_1,M_2 \sim \F^{n \times n}}[\D'(M_1,M_2)_{i,j} = (M_1M_2)_{i,j} + k] < \frac{1}{p}$
        for all $k \neq 0$.
    \end{itemize}
\end{claim}
\begin{proof}
    The algorithm $\D'$ given a pair of matrices $M_1,M_2 \in \F^{n \times n}$ as an input, samples two uniformly random permutation matrices $P$ and $Q$ and a uniformly random element from $\lambda \in \F\setminus{\{0\}}$, and outputs $\lambda^{-1}P^{-1}\D(\lambda P M_1,M_2 Q) Q^{-1}$.

    Clearly the running time of $\D'$ is $O(n^2)$, since $P$ and $Q$ are permutation matrices and $\lambda$ is a scalar. 

    For the proof of correctness, denote $\bar{M_1} = \lambda P \cdot M_1$ and $\bar{M_2}=M_2 \cdot Q$, and observe that for uniformly random $M_1,M_2 \sim \F^{n \times n}$, the matrices $\bar{M_1}$ and $\bar{M_2}$ are uniformly random, and $\lambda \sim \F\setminus\{0\}$ and $P,Q$ are independent of $\bar{M_1}, \bar{M_2}$.

    Consider the matrix $\Bar{E}=\D(\bar{M_1},\bar{M_2})-\bar{M_1}\bar{M_2}$. Note that since $\bar{M_1}$ and $\bar{M_2}$ are also uniformly random, for a uniformly random $i,j \sim [n]$ we have $\Pr[\bar{E}_{i,j} = 0] \geq 1/p+\eps$. Denote $E=P^{-1}\bar{E}Q^{-1}$ so that
    \begin{equation*}
        \D'(M_1,M_2) = M_1M_2 + \lambda^{-1} E \;.
    \end{equation*}
    Since $P$ and $Q$ are independent of $\bar{E}$, we have $\Pr[E_{i,j}=k] = \Pr[\bar{E}_{\pi(i),\sigma(j)} = k]$, where $\pi$ is uniformly random permutation of the rows corresponding to $P^{-1}$, and $\sigma$ is uniformly random permutation of the columns corresponding to $Q^{-1}$. In particular, for $k=0$ we have
    \begin{equation*}
        \Pr[E_{i,j}=0] = \Pr[\bar{E}_{\pi(i),\sigma(j)} = 0] \geq 1/p+\eps.
    \end{equation*}

    \medskip

    Now, fix a coordinate $(i,j) \in [n] \times [n]$, and observe that
    \begin{equation*}
        \Pr[\D'(M_1,M_2)_{i,j} = (M_1M_2)_{i,j}] = \Pr[\lambda^{-1}E_{i,j}=0] = \Pr[E_{i,j}=0] \geq 1/p+\eps,
    \end{equation*}
    where the second equality holds because $\lambda \neq 0$.

    Next, let $k \in \F \setminus \{0\}$. Then
    \begin{equation*}
        \Pr[\D'(M_1,M_2)_{i,j} = (M_1M_2)_{i,j} + k]
        = \Pr[\lambda^{-1}E_{i,j} = k]
        = \Pr[\bar{E}_{\pi(i),\sigma(j)}=\lambda k].
    \end{equation*}
    Since $k \neq 0$, and $\lambda$ is distributed uniformly in $\F \setminus\{0\}$,
    and independent of $\bar{E}$ and $P,Q$ we have
    \begin{equation*}
        \Pr[\D'(M_1,M_2)_{i,j} = (M_1M_2)_{i,j} + k] = \Pr[\bar{E}_{\pi(i),\sigma(j)}=\lambda k] = \frac{1-\Pr[\bar{E}_{\pi(i),\sigma(j)} = 0]}{p-1} \leq \frac{1 - (1/p+\eps)}{p-1} < 1/p,
    \end{equation*}
    as required. This completes the proof of \cref{claim:MM-random-permutations}.
\end{proof}

We strengthen the guarantee of $\D'$ by defining an algorithm $\C'$ with the following guarantees.
\begin{claim}\label{claim:MM-most-inputs-advantage}
    There exists a randomized oracle algorithm $\C'$ that takes as an input a pair of matrices $M_1,M_2 \in \F^{n \times n}$, runs in $O(n^2 \log(1/\eps))$ time, makes one oracle query to $\D'$ from \cref{claim:MM-random-permutations} and has the following guarantee:

    For all $(i,j) \in [n] \times [n]$ there exists a subset $\mathcal{I} \seq \F^{n \times n} \times \F^{n \times n}$ of density $\frac{\abs{\mathcal{I}}}{p^{2n^2}} \geq 1-\eta/2$ such that for all inputs $(M_1,M_2) \in \mathcal{I}$ it holds that
    \begin{itemize}
        \item $\Pr[\C'(M_1,M_2)_{i,j} = (M_1M_2)_{i,j}] \geq 1/p + 3\eps/4$,
        \item $\Pr[\C'(M_1,M_2)_{i,j} = (M_1M_2)_{i,j} + k] \leq 1/p + \eps/4$ for all $k\neq 0$.
    \end{itemize}
\end{claim}
\begin{proof}
    Given an input $(M_1,M_2)$ the algorithm $\C'$ samples $U,V_1,V_2 \in \F^{n \times r}$, defines $\mathbf{M_1} = M_1 + UV_1^T$ and $\mathbf{M_2} = M_2 + UV_2^T$ and returns
    \begin{equation*}
        \C'(M_1,M_2) = \D'(\mathbf{M_1},\mathbf{M_2}) - \Delta \;,
    \end{equation*}
    where $\Delta = M_1 \cdot UV_2^T + UV_1^T M_2 + UV_1^T \cdot UV_2^T$.

    Note that for $r = O(\log_p(1/\eps))$ we can compute $\Delta$ in time $O(rn^2) = O(n^2 \log_p(1/\eps))$, and if $\D'(\mathbf{M_1},\mathbf{M_2})_{i,j} = (\mathbf{M_1}\mathbf{M_2})_{i,j}$, then $\C'(M_1,M_2)$ outputs the correct answer in the entry $(i,j)$.

    To prove the correctness guarantee fix $(i,j)$, and define $f_0(A,B) = \Pr[\D'(A,B)_{i,j} = (AB)_{i,j}]$.
    Then $\E_{A,B}[f_0(A,B)] \geq 1/p + \eps$, and by \cref{lem:random-low-rank-shift-general} for at least $1 - \frac{p^{-2r}}{(\eps/4)^2}$-fraction of pairs of matrices $(M_1,M_2) \in \F^{n \times n} \times \F^{n \times n}$ it holds that $\E_{U,V_1,V_2}[f_0(\vec{M_1},\vec{M_2})] \geq 1/p + 3\eps/4$.
    Hence
    \begin{equation*}
        \Pr[\C'(M_1,M_2)_{i,j} = (M_1M_2)_{i,j}]
        = \Pr[\D'(\vec{M_1},\vec{M_2})_{i,j} = (\vec{M_1}\vec{M_2})_{i,j}]
        = \E_{U,V_1,V_2}[f_0(\vec{M_1},\vec{M_2})]
        \geq \frac{1}{p} + \frac{3\eps}{4} \;.
    \end{equation*}
    Analogously, for $k \neq 0$ define $f_k(A,B) = \Pr[\D'(A,B)_{i,j} = (AB)_{i,j}+k]$. Then $\E_{A,B}[f_k(A,B)] \leq 1/p$, and by \cref{lem:random-low-rank-shift-general} for at least $1 - \frac{p^{-2r}}{(\eps/4)^2}$-fraction of pairs of matrices $(M_1,M_2) \in \F^{n \times n} \times \F^{n \times n}$ it holds that $\E_{U,V_1,V_2}[f_k(\vec{M_1},\vec{M_2})] \leq 1/p + \eps/4$.
    Therefore,
    \begin{equation*}
        \Pr[\C'(M_1,M_2)_{i,j} = (M_1M_2)_{i,j} + k]
        = \Pr[\D'(\vec{M_1},\vec{M_2})_{i,j} = (\vec{M_1}\vec{M_2})_{i,j} + k]
        = \E_{U,V_1,V_2}[f_k(\vec{M_1},\vec{M_2})]
        \leq \frac{1}{p} + \frac{\eps}{4} \;.
    \end{equation*}
    Taking the union bound we get that for $\geq 1 - p \cdot \frac{p^{-2r}}{(\eps/4)^2} > 1-\eta/2$ fraction of the input $(M_1,M_2)$ all the probabilities above hold for $r = \log_p(1/\eps) + O(\log_p(1/\eta))$.
    This completes the proof of \cref{claim:MM-most-inputs-advantage}.
\end{proof}

Finally, given $\C'$ as in \cref{claim:MM-most-inputs-advantage} the algorithm $\C$ on an input $M_1,M_2$, invokes $\C'(M_1,M_2)$ for $T = \ceil{K \cdot \log(p)/\eps^2}$ times for some sufficiently large $K$, and for each entry $(i,j)$ returns the most frequent answer.

By the guarantees of \cref{claim:MM-most-inputs-advantage}, for each entry $(i,j)$ 
and every $(M_1,M_2)$ in the corresponding set $\mathcal{I} \seq \F^{n \times n} \times \F^{n \times n}$ of density $\frac{\abs{\mathcal{I}}}{p^{2n^2}} \geq 1-\eta/2$ the probability that at least $1/p+2\eps/3$ fraction of the repetitions return $(M_1M_2)_{i,j}$ is at least $1-e^{-C_1 T \eps^2}$.
On the other hand, the probability that any value other than $(M_1M_2)_{i,j}$ is returned in at least $1/p+\eps/3$ fraction of the repetitions is at most $(p-1) \cdot e^{-C_2T \eps^2}$.
Therefore, if the number of repetitions is $T = \ceil{K \cdot \log(p)/\eps^2}$ with a sufficiently large $K$, then for every $(i,j)$ and $(M_1,M_2) \in \mathcal{I}$ we have
\begin{equation*}
    \Pr[\C(M_1,M_2)_{i,j} = (M_1M_2)_{i,j}] \geq 1-e^{-C_1T \eps^2} - (p-1) \cdot e^{-C_2 T \eps^2} > 1-\eta/2 \;.
\end{equation*}
Therefore, $\E_{M_1,M_2}[\agr(\C(M_1,M_2), M_1M_2)] \geq (1-\eta/2) \cdot (1-\eta/2) > 1-\eta$, as required.
\end{proof} 

We now turn to the proof of \cref{lemma:MM-.99-agr-to-worst-case}.

\begin{proof}[Proof of \cref{lemma:MM-.99-agr-to-worst-case}]
Given an oracle $\C$ with the guarantee that $\E_{M_1,M_2}[\agr(\C(M_1,M_2), M_1M_2)]$ is close to 1, we design a worst-case algorithm $\B$ for matrix multiplication as follows.
The proof essentially follows the idea of applying left-right encoding to the matrix $M_1M_2$ from~\cite{HS25i}, though in our setting of $(1-\eta)$ agreement, parts of the argument are significantly simplified.
    
Let $C \colon \F^n \to \F^N$ be the error-correcting code from \cref{thm:decodable-code}, and let $G \in \F^{N \times n}$ be its generating matrix, i.e. $C(x)=Gx$. 

Given the algorithm $\C$, we design $\B$ as follows.
Given two matrices $M_1,M_2 \in \F^{n \times n}$, consider the matrices $M_1' = GM_1 \in \F^{N \times n}$ and $M_2' = M_2G^T \in \F^{n \times N}$. Since $C$ is encodable in time $\widetilde{O}(n)$, the matrices $M_1'$ and $M_2'$ are computable in time $\widetilde{O}(n^2)$.

Note that for each $i \in [n]$ the $i$th column of $M_1'$ is the encoding of the $i$th column of $M_1$, and the $i$th row of $M_2'$ is the encoding of the $i$th row of $M_2$. Furthermore, since $G$ has a full rank partition (see~\cref{def:full-rank-partition}), we can write
\begin{equation*}
    M_1' = G \cdot M_1 = \begin{bmatrix} M_1^{(1)} \\  M_1^{(2)} \\ \vdots \\  M_1^{(k)} \end{bmatrix}
    \quad \text{and} \quad 
    M_2' = M_2 \cdot G^T = \begin{bmatrix}  M_2^{(1)} \, M_2^{(2)} \, \dots \, M_2^{(k)} \end{bmatrix}
\end{equation*}
for $k = N/n$, where the partition $\{G_1,\dots,G_k\}$ corresponds to the full rank partition of $G$, i.e. $M_1^{(i)}=G_iM_1$ and $M_2^{(j)}=M_2G_j^T$. In particular, if $M_1$ and $M_2$ are distributed uniformly in $\F^{n \times n}$, it follows that each $M_1^{(i)}$ and $M_2^{(j)}$ is also distributed uniformly at random.

Next, we apply $\C$ on each pair $(M_1^{(i)}, M_2^{(j)})$, obtaining $k^2$ matrices, which will be convenient to present as an $N \times N$ matrix
\begin{equation*}
    D = 
    \begin{bmatrix}
        D_{1,1} & D_{1,2} & \dots & D_{1,k} \\
        D_{2,1} & D_{2,2} & \dots & D_{2,k} \\
         \dots  & \dots  & \dots  & \dots \\
        D_{k,1} & D_{k,2} & \dots & D_{k,k}
    \end{bmatrix}\;,
\end{equation*}
where $D_{i,j}$ is the output of $\C(M_1^{(i)}, M_2^{(j)})$.\footnote{Note that if $\C$ computed all the multiplications correctly, then the resulting $N \times N$ matrix would be equal to $G \cdot M_1 \cdot M_2 \cdot G^T$.}

Next, consider a uniformly random pair $M_1,M_2$. Since each $M_1^{(i)}$ and $M_2^{(j)}$ are distributed uniformly in $\F^{n \times n}$, it follows that the expected fraction of correct entries in $D$ is at least $1-\eta= 1-\frac{\tau^2}{2}$.
By Markov's inequality (\cref{lem:Markov}) with probability at least $1/2$ the fraction of correct entries in $D$ is at least $1-\tau^2$,
where the randomness is over the choices of the random matrices $M_1,M_2$ and the randomness of $\C$.
We show below that whenever this event happens, we can recover the product $M_1M_2$ exactly.

\begin{claim}\label{claim:MM-recover-MM-from-D}
    If $D$ agrees with the correct encoding in at least $(1-\tau^2)$ fraction of the entries, we can recover $M_1 M_2$ from $D$ in $\tilde{O}(n^2)$ time.
\end{claim}
\begin{proof}
    It will be convenient to view the matrix $D$ as a corrupted encoding of the product $M_1 M_2$. Specifically, given the matrix $M_1M_2\in \F^{n \times n}$, we first apply the left-right multiplication on it, obtaining the matrix $G \cdot M_1M_2 \cdot G^T\in \F^{N \times N}$, and then corrupting $\leq \tau^2$-fraction of entries. Our goal is to decode $M_1M_2$ from $D$.
    
    \medskip
    
    We start the decoding by first computing a noisy version of $G \cdot M_1M_2$, i.e., by decoding the multiplication on the right.
    
    Since $D$ has at least $(1-\tau^2)$ fraction of correct entries, it follows that at least $(1-\tau)N$ rows of $D$ have at least $(1-\tau)$ fraction of correct entries. Denote the set of these rows by $R \seq [N]$.
    
    Observe that we can view the matrix $G \cdot M_1M_2 \cdot G^T$ as the matrix $GM_1M_2$, and then applying the encoding $C$ on each row of $GM_1M_2$.
    We apply the decoding algorithm of $C$ on each row of $G \cdot M_1M_2 \cdot G^T$.
    Since the decoding algorithm decodes from radius up to $\tau$, for each row $i \in R$ we obtain the $i$th row of $GM_1M_2$. 
    
    This gives us an $N \times n$ matrix $D'$ such that for every $i \in R$, the $i$'th row of the matrix is equal to the corresponding row in $G \cdot M_1M_2$. (It is worth emphasizing that we do not know which rows actually belong to $R$ and have no guarantee about the rows outside $R$.)
    
    \medskip
    
    Similarly, since each column of $G \cdot M_1M_2$ is the encoding of the corresponding column of $M_1M_2$, we can decode each column of $D'$ separately. Observe that in each column, the $(1-\tau)$-fraction of entries corresponding to $R$ hold the correct values of the encoding of that column. Hence, by running the decoding procedure on each column of $D'$ (which is a corrupted version of $G \cdot M_1M_2$), we obtain the matrix whose $j$'th column is equal to the $j$'th column of $M_1M_2$. In other words, we recover $M_1M_2$.
\end{proof}
    
By \cref{claim:MM-recover-MM-from-D} above, with probability at least $1/2$ over the random choice of the inputs $(M_1,M_2)$ and the randomness of the algorithm, we correctly compute the product $M_1M_2$. As for the running time of the reduction, it clearly makes $O(k^2) = O(1)$ calls to $\C$ and runs in time $\tilde{O}(n^2)$, as required.

By combining \cref{claim:MM-recover-MM-from-D} with the worst-case to exact average-case reduction~\cref{corollary:exact-MM} with $\alpha = 1/2$, we get the desired reduction.
This concludes the proof of \cref{lemma:MM-.99-agr-to-worst-case}.
\end{proof}

\subsection{Matrix inversion}\label{app:fast-approx-reduction-inverse}

In this section, we show an optimal worst-case to approximate average-case reduction for matrix inversion.

\begin{theorem}[Optimal worst-case to approximate average-case reduction for matrix inversion]\label{theorem:approx-inverse}
    Fix a prime $p$, and let $\F = \F_p$.
    There is a randomized oracle algorithm $\mathcal{B}$ that takes as input a matrix $M \in \GL_n(\F)$ and $\eps \in (0,1-1/p)$ and behaves as follows. $\mathcal{B}$ runs in time $\widetilde{O}(n^2) \log(p)/\eps^2$ and makes $O(\log(p)/\eps^2)$ oracle queries to an average-case matrix inversion oracle $\D : \GL_n(\F) \to \F^{n \times n}$. If $\D$ satisfies
    \begin{equation*}
        \E_{M \sim \GL_n(\F)}[\agr(\D(M), M^{-1})] \geq \frac{1}{p} + \eps\;,
    \end{equation*}
    then for any input $M \in \GL_n(\F)$ to $\B$ we have
    \begin{equation*}
        \Pr[\B(M) = M^{-1}] \geq 2/3 \;.
    \end{equation*}
    In particular, if there exists an algorithm $\D$ that runs in time $T(n)$ and satisfies 
    $\E_{M \sim \GL_n(\F)}[\agr(\D(M), M^{-1})] \geq \frac{1}{p} + \eps$,
    then there exists a randomized algorithm $\B$ that computes the inverse of a matrix in the worst case that runs in time $O(T(n) \log(p)/\eps^2)+\widetilde{O}(n^2)\log(p)/\eps^2$.
\end{theorem}

Similarly to the proof for matrix multiplication the reduction works in two steps. 
We again let $\tau \geq 1/200$ be the parameter from \cref{thm:decodable-code}, and let $\eta = \tau^2/2$.

\begin{lemma}\label{lemma:inv-.01-agr-to-.99-agr}
    There is a randomized oracle algorithm $\C$ that takes as input a matrix $M \in \GL_n(\F)$ and $\eps \in (0,1-1/p)$ and behaves as follows. The algorithm $\C$ runs in time $O(n^2 \log(p)\log(1/\eps)/ \eps^2)$, makes $O(\log(p)/\eps^2)$ oracle queries to an average-case matrix inversion oracle $\D : \GL_n(\F) \to \F^{n \times n}$. If $\D$ satisfies
    \begin{equation*}
        \E_{M \sim \GL_n(\F)}[\agr(\D(M), M^{-1})] \geq \frac{1}{p} + \eps\;,
    \end{equation*}
    then
    \begin{equation*}
        \E_{M \sim \GL_n(\F)}[\agr(\C(M), M^{-1})] \geq 1-\eta \;.
    \end{equation*}
\end{lemma}

\begin{lemma}\label{lemma:inv-.99-agr-to-worst-case}
    There is a randomized oracle algorithm $\B$ that takes as an input a matrix $M \in \GL_n(\F)$ and behaves as follows. The algorithm $\B$ runs in time $\tilde{O}(n^2)$, makes $O(1)$ oracle queries to an average-case matrix inversion oracle $\C : \GL_n(\F) \to \F^{n\times n}$. If $\C$ satisfies
    \begin{equation*}
        \E_{M \sim \GL_n(\F)}[\agr(\C(M), M^{-1})] \geq 1-\eta \;,
    \end{equation*}
    then for any input $M \in \GL_n(\F)$ to $\B$ we have
    \begin{equation*}
        \Pr[\B(M) = M^{-1}] \geq 2/3 \;.
    \end{equation*}
\end{lemma}

\begin{proof}[Proof of \cref{lemma:inv-.01-agr-to-.99-agr}]
    The proof is analogous to the proof of \cref{lemma:MM-.01-agr-to-.99-agr}.
    We start with the following analogue of \cref{claim:MM-random-permutations}.
    \begin{claim}\label{claim:inv-random-permutations}
    There is a randomized oracle algorithm $\D'$ that takes as an input a matrix $M \in \GL_n(\F)$ and $\eps \in (0,1-1/p)$ , runs in time $O(n^2)$ and makes one oracle query to $\D$ from \cref{lemma:inv-.01-agr-to-.99-agr}, and for every $(i,j)$ has the following guarantees:
    \begin{itemize}
        \item $\Pr_{M \sim \GL_n(\F)}[\D'(M)_{i,j} = (M^{-1})_{i,j}] \geq \frac{1}{p} + \eps$,
        \item $\Pr_{M \sim \GL_n(\F)}[\D'(M)_{i,j} = (M^{-1})_{i,j} + k] \leq \frac{1}{p}$ for all $k \neq 0$.
    \end{itemize}
    \end{claim}
    \begin{proof}
        On an input $M$, the algorithm $\D'$ samples two permutation matrices $P$, $Q$ and a uniformly random element $\lambda \in \F \setminus {\{0\}}$, and it returns $\D'(M) = \lambda P\mathcal{D}(\lambda QMP)Q$. 
    
        Similarly to \cref{claim:MM-random-permutations}, we notice that for a uniformly random $M \sim \GL_n(\F)$ the random $\lambda,P,Q$ and $\bar{M} = \lambda QMP$ are jointly independent. 
        Therefore, if we define $\bar{E} = \D(\bar{M}) - \bar{M}^{-1}$ and let $E = P \bar{E} Q$, then
        \begin{equation*}
            \D'(M) = M^{-1} + \lambda E.
        \end{equation*}
        Since $P$ and $Q$ are independent of $\bar{E}$, we have $\Pr[E_{i,j}=k] = \Pr[\bar{E}_{\pi(i),\sigma(j)} = k]$, where $\pi$ is uniformly random permutation of the rows corresponding to $P$, and $\sigma$ is uniformly random permutation of the columns corresponding to $Q$. In particular, for $k=0$ we have
        \begin{equation*}
            \Pr[E_{i,j}=0] = \Pr[\bar{E}_{\pi(i),\sigma(j)} = 0] \geq 1/p+\eps \;.
        \end{equation*}
        
        \medskip
    
        Now, fix a coordinate $(i,j) \in [n] \times [n]$, and observe that
        \begin{equation*}
            \Pr[\D'(M)_{i,j} = (M^{-1})_{i,j}] = \Pr[\lambda E_{i,j}=0] = \Pr[E_{i,j}=0] \geq 1/p+\eps,
        \end{equation*}
        where the second equality holds because $\lambda \neq 0$.
    
        Next, for $k \neq 0$ we have
        \begin{equation*}
            \Pr[\D'(M)_{i,j} = (M^{-1})_{i,j} + k]
            = \Pr[\lambda E_{i,j}=k]
            = \Pr[\bar{E}_{\pi(i),\sigma(j)}=\lambda^{-1} k].
        \end{equation*}
        Since $k \neq 0$, and $\lambda$ is distributed uniformly in $\F \setminus\{0\}$,
        and independent of $\bar{E}$ and $P,Q$ we have
        \begin{equation*}
            \Pr[\D'(M)_{i,j} = (M^{-1})_{i,j} + k] = \Pr[\bar{E}_{\pi(i),\sigma(j)}=\lambda^{-1} k] = \frac{1-\Pr[\bar{E}_{\pi(i),\sigma(j)} = 0]}{p-1} \leq \frac{1 - (1/p+\eps)}{p-1} < 1/p,
        \end{equation*}
        as required.
    \end{proof}

    Next, we convert  $\D'$ into an algorithm $\C'$ with the following stronger guarantee.
    \begin{claim}\label{claim:MM-inv-inputs-advantage}
        There exists a randomized oracle algorithm $\C'$ that takes as an input an invertible matrix $M \in \GL_n(\F)$, runs in $O(n^2\log(1/\eps))$ time, makes one oracle query to $\D'$ from \cref{claim:inv-random-permutations} and has the following guarantee:

        For all $(i,j) \in [n] \times [n]$ there exists a subset $\mathcal{I} \seq \GL_n(\F)$ of density $\frac{\abs{\mathcal{I}}}{\abs{GL_n(\F)}} \geq 1-\eta/2$ such that for all inputs $M \in \mathcal{I}$ we have
        \begin{itemize}
            \item $\Pr[\C'(M)_{i,j} = (M^{-1})_{i,j}] \geq 1/p + 3 \delta\eps/4$,
            \item $\Pr[\C'(M)_{i,j} = (M^{-1})_{i,j} + k] \leq 1/p + \delta\eps/4$ for all $k \neq 0$,
        \end{itemize}
        where $\delta = \frac{\abs{\GL_n(\F)}}{p^{n^2}} \geq 1/4$.
    \end{claim}
    \begin{proof}
        The proof uses the following variant of Woodbury matrix identity,
        which holds for all $A \in \GL_n(\F)$ and $U,V \in \F^{n \times r}$ such that
        $I_r + V^T A U \in \F^{r \times r}$ is invertible.
        \begin{equation}\label{eq:woodruby-2}
            A^{-1} = (A + AUV^T A)^{-1} + U(I_r + V^T AU)^{-1}V^T \;.
        \end{equation}
        We remark that if $I_r + V^T AU$ is invertible then $I_n + UV^TA \in \F^{n \times n}$ is also invertible.

        The algorithm $\C'$ is defined as follows.
        Given an input matrix $M \in \GL_n(\F)$, the algorithm $\C'$ samples $U,V \in \F^{n \times r}$, and computes $I_r + V^TMU$.
        If $I_r + V^T M U$ is invertible it computes $\vec{M} = M \cdot (I_n + UV^T M)$ and $\Delta = U(I_r + V^T M U)^{-1} V^T$, and returns
        \begin{equation*}
            \C'(M) = \D'(\vec{M}) + \Delta \;.
        \end{equation*}
        Otherwise (if $I_r + V^TMU$ is not invertible), $\C'$ returns a uniformly random matrix in $\F^{n \times n}$.

        \medskip

        Note that $\C'(M)$ makes one oracle call to $\D'$. Computing $\vec{M}$ and $\Delta$ can be done in total $O(n^2r)$ time, which dominates the total running time.
        
        \medskip

        For the analysis of correctness we define the function $f_k$ for every $k \in \F$ as follows
        \begin{equation*}
            f_k(A) =
            \begin{cases}
                \Pr[\D'(A)_{i,j} = (A^{-1})_{i,j} + k]    & \text{ if } A \in \GL_n(\F) \\
                1/p    & \text{ otherwise. }
            \end{cases}
        \end{equation*}
        Then, $\E_{A \sim \F^{n \times n}}[f_0(A)] \geq \delta \cdot (1/p + \eps) + (1-\delta) \cdot 1/p = 1/p + \delta \eps$;
        and $\E_{A \sim \F^{n \times n}}[f_k(A)] \leq 1/p$ for all $k \neq 0$.
        
        Using the fact that for any fixed $M$ the distribution of $\vec{M}$ is exactly equal to the distribution of $M + UV^T$, the same proof outline as in \cref{claim:MM-most-inputs-advantage}, shows that $\C'$ satisfies the desired guarantees, namely that for most%
        \footnote{\cref{lem:random-low-rank-shift-general} guarantees at least $1 -\frac{p^{-2r}}{(\delta\eps/4)^2}$ fraction of  matrices $M \in \F^{n \times n}$, while in our claim we only care about $M \in \GL_n(\F)$, which incurs a multiplicative factor of $1/\delta$ in the error term. However, since $\delta > 1/4$, we can increase $r$ and the claim still holds as is.}
        $M \in \GL_n(\F)$ it holds that
        \begin{equation*}
            \Pr[\C'(M)_{i,j} = (M^{-1})_{i,j}]
            = \Pr[\D'(\vec{M})_{i,j} = (\vec{M}^{-1})_{i,j}]
            = \E_{U,V}[f_0(\vec{M})]
            \geq \frac{1}{p} + \frac{3\delta \eps}{4} \;,
        \end{equation*}
        and for all $k \neq 0$ we have
        \begin{equation*}
            \Pr[\C'(M)_{i,j} = (M^{-1})_{i,j} + k]
            = \Pr[\D'(\vec{M})_{i,j} = (\vec{M}^{-1})_{i,j} + k] 
            = \E_{U,V}[f_k(\vec{M})]
            \leq \frac{1}{p} + \frac{\delta \eps}{4} \;.
        \end{equation*}
        We omit the exact details, as they are identical to the proof of \cref{claim:MM-most-inputs-advantage}.
        \end{proof}

    Finally, we convert $\C'$ into an oracle algorithm $\C$ satisfying $\E_{M \sim \GL_n(\F)}[\agr(\C(M), M^{-1})] \geq 1-\eta$ by repeatedly calling $\C'(M)$ for $O(\log(p)/\eps^2)$ times, and for each entry $(i,j)$ returning the most frequent answer.
    The details are exactly the same as in the proof of \cref{lemma:MM-.01-agr-to-.99-agr}, and we omit them here.
\end{proof}

\begin{proof}[Proof of \cref{lemma:inv-.99-agr-to-worst-case}]
    
    The reduction is analogous to the reduction for matrix multiplication described in~\cref{lemma:MM-.99-agr-to-worst-case}, which follows the idea of left-right encoding of~\cite{HS25i}.

    Let $C \colon \F^n \to \F^N$ be the error-correcting code from \cref{thm:decodable-code}, and let $G \in \F^{N \times n}$ be its generating matrix, i.e. $C(x)=Gx$. Since $G$ has a full-rank partition, it can be viewed as a matrix consisting of $k$ blocks
    \begin{equation*}
        G = \begin{bmatrix} G_1 \\ G_2 \\ \vdots \\ G_k \end{bmatrix},
    \end{equation*}
    where each $G_i \in \F^{n \times n}$ is a full-rank matrix.

    Given the algorithm $\C$, we design $\B$ as follows. On an input matrix $M\in \GL_n(\F)$, we consider the matrices $M_{ij} = (G_j^T)^{-1}MG_i^{-1} \in \GL_n(\F)$ for all $i,j \in [k]$. We can compute $M_{ij}$ by first computing $H_i = MG_i^{-1}$, and then let $M_{ij}= (H_i^T G_j^{-1})^T$. By \cref{item:mult} of \cref{thm:decodable-code}, this is computable in time $\widetilde{O}(n^2)$. 

    Observe that if $M$ is a uniformly random matrix in $\GL_n(\F)$, then each of the matrices $M_{ij}$ is also uniformly distributed in $\GL_n(\F)$.

    Next, we apply $\C$ on each matrix $M_{ij}$, obtaining $k^2$ matrices, which will be convenient to present as an $N \times N$ matrix
    \begin{equation*}
        D = 
        \begin{bmatrix}
            D_{1,1} & D_{1,2} & \dots & D_{1,k} \\
            D_{2,1} & D_{2,2} & \dots & D_{2,k} \\
             \dots  & \dots  & \dots  & \dots \\
            D_{k,1} & D_{k,2} & \dots & D_{k,k}
        \end{bmatrix}\;,
    \end{equation*}
    where $D_{i,j}$ is the output of $\C(M_{ij})$.
    
    We note that since each $M_{ij}$ is distributed uniformly in $\GL_n(\F)$, the expected fraction of correct entries in $D$ is at least $1-\eta$.
    By Markov's inequality (\cref{lem:Markov}) with probability at least $1/2$ over the choice of a random matrix $M$ and the randomness of the algorithm  $\C$, the fraction of correct entries in $D$ is at least $1-\tau^2$.

    Then, we show that whenever $D$ is so close to the correct encoding, we recover $M^{-1}$ from $D$ using the same procedure as in the proof of~\cref{claim:MM-recover-MM-from-D}. Specifically, we treat the matrix $D$ as a corrupted version of $G \cdot M^{-1} \cdot G^T$, apply a decoding algorithm to decode most rows of $D$, thus obtaining a matrix that agrees with $G M^{-1}$ in every column on at least $(1-\tau)$-fraction of the entries. Then, decoding the columns recovers $M^{-1}$. We omit the details, as they are exactly the same as in the proof of~\cref{claim:MM-recover-MM-from-D}.

    Finally, by combining the reduction above with the worst-case to exact average-case reduction~\cref{theorem:WC-to-AC-inverse} with $\alpha = 1/2$ we get a worst-case algorithm for matrix inversion that runs in $\widetilde{O}(n^2)/\eps^2$ time and makes $O(1/\eps^2)$ oracle queries to $\D$. This completes the proof of \cref{theorem:approx-inverse}.
\end{proof}

\subsection{Computing matrix polynomials}\label{app:fast-approx-reduction-poly}

In this section, we show a worst-case to approximate average-case reduction for computing matrix polynomials. In contrast to \cref{section:Low-degree matrix polynomials}, we do not allow the polynomials to have transposes. 

We write $\F_p\langle X_1,\ldots, X_\ell\rangle$ for the set of all (non-commutative) polynomials in matrices $X_1,\ldots, X_\ell$.

\begin{theorem}[Optimal worst-case to approximate average-case reduction for matrix polynomials]\label{theorem:approx-matrix-polynomials}
    Fix a prime $p$, and let $\F = \F_p$.
    Fix a polynomial $P \in \F_p\langle X_1,\ldots, X_\ell\rangle$ with degree $d \geq 2$ and $s$ monomials. 
    There is a randomized oracle algorithm $\B$ that takes as input matrices
    $\vec{M} := (M_1,\ldots, M_\ell) \in (\F_p^{n \times n})^\ell$ and $\eps \in (0,1-1/p)$ and behaves as follows. $\B$ runs in time $\log(p)^2 \cdot \poly(\ell,s,2^d) \cdot \widetilde{O}(n^2) / \eps^2$ and makes $\log(p)^2 \cdot \poly(s,2^d) \cdot O(1/ \eps^2)$ oracle queries to an average-case matrix polynomial oracle $\D : (\F^{n \times n} )^\ell \to \F^{n \times n}$. If $\D$ satisfies
    \begin{equation*}
        \E_{\vec{M} \sim (\F^{n \times n})^\ell}[\agr(\D(\vec{M}), P(\vec{M}))] \geq \frac{1}{p} + \eps\;,
    \end{equation*}
    then for every $\vec{M} \in (\F^{n \times n})^\ell$ to $\B$ we have
    \begin{equation*}
        \Pr[\B(\vec{M}) = P(\vec{M})] \geq 2/3 \;.
    \end{equation*}
    In particular, if there exists an algorithm $\D$ that runs in time $T(n)$ and satisfies 
    $\E_{\vec{M} \sim (\F^{n \times n})^\ell}[\agr(\D(\vec{M}), P(\vec{M}))] \geq \frac{1}{p} + \eps$,
    then there exists a randomized algorithm $\B$ that computes $P(\vec{M})$ in the worst case that runs in time $O(T(n) \cdot \log(p)^2 \cdot \poly(s,2^d) /\eps^2)+\widetilde{O}(n^2) \cdot \log(p)^2 \cdot \poly(\ell,s,2^d)/\eps^2$.
\end{theorem}

Below we assume that $\eps > 2/n$, because otherwise the trivial algorithm with running time $O(sdn^3)$ is faster than $\widetilde{O}(n^2)/\eps^2$ for $s,d = O(1)$.
The proof of \cref{theorem:approx-matrix-polynomials} consists of two steps described in the lemmas below.

\begin{lemma}\label{lemma:poly-.01-agr-to-2/3-off-diag}
    There is a randomized oracle algorithm $\C$ that takes as input matrices $\vec{M} := (M_1,\ldots, M_\ell) \in (\F_p^{n \times n})^\ell$ and $\eps \in (2/n,1-1/p)$ and behaves as follows. The algorithm $\C$ runs in time $\log(p) \cdot \poly(\ell,s,2^d) \cdot \widetilde{O}(n^2) / \eps^2$, makes $O(\log(p) \cdot d \cdot 2^d / \eps^2)$ oracle queries to an average-case matrix polynomial oracle $\D \colon (\F^{n \times n})^\ell \to \F^{n \times n}$. 
    Suppose that $\D$ satisfies
    \begin{equation*}
        \E_{\vec{M} \sim (\F^{n \times n})^\ell}[\agr(\D(\vec{M}), P(\vec{M}))] \geq \frac{1}{p} + \eps\;.
    \end{equation*}
    Then, for every $\vec{M} \in (\F_p^{n \times n})^\ell$ and $(i,j) \in [n] \times [n]$ such that $i \neq j$
    we have
    \begin{equation*}
        \Pr[\C(\vec{M})_{i,j} = P(\vec{M})_{i,j} ] \geq 2/3 \;,
    \end{equation*}
    where the probability is over the randomness of $\C$.
\end{lemma}

\begin{lemma}\label{lemma:poly-2/3-off-diag-to-worst-case}
    There is a randomized oracle algorithm $\B$ that takes as input matrices $\vec{M} := (M_1,\ldots, M_\ell) \in (\F_p^{n \times n})^\ell$. The algorithm $\B$ runs in time $\widetilde{O}(n^2) \cdot O(\log(p) \ell s d^4 \log(d) \log(sd))$ and makes $O(\log(p) sd^4 \log(d)\log(sd))$ oracle queries to an average-case matrix polynomial oracle $\C : (\F^{n \times n})^\ell \to \F^{n \times n}$. If for all $\vec{M} \in (\F_p^{n \times n})^\ell$ and $(i,j) \in [n] \times [n]$ such that $i \neq j$
    the algorithm $\C$ satisfies
    \begin{equation*}
        \Pr[\C(\vec{M})_{i,j} = P(\vec{M})_{i,j}] \geq 2/3 \;,
    \end{equation*}
    then for all $\vec{M} \in (\F_p^{n \times n})^\ell$ we have
    \begin{equation*}
        \Pr[\B(\vec{M}) = P(\vec{M})] \geq 2/3 \;,
    \end{equation*}
    where the probabilities are over the randomness of the algorithms.
\end{lemma}

\begin{proof}[Proof of \cref{lemma:poly-.01-agr-to-2/3-off-diag}]
    We start with the following analogue of \cref{claim:MM-random-permutations} and \cref{claim:inv-random-permutations}.
    \begin{claim}\label{claim:poly-random-permutations}
    There is a randomized oracle algorithm $\D'$ that takes as input matrices $\vec{M} := (M_1,\ldots, M_\ell) \in (\F_p^{n \times n})^\ell$ and $\eps \in (2/n,1-1/p)$, runs in time $O(\ell n^2)$ and makes one oracle query to $\D$ from \cref{lemma:poly-.01-agr-to-2/3-off-diag}, and for every $(i,j)$ such that $i \neq j$ has the following guarantees:
    \begin{itemize}
        \item $\Pr_{\vec{M} \sim (\F^{n \times n})^\ell}[\D'(\vec{M})_{i,j} = P(\vec{M})_{i,j}] \geq \frac{1}{p}+\frac{\eps}{2}$,
        \item $\Pr_{\vec{M} \sim (\F^{n \times n})^\ell}[\D'(\vec{M})_{i,j} = P(\vec{M})_{i,j} + k] \leq \frac{1}{p}$ for all $k \neq 0$.
    \end{itemize}
    \end{claim}
    \begin{proof}
         On an input $\vec{M}= (M_1,\ldots, M_\ell)$, the algorithm $\D'$ samples a uniformly random permutation matrix $Q$ and constructs a diagonal matrix $\Lambda$ by sampling uniformly random elements $\lambda_1, \ldots, \lambda_n \in \F \setminus {\{0\}}$ as diagonal entries. It then defines $R=\Lambda Q$ and
         $\vec{\bar{M}} = R\vec{M}R^{-1} = (RM_1R^{-1},\ldots, RM_\ell R^{-1})$, and  returns $\D'(\vec{M}) = R^{-1}\mathcal{D}(R\vec{M}R^{-1})R$.
    
        Similarly to \cref{claim:MM-random-permutations} and \cref{claim:inv-random-permutations}, we notice that for a uniformly random $\vec{M} \sim (\F^{n \times n})^\ell$ the random $\Lambda,Q$ and $\vec{\bar{M}} = R\vec{M}R^{-1}$ are jointly independent. 
        Therefore, if we define $\bar{E} = \D(\vec{\bar{M}}) - P(\vec{\bar{M}})$ and let $E = R^{-1} \bar{E} R$, then observing that $P(\vec{\bar{M}}) = R\cdot P(\vec{M}) \cdot R^{-1}$ we have
        \begin{equation*}
            \D'(\vec{M}) = P(\vec{M}) + E.
        \end{equation*}

        Now, let $\pi : [n] \to [n]$ be the uniformly random permutation corresponding to $Q$. Then, we have 
        \[
        E_{i,j}= \frac{\lambda_{\pi(j)}}{\lambda_{\pi(i)}} \bar{E}_{\pi(i), \pi(j)}.
        \]

        Now, fix a coordinate $(i,j) \in [n] \times [n]$ such that $i \neq j$. Since $\pi$ is a uniformly random permutation, this gives us that $(\pi(i), \pi(j)) \in [n] \times [n]$ is a uniformly random off-diagonal coordinate, and the fraction of these off-diagonal coordinates is $(1-1/n)$. Furthermore, since $\lambda_{\pi(j)}$ and $\lambda_{\pi(i)}$ are uniformly distributed in $\F_p\setminus\{0\}$, $\lambda_{\pi(j)}/\lambda_{\pi(i)}$ is also uniformly distributed in $\F_p \setminus\{0\}$. Hence, we can write $E_{i,j}= \lambda_{i,j}\bar{E}_{\pi(i), \pi(j)}$ for a uniformly random $\lambda_{i,j} \in \F_p\setminus\{0\}$.
        
        Since $\Lambda$ and $Q$ are independent of $\bar{E}$, we have $\Pr[E_{i,j}=k] = \Pr[\bar{E}_{\pi(i),\pi(j)} = \lambda_{i,j}^{-1}k]$, where $\pi$ is uniformly random permutation corresponding to $Q$. In particular, since the coordinates $(i,i)$ on the diagonal contribute at most $1/n$ to the average agreement guarantee, for $k=0$ we have
        \begin{equation*}
            \Pr[\D'(\vec{M})_{i,j} = P(\vec{M})_{i,j}] = \Pr[E_{i,j}=0] = \Pr[\bar{E}_{\pi(i),\pi(j)} = 0] \geq 1/p+\eps - 1/n \geq 1/p+\eps/2\;,
        \end{equation*}
        where the last inequality is by the assumption that $\eps \geq 2/n$.
        Next, let $k \neq 0$.
        \begin{equation*}
            \Pr[\D'(\vec{M})_{i,j} = P(\vec{M})_{i,j} + k]
            = \Pr[E_{i,j}=k] \;.
        \end{equation*}
        Using the identity $E_{i,j}= \lambda_{i,j} \bar{E}_{\pi(i), \pi(j)}$ above, we get
        \begin{equation*}
            \Pr[\D'(\vec{M})_{i,j} = P(\vec{M})_{i,j} + k]
            = \Pr[\bar{E}_{\pi(i),\pi(j)} = \lambda_{i,j}^{-1}k]
            = \frac{1 - \Pr[\bar{E}_{\pi(i),\pi(j)} = 0]}{p-1}
            \leq \frac{1 - (1/p+\eps/2)}{p-1}
            \leq 1/p\;,
        \end{equation*}
        as required.
    \end{proof}

We strengthen the guarantee of $\D'$ by defining an algorithm $\C'$ with the following guarantees.
\begin{claim}\label{claim:poly-most-inputs-advantage}
    There exists a randomized oracle algorithm $\C'$ that takes as input matrices $\vec{M} := (M_1,\ldots, M_\ell) \in (\F_p^{n \times n})^\ell$, runs in $O((\ell + sd2^d) n^2 \log_p(n 2^d/\eps))$ time, makes one oracle query to $\D'$ from \cref{claim:poly-random-permutations} and has the following guarantee:

    For every $(i,j) \in [n] \times [n]$ such that $i \neq j$, there exists a subset $\mathcal{I}_{i,j} \seq (\F^{n \times n})^\ell$ of density $\frac{\abs{\mathcal{I}_{i,j}}}{p^{\ell n^2}} \geq 1-\frac{1}{20 \cdot 2^d \cdot n^2}$ such that for all inputs $\vec{M} \in \mathcal{I}_{i,j}$ it holds that
    \begin{itemize}
        \item $\Pr[\C'(\vec{M})_{i,j} = P(\vec{M})_{i,j}] \geq 1/p + 3\eps/8$,
        \item $\Pr[\C'(\vec{M})_{i,j} = P(\vec{M})_{i,j} + k] \leq 1/p + \eps/8$ for all $k \neq 0$.
    \end{itemize}
\end{claim}
\begin{proof}
    Given an input $\vec{M} = (M_1,M_2, \dots, M_{\ell})$, the algorithm $\C'$ samples $U,V_1,\ldots, V_{\ell}\in \F^{n \times r}$, defines $\widetilde{\vec{M}} = (M_1+UV_1^T,M_2+UV_2^T, \dots, M_{\ell}+UV_{\ell}^T)$ and returns
    \begin{equation*}
        \C'(\vec{M}) = \D'(\widetilde{\vec{M}}) - \Delta \;,
    \end{equation*}
    where $\Delta = P(\widetilde{\vec{M}}) - P(\vec{M})$ is  computable in time $O(rn^2 s d 2^d)$ by \cref{cor:low_rank_error_term_exactly_what_we_need-2}. Furthermore, computing $\widetilde{\vec{M}}$ takes $O(\ell r n^2)$ time.
    
     Note that for $r = O(\log_p(n 2^d/\eps))$ we can compute $\Delta$ in time $O(n^2 \log_p(n 2^d/\eps)sd2^d)$, and if $\D'(\widetilde{\vec{M}})_{i,j} = P(\widetilde{\vec{M}})_{i,j}$, then $\C'(\vec{M})$ outputs the correct answer in the entry $(i,j)$.
     
    To prove the correctness guarantee fix a coordinate $(i,j)$ such that $i \neq j$, and define $f_0(\vec{A}) = \Pr[\D'(\vec{A})_{i,j} = P(\vec{A})_{i,j}]$.
    Then $\E_{\vec{A}}[f_0(\vec{A})] \geq 1/p + \eps/2$, and by \cref{lem:random-low-rank-shift-general} for at least $1 - \frac{p^{-2r}}{(\eps/8)^2}$-fraction of inputs $\vec{M} \in (\F^{n \times n})^{\ell}$ it holds that $\E_{U,V_1,\dots, V_{\ell}}[f_0(\widetilde{\vec{M}})] \geq 1/p + 3\eps/8$.
    Hence
    \begin{equation*}
        \Pr[\C'(\vec{M})_{i,j} = P(\vec{M})_{i,j}]
        = \Pr[\D'(\widetilde{\vec{M}})_{i,j} = P(\widetilde{\vec{M}})_{i,j}]
        = \E_{U,V_1,\ldots, V_{\ell}}[f_0(\widetilde{\vec{M}})]
        \geq \frac{1}{p} + \frac{3\eps}{8} \;.
    \end{equation*}
    
    Analogously, for $k \neq 0$ define $f_k(\vec{A}) = \Pr[\D'(\vec{A})_{i,j} = P(\vec{A})_{i,j}+k]$. Then $\E_{\vec{A}}[f_k(\vec{A})] \leq 1/p$, and by \cref{lem:random-low-rank-shift-general} for at least $1 - \frac{p^{-2r}}{(\eps/8)^2}$-fraction  of inputs $\vec{M} \in (\F^{n \times n})^{\ell}$ it holds that $\E_{U,V_1,\dots,V_{\ell}}[f_k(\widetilde{\vec{M}})] \leq 1/p + \eps/8$.
    Therefore,
    \begin{equation*}
        \Pr[\C'(\vec{M})_{i,j} = P(\vec{M})_{i,j} + k]
        = \Pr[\D'(\widetilde{\vec{M}})_{i,j} = P(\widetilde{\vec{M}})_{i,j} + k]
        = \E_{U,V_1,\dots,V_{\ell}}[f_k(\widetilde{\vec{M}})]
        \leq \frac{1}{p} + \frac{\eps}{8} \;.
    \end{equation*}
    Taking the union bound we get that for $\geq 1 - p \cdot \frac{p^{-2r}}{(\eps/8)^2} > 1- \frac{1}{20 \cdot 2^d \cdot n^2}$ fraction of the inputs $\vec{M}$ all the probabilities above hold for a suitable $r = O(\log_p(n 2^d/\eps))$.
    This completes the proof of \cref{claim:poly-most-inputs-advantage}.
\end{proof}
Given $\C'$ as in \cref{claim:poly-most-inputs-advantage} we first define the algorithm $\C''$ that on an input $\vec{M}$, invokes $\C'(\vec{M})$ for $T = \ceil{K (d + \log_2(p)) / \eps^2}$ times for a sufficiently large $K$, and for each entry $(i,j)$ such that $i \neq j$, returns the most frequent answer. The diagonal entries may be set arbitrarily. 

Define the set $\mathcal{I}= \cap_{i \neq j} I_{i,j}$. Since $I_{i,j}$ has density at least $1-\frac{1}{20 \cdot 2^d \cdot n^2}$ for all $i \neq j$, by union bound $\mathcal{I}$ has density at least $1-2^{-d}/20$. 

Now, fix an input $\vec{M} \in \mathcal{I}$. At each entry $(i,j)$ such that $i \neq j$, the probability that at least $1/p+\eps/3$ fraction of repetitions return $P(\vec{M})_{i,j}$ is at least $1-e^{-C_1 T\eps^2}$. 
On the other hand, the probability that any value other than $P(\vec{M})_{i,j}$ is returned in at least $1/p+\eps/6$ fraction of the repetitions is at most $(p-1) \cdot e^{-C_2T \eps^2}$.

Therefore, for every $\vec{M} \in \mathcal{I}$ and for each entry $(i,j)$ such that $i \neq j$,
if the number of repetitions is $T = \ceil{K (d + \log_2(p)) /\eps^2}$ with a sufficiently large $K$, then
\begin{equation*}
    \Pr[\C''(\vec{M})_{i,j} = P(\vec{M})_{i,j}] \geq 1-e^{-C_1 T \eps^2} - (p-1) \cdot e^{-C_2T \eps^2} > 1-p \cdot 2^{-(d+\log_2(p))}/20 \geq 1 - 2^{-d}/20\;.
\end{equation*}
And since the density of $\mathcal{I}$ is $\frac{\abs{\mathcal{I}}}{p^{\ell n^2}} >1-2^{-d}/20$, it follows that
\begin{equation*}
    \Pr_{\vec{M} \sim (\F^{n \times n})^\ell}[\C''(\vec{M})_{i,j} = P(\vec{M})_{i,j}] > 1-2^{-d}/10 \;.
\end{equation*}
for all $i \neq j$.

Then, applying \cref{lemma:WC-to-SAC-polynomials-2} for each entry $(i,j)$ individually, we get an algorithm $\C$ that runs in time $O(\ell 2^d n^2)$, makes $2^{d+1}-1$ oracle queries to $\C''$ and satisfies
\begin{equation*}
    \Pr[\C(\vec{M})_{i,j} = P(\vec{M})_{i,j}] > 2/3 \;.
\end{equation*}
for all $\vec{M} \in (\F^{n \times n})^\ell$ and all $i \neq j$.

Recall that $\C'$ makes one oracle query to $\D$ and has running time $O((\ell + sd2^d) n^2 \log_p(n 2^d/\eps))$, which is upper bounded by $\poly(\ell, s, d) \cdot 2^d \cdot \widetilde{O}(n^2)$ assuming $\eps > 2/n$.

Therefore, the total number of queries that $\C$ makes to $\C'$ is $O(\log(p) d 2^d/\eps^2)$, which correspond to $O(\log(p) d 2^d/\eps^2)$ queries to $\D$ and the total running time of $\C$ at most $\log(p) \cdot \poly(\ell,s,2^d) \cdot \widetilde{O}(n^2) / \eps^2$.
This completes the proof of \cref{lemma:poly-.01-agr-to-2/3-off-diag}.
\end{proof}

\begin{proof}[Proof of \cref{lemma:poly-2/3-off-diag-to-worst-case}]
Let $\C \colon (\F^{n \times n})^\ell \to \F^{n \times n}$ be the algorithm from \cref{lemma:poly-.01-agr-to-2/3-off-diag} satisfying
\begin{equation*}
    \Pr[\C(\vec{M})_{i,j} = P(\vec{M})_{i,j}] > 2/3 \;.
\end{equation*}
for all $\vec{M} \in (\F^{n \times n})^\ell$ and all $i \neq j$.

We first define $\C'$ so that for all $\vec{M} \in (\F^{n \times n})^\ell$ and all $i \neq j$ we have
\begin{equation*}
    \Pr[\C'(\vec{M})_{i,j} = P(\vec{M})_{i,j}] > 1 - \frac{1}{3(d+1)} \;.
\end{equation*}
$\C'$ works by calling $\C(\vec{M})$ for $O(\log(d))$ times,
and taking the most frequent answer in each coordinate $(i,j)$.

Next, we design an oracle algorithm $\B' \colon \F^{n \times n} \times \F^{n \times n}  \to \F^{n \times n}$
with running time $O(\ell d^3 n^2)$ that makes $O(d^3)$ oracle calls to $\C'$ and satisfies
\begin{equation*}
    \E[\agr(\B'(A,B), AB)] > 2/3 \;
\end{equation*}
for all $(A,B) \in \F^{n \times n} \times \F^{n \times n}$.
We then turn $\B'$ into a worst-case algorithm for matrix multiplication using \cref{theorem:approx-MM},
which implies a worst-case algorithm for computing $P$.

\medskip

The idea for designing $\B'$ is the same as in the proof of \cref{thm:worst-case-reduction-polynomials}.
Specifically, given two matrices $A,B \in \F^{n \times n}$ we partition the matrices $A$ and $B$ into $(d+1) \times (d+1)$ blocks. (We assume for simplicity that $n$ is divisible by $d+1$, as otherwise, we can temporarily replace the last $\leq d$ rows and columns of $A$ and $B$ with zeros, solve the problem for the remaining submatrices, and separately compute the last $\leq d$ rows and columns of $AB$ in $O(dn^2)$ time.)
\begin{equation*}\label{eq:ab-block-decomposition-approx}
    A = 
    \begin{bmatrix}
        A_{1,1} & A_{1,2} & \dots & A_{1,d+1} \\
        A_{2,1} & A_{2,2} & \dots & A_{2,d+1} \\
         \vdots  & \vdots  & \ddots  & \vdots \\
        A_{d+1,1} & A_{d+1,2} & \dots & A_{d+1,d+1}
    \end{bmatrix}
    \quad
    B = 
    \begin{bmatrix}
        B_{1,1} & B_{1,2} & \dots & B_{1,d+1} \\
        B_{2,1} & B_{2,2} & \dots & B_{2,d+1} \\
         \vdots  & \vdots  & \ddots  & \vdots \\
        B_{d+1,1} & B_{d+1,2} & \dots & B_{d+1,d+1}
    \end{bmatrix}
\end{equation*}
Our goal is to compute the $(d+1)^3$ multiplications, $A_{i,j} \cdot B_{j,k}$ for every $1 \leq i,j,k \leq d+1$.

Below we approximately compute $A_{i,j} \cdot B_{j,k}$ for each $1 \leq i,j,k \leq d+1$.
As in the proof of \cref{thm:worst-case-reduction-polynomials}, we may assume that $M_1 \cdots M_d$ is one of the monomials in $P$, and we then embed the computation of $A_{i,j} \cdot B_{j,k}$ into the computation of $P$.
Specifically, we define $M_i$'s as $(d+1) \times (d+1)$ block matrices with
\begin{itemize}
    \item $M_1[1,2] = A_{i,j}$,
    \item $M_2[2,3] = B_{j,k}$,
    \item $M_r[r,r+1] = I_{n/(d+1)}$ for all $3 \leq r \leq d$.
\end{itemize}
That is,
\begin{equation*}\label{eq:polynomial-input-blocks-approx}
    M_1 = 
    \begin{bmatrix}
        0 & A_{i,j} & 0 & 0 & \dots & 0 \\
        0 & 0 & 0 & 0 & \dots & 0 \\
        0 & 0 & 0 & 0 & \dots & 0 \\
         \vdots & \vdots & \vdots & \vdots  & \ddots & \vdots \\
        0 & 0 & 0 & 0 & \dots & 0 \\
    \end{bmatrix}
    \quad
    M_2 = 
    \begin{bmatrix}
        0 & 0 & 0 & 0 & \dots & 0 \\
        0 & 0 & B_{j,k} & 0 & \dots & 0 \\
        0 & 0 & 0 & 0 & \dots & 0 \\
         \vdots & \vdots & \vdots & \vdots  & \ddots & \vdots \\
        0 & 0 & 0 & 0 & \dots & 0 \\
    \end{bmatrix}
    \quad
    M_3 = 
    \begin{bmatrix}
        0 & 0 & 0 & 0 & \dots & 0 \\
        0 & 0 & 0 & 0 & \dots & 0 \\
        0 & 0 & 0 & I_{n/(d+1)} & \dots & 0 \\
         \vdots & \vdots & \vdots & \vdots  & \ddots & \vdots \\
        0 & 0 & 0 & 0 & \dots & 0 \\
    \end{bmatrix}
    \cdots
\end{equation*}
All other variables $M_r$ for $r > d$ are set to the all-zero matrices.
It is straightforward to verify that
\begin{equation*}\label{eq:polynomial-product-blocks-approx}
    M_1 \cdots M_d
    =
    \begin{bmatrix}
        0 & 0 & 0 & \dots & A_{i,j}B_{j,k} \\
        0 & 0 & 0 & \dots & 0 \\
        0 & 0 & 0 & \dots & 0 \\
         \vdots  & \vdots & \vdots  & \ddots & \vdots \\
        0 & 0 & 0 & \dots & 0 \\
    \end{bmatrix}
    \;.
\end{equation*}    
Repeating the argument from the proof of \cref{thm:worst-case-reduction-polynomials}, 
we get the matrix $C_{i,j,k}$ in the top right corner of $\C'(\vec{M})$ such that $\E[\agr(A_{i,j}B_{j,k}, C_{i,j,k})] \geq 1 - \frac{1}{3(d+1)}$ for each $i,j,k$, because the matrix $C_{i,j,k}$ does not lie on the diagonal entries of the $n \times n$ matrix $\C(\vec{M})$, and hence each entry is correct with probability at least $1 - \frac{1}{3(d+1)}$.

Then $\B'(A,B)$ returns a block matrix $C \in \F^{n \times n}$ with $C_{i,k} = \sum_{j=1}^{d+1} C_{i,j,k}$.
We observe that for each block $(i,k)$ we have $\E[\agr((AB)_{i,k}, C_{i,k})] \geq 2/3$.
This is because $(AB)_{i,k} = \sum_{j=1}^{d+1} A_{i,j}B_{j,k}$
and each term in the summation satisfies $\E[\agr(A_{i,j}B_{j,k}, C_{i,j,k})] \geq 1 - \frac{1}{3(d+1)}$.
Since we have $\E[\agr((AB)_{i,k}, C_{i,k})] \geq 2/3$ for each block $(i,k)$, the same also holds for the entire matrix $C = \B'(A,B)$,
\begin{equation*}
    \E[\agr(\B'(A,B), AB)] > 2/3 \;.
\end{equation*}

\medskip

Given $\B'$ as above, we can apply \cref{theorem:approx-MM} to obtain a worst-case algorithm $\B''$ for matrix multiplication, which runs in time $\widetilde{O}(n^2) \log(p)$ and makes $O(\log(p))$ queries to $\B'$. The success probability of $\B''$ can be boosted from $2/3$ to $1-O(1/sd)$ by standard boosting techniques, i.e. by running it $O(\log(sd))$ times and verifying the candidate products using Freivalds' algorithm. 

The worst-case algorithm $\B''$ for matrix multiplication can be turned into a worst case algorithm $\B$ for computing $P$ by making $O(sd)$ oracle calls to $\B''$ which allows us to compute each monomial of $P$ using at most $d$ calls to $\B''$.
Overall the running time of $\B$ is $\widetilde{O}(n^2) \cdot O(\log(p) \ell sd^4 \log(d) \log(sd))$ and the number of oracle queries to $\C$ is $O(\log(p) s d^4 \log(d) \log(sd))$.
\end{proof}

\begin{comment}

\end{comment}

\section{AI Acknowledgment} 

The main ideas behind the main results in this paper were developed by the authors without significant help by AI. However, AI was used to help with many technical details, and for proofreading. Below, we provide a thorough accounting of how AI was used in the production of this paper.

Perhaps our most significant use of AI was our use of ChatGPT to obtain the decomposition of $(UV^T)_\downarrow$ in \cref{lem:computing-low-rank-down-is-easy}. 
ChatGPT also helped us in coming up with an appropriate shift in \cref{claim:MM-inv-inputs-advantage}.
ChatGPT also suggested the use of the construction in \cref{thm:worst-case-reduction-polynomials} to prove \cref{lemma:poly-2/3-off-diag-to-worst-case}.
The proof of \cref{claim:Pr-I+C-invertible} is a significantly simplified version of a proof provided by Claude. 
Claude also helped with parts of \cref{thm:decodable-code}; in particular we went through a large number of iterations to prove the last item of \cref{lemma:concatenated-codes}, which is used to prove \cref{item:mult} of \cref{thm:decodable-code}.

In addition, we used ChatGPT, Claude, Google Deep Review (as provided by the STOC 2027 organizers), and Gemini for proofreading. During proofreading, Claude suggested the last step in the reduction of \cref{theorem:WC-to-AC-inverse} in which we use a worst-case matrix multiplication oracle together with an average-case inversion oracle to solve worst-case inversion---simplifying and tightening an earlier looser reduction that used a worst-case to worst-case reduction, costing a polylogarithmic factor in the running time. (A similar idea is used in \cite{BlumLR90}.)

\section*{Acknowledgments}
Satyajeet Nagargoje would like to thank Georgetown University for providing a great environment for research where this work started. He would also like to thank Igor Shinkar for hosting him at Simon Fraser University where part of this work was carried out.
\bibliographystyle{alpha}
\bibliography{refs.bib}

@article{goldreich2025counting,
  title={On counting $t$-cliques mod 2},
  author={Goldreich, Oded},
  journal={Electron. Colloquium Comput. Complex.},
  year={2020},
   volume       = {{TR20-104}},
}

@article{saaaa1969gaussian,
  title={Gaussian elimination is not optimal},
  author={Volker Strassen},
  journal={Numerische Mathematik},
  volume={13},
  pages={354--356},
  year={1969}
}

@inproceedings{freivalds1977probabilistic,
  title={Fast probabilistic algorithms},
  author={Freivalds, R\={u}si\c{n}\v{s}},
  booktitle={MFCS},
  year={1979},
}

@inproceedings{VXXZ24,
  title={New bounds for matrix multiplication: from alpha to omega},
  author={{Vassilevska Williams}, Virginia and Xu, Yinzhan and Xu, Zixuan and Zhou, Renfei},
  booktitle={SODA},
  year={2024},
}

@inproceedings{shimizuHardnessAmplificationBoolean2026,
  title = {Hardness Amplification beyond {{Boolean}} Functions},
  booktitle = {{{STOC}}},
  author = {Shimizu, Nobutaka and Yasunaga, Kenji},
  year = 2026,
}

@article{bunchTriangularFactorizationInversion1974,
  title = {Triangular {{Factorization}} and {{Inversion}} by {{Fast Matrix Multiplication}}},
  author = {Bunch, James R. and Hopcroft, John E.},
  year = 1974,
  journal = {Mathematics of Computation},
  volume = {28},
  eprinttype = {jstor},
  pages = {231--236},
  publisher = {American Mathematical Society},
  issn = {0025-5718},
  doi = {10.2307/2005828},
  note = {\url{https://www.jstor.org/stable/2005828}}
}

@book{tao2023topics,
  title={Topics in random matrix theory},
  author={Tao, Terence},
  volume={132},
  year={2023},
  publisher={American Mathematical Society}
}

@inproceedings{BBB21,
  title={The Average-Case Complexity of Counting Cliques in {Erd\H{o}s--R\'enyi} Hypergraphs},
  author={{Boix-Adser{\`a}}, Enric and Brennan, Matthew and Bresler, Guy},
  booktitle={FOCS},
  year={2019},
}

@inproceedings{hiraharaErrorCorrectionMatrixMultiplication2026,
  title = {Error-Correction of Matrix Multiplication Algorithms over Integers},
  booktitle = {{{FOCS}}},
  author = {Hirahara, Shuichi and Shimizu, Nobutaka},
  year = 2026,
  issn = {1433-8092},
  langid = {english}
}

@article{williamsFasterAllPairsShortest2018,
  title = {Faster All-Pairs Shortest Paths via Circuit Complexity},
  author = {Williams, R. Ryan},
  year = 2018,
  journal = {SIAM Journal on Computing},
  volume = {47},
  pages = {1965--1985},
}

@inproceedings{limUbiquityExponentMatrix2020,
  title = {Ubiquity of the Exponent of Matrix Multiplication},
  booktitle = {ISSAC},
  author = {Lim, Lek-Heng and Ye, Ke},
  year = 2020,
}

@article{juComputationTensorFunctions2026,
  title = {On the Computation of Tensor Functions under Tensor-Tensor Multiplications with Linear Maps},
  author = {Ju, Jeong-Hoon and {L{\'o}pez-Moreno}, Susana},
  year = 2026,
  journal = {Numerical Linear Algebra with Applications},
  volume = {33},
  issn = {1099-1506},
  langid = {english},
}

@inproceedings{BlumLR90,
  author    = {Manuel Blum and
               Michael Luby and
               Ronitt Rubinfeld},
  title     = {Self-Testing/Correcting with Applications to Numerical Problems},
  booktitle = {STOC},
  year      = {1990},
}

@inproceedings{AGGS22,
  author    = {Vahid R. Asadi and
               Alexander Golovnev and
               Tom Gur and
               Igor Shinkar},
  title     = {Worst-Case to Average-Case Reductions via Additive Combinatorics},
  booktitle   = {STOC},
  year      = {2022},
}

@inproceedings{GSS24,
  author =	{Gola, Ashish and Shinkar, Igor and Singh, Harsimran},
  title =	{{Matrix Multiplication Reductions}},
  booktitle =	{RANDOM},
  year =	{2024},
}

@inproceedings{SS25,
  title={A Simplified Reduction for Error Correcting Matrix Multiplication Algorithms},
  author={Shinkar, Igor and Singh, Harsimran},
  booktitle={RANDOM},
  year={2025},
}

@inproceedings{HS25i,
author = {Hirahara, Shuichi and Shimizu, Nobutaka},
title = {Error-Correction of Matrix Multiplication Algorithms},
year = {2025},
booktitle = {STOC},
}

@inproceedings{HS25b,
  title={An Optimal Error-Correcting Reduction for Matrix Multiplication},
  author={Hirahara, Shuichi and Shimizu, Nobutaka},
  booktitle={ICALP},
  year={2025},
}

@inproceedings{HS23,
author = {Hirahara, Shuichi and Shimizu, Nobutaka},
title = {Hardness Self-Amplification: Simplified, Optimized, and Unified},
year = {2023},
booktitle = {STOC},
}

@misc{zamirWorstCaseAverageCaseReductions2026,
  title = {Worst-Case to Average-Case Reductions for Basic Linear Algebra},
  author = {Zamir, Or},
  year = 2026,
  publisher = {arXiv},
  howpublished = {\url{http://arxiv.org/abs/2611.03058}}
}

@misc{OAI:MM26,
  author = {{OpenAI}},
  title = {{The matrix multiplication exponent is nine fourths}},
  howpublished = {OpenAI Math Release preprint \href{https://github.com/openai/math/blob/main/preprints/The-matrix-multiplication-exponent-is-nine-fourths-November-24-2026/paper.pdf}{OAI:The-matrix-multiplication-exponent-is-nine-fourths-November-24-2026}},
  year = {2026}
}

@misc{STOC-version,
  author       = {Golovnev, Alexander and Nagargoje, Satyajeet and Shinkar, Igor and Singh, Harsimran and Stephens-Davidowitz, Noah},
  title        = {Worst-Case to Average-Case Reductions for Linear Algebra: Optimal, Simple, and General},
  year         = {2026},
  howpublished = {Preprint, STOC 2027 public submissions (paper \#761, November 3)},
}

@misc{couteauHardnessSelfAmplificationLinear2026,
  title = {Hardness Self-Amplification in Linear Algebra and Fine-Grained Cryptography},
  author = {Couteau, Geoffroy and Melissaris, Nikolas and Sajith, Thejas Radhika},
  year = 2026,
  publisher = {arXiv},
  howpublished = {\url{http://arxiv.org/abs/2611.04680}}
}

@inproceedings{VZ26,
author = {Vinod Vaikuntanathan and Or Zamir},
title = {Improving Algorithmic Efficiency using Cryptography},
year={2026},
booktitle = {SODA},
}

@book{P01,
  title={Structured matrices and polynomials: unified superfast algorithms},
  author={Pan, Victor Y.},
  year={2001},
  publisher={Springer}
}

@misc{wiki:woodbury,
  author = "{Wikipedia contributors}",
  title = "Woodbury Matrix Identity",
  year = "2026",
  url = "https://en.wikipedia.org/w/index.php?title=Woodbury_matrix_identity",
  note = "[Online; accessed October 31, 2026]"
}

@techreport{woodbury1949stability,
  author      = {Woodbury, Max A.},
  title       = {The Stability of Out-Input Matrices},
  institution = {University of Chicago},
  address     = {Chicago, IL},
  year        = {1949},
  note        = {Mathematical Reviews number: MR0032564, 5 pages}
}

@article{AKKLR05,
  author  = {Noga Alon and Tali Kaufman and Michael Krivelevich and Simon Litsyn and Dana Ron},
  title   = {Testing {R}eed-{M}uller Codes},
  journal = {IEEE Transactions on Information Theory},
  volume  = {51},
  number  = {11},
  pages   = {4032--4039},
  year    = {2005}
}

@article{FS16,
  author        = {Fulman, Jason and Stanton, Dennis},
  title         = {On the Distribution of the Number of Fixed Vectors for the Finite Classical Groups},
  journal       = {Annals of Combinatorics},
  volume        = {20},
  pages         = {755--773},
  year          = {2016},
}

@inproceedings{DLSV25,
  title={Average-case hardness of parity problems: Orthogonal vectors, $k$-SUM and more},
  author={Dalirrooyfard, Mina and Lincoln, Andrea and Saha, Barna and {Vassilevska Williams}, Virginia},
  booktitle={SODA},
  year={2025},
}

@inproceedings{GR18,
  title={Counting $t$-cliques: Worst-case to average-case reductions and direct interactive proof systems},
  author={Goldreich, Oded and Rothblum, Guy},
  booktitle={FOCS},
  year={2018},
}

@inproceedings{GGHKR08,
  title={A (de)constructive approach to program checking},
  author={Goldwasser, Shafi and Gutfreund, Dan and Healy, Alexander and Kaufman, Tali and Rothblum, Guy N.},
  booktitle={STOC},
  year={2008}
}

@article{Gao03,
  title     = {A New Algorithm for Decoding {Reed--Solomon} Codes},
  author    = {Gao, Shuhong},
  journal   = {Communications, Information and Network Security},
  editor    = {Bhargava, Vijay K. and Poor, H. Vincent and Tarokh, Vahid and Yoon, Seokho},
  publisher = {Springer},
  year      = {2003},
  volume    = {712},
  pages     = {55--68},
}

\appendix
\crefalias{section}{appendix}
\crefalias{subsection}{appendix}

\section{Additional results}\label{sec:appendix}

Here, we list some additional linear-algebraic results  that we can prove using the low-rank shift lemma. 

\subsection{Systems of linear equations}
\label{app:systems}

We now look at the problem of solving a system of linear equations with a unique solution. Given a matrix $A \in \GL_n(\F_p)$ and a vector $b \in \F_p^n$, we want to find the vector $x \in \F_p^n$ such that $Ax=b$.

Assume that we have an algorithm that for some matrices $A \in \GL_n(\F_p)$ correctly solves the system $Ax = b$ for some small fraction of $b$. Then, we show an algorithm that solves the system $Ax = b$ for any $b$ (and the same set of $A$'s).

The reduction is straightforward. It does not use the low-rank shift lemma, and is based on standard self-correction techniques for linear functions \cite{BlumLR90}.

\begin{lemma}\label{lemma:Average-case-boosting-for-system-of-equations-over-b}
For any prime $p$, there is a randomized oracle algorithm $\mathcal{B}$ that takes as input an invertible matrix $A \in \GL_n(\F_p)$, a vector $b \in \F_p^n$, and $\alpha \in (0,1)$ and behaves as follows. $\mathcal{B}$ runs in time $O(n^2)/\alpha$, makes $O(1/\alpha)$ oracle queries to a (possibly randomized) average-case oracle $\mathcal{D} : \GL_n(\F_p) \times \F_p^{n} \to \F_p^n$ with the following behavior. For any $A \in \GL_n(\F_p)$ such that
    \[
        \Pr_{b \sim \F_p^n}[\mathcal{D}(A,b) = A^{-1}b] \geq \alpha,
    \]
    we have that for \emph{any} vector $b \in \F_p^n$,
    \[
        \Pr[\mathcal{B}(A,b,\alpha) = A^{-1}b] \geq 0.99
        \; .
    \]
  
\end{lemma}

\begin{proof}
    The reduction is described in \cref{alg:system-of-equations-strong-average-case-over-b}.

    \begin{algorithm}[H]
    \caption{Worst-case to average-case for systems of linear equations over the vector $b$}\label{alg:system-of-equations-strong-average-case-over-b}
    \begin{algorithmic}[1]
        \Setup Oracle access to $\mathcal{D} : \GL_n(\F_p) \times \F_p^n \to \F_p^n$ (which is meant to compute $A^{-1}b$ with probability at least $\alpha$).
        \Require $A \in \GL_n(\F_p)$, $b \in \F_p^n$, and $\alpha \in (0,1)$.
        \Ensure $A^{-1}b \in \F_p^n$ or $\bot$
    \State Let $\lambda=\ceil{10/\alpha}$ be an integer
    \For{$\lambda$ times}
        \State Sample a uniformly random vector $v \in \F_p^n$
        \State Compute $y=\mathcal{D}(A,b+Av)-v$
        \If{$Ay=b$}
        \State \Return $y$
        \EndIf
    \EndFor
        \State \Return $\bot$
    \end{algorithmic}
    \end{algorithm}

We start by sampling a uniformly random vector $v \in \F_p^{n}$. Since $A$ is a full-rank matrix, it implies that $Av$ will also be a uniformly random vector from $\F_p^n$. Adding $b$ to the vector $Av$ gives another uniformly random vector over $\F_p^n$. Now, we run our average-case algorithm $\mathcal{D}$ with inputs $A$ and $b+Av$. By the guarantees of the average case algorithm, $\mathcal{D}$ will output $A^{-1}(b+Av)$ with probability $\alpha$. This implies that $y=\mathcal{D}(A,b+Av)-v$ will be equal to $A^{-1}b$ with probability $\alpha$. We can verify whether $y$ is indeed a solution to the system of linear equations $Ax=b$ deterministically in time $O(n^2)$. Finally, by repeating the process $\lambda=\ceil{10/\alpha}$ times, we will get a solution to the system of equations $Ax=b$ with probability $1-(1-\alpha)^{\lambda} > 1 - e^{-10}>0.99$.

Observe that sampling a random vector $v \sim \F_p^{n}$ takes $O(n)$ time and verifying whether $Ay=b$ takes $O(n^2)$ time. Since we have $O(1/\alpha)$ iterations, the total running time is $O(n^2)/\alpha$ and the number of oracle calls to $\mathcal{D}$ is $O(1/\alpha)$.
\end{proof}

Now, we consider a different definition of average-case. Assume that we have an average-case algorithm such that for all $b \in \F^n$, it solves the system of equations $Ax=b$ correctly for a small fraction of all possible matrices $A \in \GL_n(\F)$. We show that it is possible to get a strong average-case to weak average-case reduction in this setting. 

\begin{lemma}\label{lemma:Average-case-boosting-for-system-of-equations-over-A}
For any prime $p$, there is a randomized oracle algorithm $\mathcal{X}$ that takes as input a vector $b \in \F_p^n$, an invertible matrix $A \in \GL_n(\F_p)$, $\alpha \in (0,1)$, and $\beta \in (0,1/2)$ and behaves as follows. $\mathcal{X}$ runs in time $\widetilde{O}(n^2)\log(1/\beta)/\alpha$, makes $O(\log(1/\beta)/\alpha)$ oracle queries to a (possibly randomized) average-case oracle $\mathcal{E} : \GL_n(\F_p)\times \F_p^{n} \to \F_p^n$ such that if 
    \[
        \forall \, b \in \F_p^n, \Pr_{A \sim \GL_n(\F_p)}[\mathcal{E}(A,b) =A^{-1}b] \geq \alpha,
    \]
    then we have,
    \[
        \forall \, b \in \F_p^n, \Pr_{A \sim \GL_n(\F_p)}[\mathcal{X}(A,b, \alpha, \beta) =A^{-1}b] \geq 1-\beta-O(p^{-2n^{0.1}})/\alpha .
    \]
\end{lemma}
\begin{comment}

\end{comment}
\begin{proof}
The proof is similar to the proof of \cref{thm:inverse-99-percent-to-1-percent}.

The oracle algorithm $\mathcal{X}$ is presented in \cref{algo:99-percent-to-1-percent-soe}.

    \begin{algorithm}[H]
\caption{$\mathcal{X} :\GL_n(\F_p) \times \F_p^{n}\to \F_p^n$, hardness amplification for systems of linear equations\label{algo:99-percent-to-1-percent-soe}}
\begin{algorithmic}[1]
    \Setup Oracle access to an algorithm $\mathcal{E} :\GL_n(\F_p) \times \F_p^{n}\to \F_p^n$.
    \Require $A \in \GL_n(\F_p)$, $b \in \F_p^{n}$, $\alpha \in (0,1)$ and $\beta \in (0,1/2)$.
    \Ensure A candidate for $A^{-1}b$, or $\bot$.

    \For{$i = 1,\ldots, \ceil{\frac{8\log(1/\beta)}{\alpha}}$}
        \State Sample $U,V\sim\F_p^{n\times r}$, where $r := \ceil{n^{0.1}}$. \label{line:soe-ac-to-ac-sampling}

        \State Compute
        $\widetilde{A} := A(I_n + U V^T) = A + AUV^T$ using \cref{thm:rectangular-matrix-multiplication}. \label{line:soe-ac-to-ac-low-rank-shift}

        \State Compute
        $\widetilde{y} := \mathcal{E}(\widetilde{A},b)$. \label{line:soe-ac-to-ac-C}
        \State Compute $y := (I_n+UV^T) \widetilde{y}$.
        \If{$Ay=b$}
            \State \Return $y$
        \EndIf
    \EndFor

    \State \Return $\bot$
\end{algorithmic}
\end{algorithm}

From \cref{thm:rectangular-matrix-multiplication}, it is immediate that \cref{algo:99-percent-to-1-percent-soe} makes $O(\log(1/\beta)/\alpha)$ oracle calls to $\mathcal{E}$ and that it runs in time $\widetilde{O}(n^2)\log(1/\beta)/\alpha$. So, it remains to prove correctness.

For that, it suffices to show that with the desired probability, we have $\widetilde{y} = \widetilde{A}^{-1}b$\footnote{Throughout the analysis, we interpret the event $\mathcal E(\widetilde{A},b)=\widetilde{A}^{-1}b$ as false whenever $\widetilde{A}$ is singular, regardless of the oracle's output. Thus, the oracle may return an arbitrary vector on singular inputs without affecting our argument.} in at least one such iteration. Indeed, if $\widetilde{y}=\widetilde{A}^{-1}b$, we have $y=A^{-1}b$. The verification can be performed deterministically in $O(n^2)$ time. 

To that end, we need to deal with the issue that $\mathcal{E}$ and $\mathcal{X}$'s success probabilities are (crucially) defined in terms of $A \sim \GL_n(\F_p)$, while \cref{cor:random-low-rank-shift-algorithmic-version} is (necessarily) defined in terms of $A \sim \F_p^{n \times n}$. For this, we first notice that
\[
    \alpha' := \Pr_{A \sim \F_p^{n \times n}}[\mathcal{E}(A,b) = A^{-1}b] = \Pr_{A \sim \F_p^{n \times n}}[A \in \GL_n(\F_p)] \cdot \Pr_{A \sim \GL_n(\F_p)}[\mathcal{E}(A,b) = A^{-1}b] > \alpha/4
    \; ,
\]
where we have used the fact that
\[
    \Pr_{A \sim \F_p^{n \times n}}[A \in \GL_n(\F_p)] = \Big(1-\frac{1}{p} \Big) \Big( 1-\frac{1}{p^2} \Big) \cdots \Big(1- \frac{1}{p^n} \Big) > \frac{1}{4}
    \; .
\]
Notice also that when $A \in \GL_n(\F_p)$ is invertible, the distribution of $A(I_n+UV^T)$ is the same as the distribution of $A+U'V^T$ for $U,V, U' \sim \F_p^{n \times r}$

So, let
\begin{align*}
    \mathsf{GOOD} 
        &:= \left\{A \in \F_p^{n \times n} \ : \  \Pr_{U',V \sim \F_p^{n \times r}}[\mathcal{E}(A+ U'V^T,b) = (A+U'V^T)^{-1}b] \geq \alpha/8 \right\} .
\end{align*}
By \cref{cor:random-low-rank-shift-algorithmic-version}, we have that
\[
    \Pr_{A \sim \GL_n(\F_p)}[A \notin \mathsf{GOOD}] \leq \frac{\Pr_{A \sim \F_p^{n \times n}}[A \notin \mathsf{GOOD}]}{\Pr_{A \sim \F_p^{n \times n}}[A \in \GL_n(\F_p)]} \leq \frac{64p^{-2r}}{\alpha} .
\]
And, as we discussed above, for any fixed $A \in \GL_n(\F_p) \cap \mathsf{GOOD}$, then 
\[
    \Pr_{U, V \sim \F_p^{n \times r}}[\mathcal{E}(A(I_n+ UV^T), b) = (A(I_n+ UV^T))^{-1}b] = \Pr_{U',V \sim \F_p^{n \times r}}[\mathcal{E}(A+ U'V^T,b) = (A+U'V^T)^{-1}b] \geq \alpha/8
    \; ,
\]
where the probability is over $U$, $V$, and the random coins of $\mathcal{E}$. Since the choices of $U$, $V$, and the random coins of $\mathcal{E}$ are independent across iterations of the for loop, it follows that for any $A \in \GL_n(\F_p) \cap \mathsf{GOOD}$, we have that $\widetilde{y} = \widetilde{A}^{-1}b$ except with probability at most $(1-\alpha/8)^{8\log(1/\beta)/\alpha} < \beta$. The result then follows by union bound.
\end{proof}

Combining \cref{lemma:Average-case-boosting-for-system-of-equations-over-b} and \cref{lemma:Average-case-boosting-for-system-of-equations-over-A}, we get the following theorem.

\begin{theorem}\label{theorem-average-case-boosting-soe}
For any prime $p$, there is a randomized oracle algorithm $\mathcal{P}$ that takes as input a vector $b \in \F_p^n$, an invertible matrix $A \in \GL_n(\F_p)$, $\alpha \in (0,1)$, and $\beta \in (0,1/2)$ and behaves as follows. $\mathcal{P}$ runs in time $\widetilde{O}(n^2)\log(1/\beta)/\alpha^2$, makes $O(\log(1/\beta)/\alpha^2)$ oracle queries to an average-case oracle $\mathcal{K} : \GL_n(\F_p)\times \F_p^{n} \to \F_p^n$ such that if 
    \[
        \Pr_{\substack{A \sim \GL_n(\F_p) \\ b \sim \F_p^n}}[\mathcal{K}(A,b) =A^{-1}b] \geq \alpha,
    \]
    then for all $b \in \F_p^n$, we have,
    \[
        \Pr_{A \sim \GL_n(\F_p)}[\mathcal{P}(A,b, \alpha, \beta) =A^{-1}b] \geq 1-\beta-O(p^{-2n^{0.1}})/\alpha.
    \]
\end{theorem}

\begin{proof}
    Denote $\Good$ to be the set 
    \begin{equation*}
        \Good = \{A \in \GL_n(\F_p) : \Pr_{b}[\mathcal{K}(A,b) =A^{-1}b] \geq \alpha/2\}.
    \end{equation*} By Markov's inequality (\cref{lem:Markov}), at least an $\alpha/2$ fraction of $A \in \GL_n(\F_p)$ are in $\Good$. Applying \cref{lemma:Average-case-boosting-for-system-of-equations-over-b} over the set of $A \in \Good$, we get an algorithm $\mathcal{E}$ running in time $T_1(n)=\frac{1}{\alpha} \cdot \widetilde{O}(n^2)$ and making $O(1/\alpha)$ oracle calls to $\mathcal{K}$ such that
    \begin{equation*}
        \forall A \in \Good, \quad \Pr[\mathcal{E}(A,b) =A^{-1}b] \geq 0.99.
    \end{equation*}

    Since $\lvert \Good \rvert \geq (\alpha/2) \cdot \lvert \GL_n(\F_p) \rvert$, the algorithm $\mathcal{E}$ satisfies the assumptions of \cref{lemma:Average-case-boosting-for-system-of-equations-over-A}. For every fixed $b \in \F_p^n$, $$\Pr_{A}[\mathcal{E}(A,b)=A^{-1}b] \geq \Pr_A[A \in \Good] \cdot (0.99) > \alpha/4.$$ Hence, by \cref{lemma:Average-case-boosting-for-system-of-equations-over-A}, we get an algorithm $\mathcal{P}$ running in time $T_2(n)= \widetilde{O}(n^2)\log(1/\beta)/\alpha$ and making $O(\log(1/\beta)/\alpha)$ oracle calls to $\mathcal{E}$, which outputs the correct solution with probability $1-\beta-O(p^{-2n^{0.1}})/\alpha$ over its internal randomness and the choice of $A$.

    Finally, observe that the total number of oracle calls that $P$ makes to $\mathcal{K}$ is $O(\log(1/\beta)/\alpha^2)$ and its running time is $\widetilde{O}(n^2)\log(1/\beta)/\alpha^2$.
\end{proof}

\subsection{Determinant}
Now, we consider the problem of computing the determinant of a matrix. First, we note that unlike other linear-algebraic problems considered in this work, the problem of computing determinant does not have an efficient verification procedure. Furthermore, Vaikuntanathan and Zamir \cite{VZ26} conjecture that over a large enough field, it is not possible to boost an average-case algorithm with a success probability less than or equal to $1/2$. In particular, we do not know how to correct an algorithm which given a matrix $A \in \F_p^{n \times n}$ with non-zero determinant, outputs $\det(A)$ and $-\det(A)$ with probability $1/2$ each. 

We show how to boost the correctness guarantee of an average-case algorithm for determinant which takes as input an invertible matrix  over a large field.

We first describe a key identity used in our reduction. 
\begin{lemma}[Sylvester’s determinant identity {\cite[Section~3.2, Eq.~(3.13)]{tao2023topics}}]
\label{Sylvester-determinant-identity}

    For $U,V \in \F^{n \times r}$ we have
    \begin{align*}
            \det(I_n+ UV^T)= \det(I_r+V^TU).
    \end{align*}
    Moreover you can check if $I_n+ UV^T$ is invertible in time $O(nr^2+r^3)$.
\end{lemma}

Now, we are ready to prove our reduction for computing the determinant.

\begin{theorem}\label{theorem: Boostin-AC-AC-determinant-lemma}
 There is a randomized algorithm $\mathcal{X}$ that takes as input an invertible matrix $A \in \GL_n(\F_p)$, a parameter $\alpha \in (0,1/2]$ with $p \geq 3+1/\alpha$, and $\beta \in (0,1/2)$ and behaves as follows. $\mathcal{X}$ runs in time $\widetilde{O}(n^2)\log(1/\beta)/\alpha^2$, makes $O(\log(1/\beta)/\alpha^2)$ oracle queries to an average-case determinant calculating oracle $\mathcal{D}: \GL_n(\F_p) \rightarrow \F_p$ such that if 
\begin{align*}
    \Pr_{A \sim \GL_n(\F_p)}[\mathcal{D}(A)= \det(A)] \geq \frac 12+\alpha
\end{align*}
then 
\begin{align*}
    \Pr_{A \sim \GL_n(\F_p)}[\mathcal{X}(A, \alpha, \beta)= \det(A)] \geq 1-\beta-O(p^{-2n^{0.1}})/\alpha^2 .
\end{align*}
\end{theorem}

\begin{proof}
    The reduction is described in \cref{algo:99-percent-to-51-percent-determinant-2}.
  \begin{algorithm}[H]
\caption{$\mathcal{X} :\GL_n(\F_p) \to \F_p$, Hardness amplification for determinant computation}\label{algo:99-percent-to-51-percent-determinant-2}
\begin{algorithmic}[1]
    \Setup Oracle access to an algorithm $\mathcal{D} : \GL_n(\F_p) \to \F_p$
    \Require An invertible matrix $A \in \GL_n(\F_p)$, $\alpha \in [1/n,1/2]$, and $\beta \in (0,1/2)$.
    \Ensure A candidate for $\det(A)$, or $\bot$.
    \For{$i = 1,\ldots, \ceil{\frac{36 \log(1/\beta)}{\alpha^2}}$}
        \State Sample $U,V\sim\F_p^{n\times r}$where $r := \ceil{n^{0.1}}$. \label{line:determinant-ac-to-ac-sampling} 
        \State Compute $c_i=\det(I_r+V^TU)$ using Gaussian elimination
        \If{$c_i=0$}
            \State Set $t_i=\bot$.
        \Else
         \State Compute $\widetilde{A}_i= A(I_n+UV^T)$ using \cref{thm:rectangular-matrix-multiplication}. \label{line:matrix-computation-low-rank-shift-determinant}
        \State Set $t_i= \mathcal{D}(\widetilde{A}_i)/c_i$.
        \EndIf 
    \EndFor
    \State Return $\mathrm{MAJORITY(t_1,\dots,t_k)}$ for $k= \ceil{{36 \log(1/\beta)}/{\alpha^2}}$
\end{algorithmic}
\end{algorithm}
It is immediate that \cref{algo:99-percent-to-51-percent-determinant-2} makes $O(\log(1/\beta)/\alpha^2)$ oracle calls to $\mathcal{D}$ and runs in time $\widetilde{O}(n^2)\log(1/\beta)/\alpha^2$. Hence, it remains to prove the correctness of the algorithm.

For that, it suffices to show that $t_i = \det(A)$ with a probability greater than $1/2$, and then correctness follows by Chernoff bound (\cref{lem:Chernoff}). Indeed, observe that if $\det(I_r+V^TU) \neq 0$ and $\mathcal{D}(\widetilde{A_i}) = \det(\widetilde{A_i})$, then by Sylvester's identity (\cref{Sylvester-determinant-identity}), we have $t_i=\det(A)$. 

To finish the proof, we need to deal with the issue that $\mathcal{D}$ and $\mathcal{X}$'s success probabilities are (crucially) defined in terms of $A \sim \GL_n(\F_p)$, while \cref{cor:random-low-rank-shift-algorithmic-version} is (necessarily) defined in terms of $A \sim \F_p^{n \times n}$. (This is of course closely related to the question of how often $t_i = \bot$.) For this, we define\footnote{Notice that here and elsewhere we carefully exclude the case when $\det(A) = 0$.}
\begin{align*}
    \alpha' :=& \Pr_{A \sim \F_p^{n \times n}}[\mathcal{D}(A)=\det(A) \neq 0]\\
    =& \Pr_{A \sim \F_p^{n \times n}}[A \in \GL_n(\F_p)] \cdot \Pr_{A \sim \GL_n(\F_p)}[\mathcal{D}(A) = \det(A)] \\
    >& \Big(\frac{1}{2}+\alpha\Big)\Big( 1 - \frac{1}{p-1} \Big)
    \; ,
\end{align*}
where we have used the fact that
\[
    \Pr_{A \sim \F_p^{n \times n}}[A \in \GL_n(\F_p)] = \prod_{i=1}^n (1-p^{-i}) > \Big( 1 - \frac{1}{p-1} \Big)
    \; .
\]
In particular, since $p\geq 3+ 1/\alpha$, a short calculation shows that $\alpha'>1/2+\alpha/2$. 

Notice also that when $A \in \GL_n(\F_p)$ is invertible, the distribution of $A(I_n+UV^T)$ is the same as the distribution of $A+U'V^T$ for $U,V, U' \sim \F_p^{n \times r}$

So, let
\begin{align*}
    \mathsf{GOOD} 
        &:= \left\{A \in \F_p^{n \times n} \ : \  \Pr_{U',V \sim \F_p^{n \times r}}[\mathcal{D}(A+ U'V^T) = \det(A+U'V^T) \neq 0] \geq 1/2 + \alpha/4 \right\} 
    \; .
\end{align*}
By \cref{cor:random-low-rank-shift-algorithmic-version}, we have that
\[
    \Pr_{A \sim \GL_n(\F_p)}[A \notin \mathsf{GOOD}] \leq \frac{\Pr_{A \sim \F_p^{n \times n}}[A \notin \mathsf{GOOD}]}{\Pr_{A \sim \F_p^{n \times n}}[A \in \GL_n(\F_p)]} \leq \frac{64p^{-2r}}{\alpha^2},
\]
where we used the fact that $\Pr_{A \sim \F_p^{n \times n}}[A \in \GL_n(\F_p)] > 0.288.$

And, as we discussed above, for any fixed $A \in \GL_n(\F_p) \cap \mathsf{GOOD}$, we have 
\begin{align*}
    \Pr_{U, V \sim \F_p^{n \times r}}[\mathcal{D}(A(I_n+ UV^T))&= \det(A(I_n+ UV^T)) \neq 0] \\
    &= \Pr_{U',V \sim \F_p^{n \times r}}[\mathcal{D}(A+ U'V^T) = \det(A+U'V^T) \neq 0] \\
    &\geq 1/2+\alpha/4
    \; ,
\end{align*}
where the probability is over $U$, $V$, and the random coins of $\mathcal{D}$. 

Hence, if $A \in \GL_n(\F_p) \cap \mathsf{GOOD}$, then it follows immediately that in each iteration of the for loop, we have that $t_i = \det(A)$ with probability at least $1/2 + \alpha/4$, where the probability is over the randomness of $\mathcal{D}$ and the choice of $U,V$. Since the choice of $U,V$ and the randomness of $\mathcal{D}$ are independent in each iteration, it follows from the Chernoff-Hoeffding bound (\cref{lem:Chernoff}) that the probability that $t_i = \det(A)$ for fewer than half of the values of $i$ is at most
    \[
        e^{- \delta^2 \mu/2} \leq e^{-18\log(1/\beta)\alpha^2 /(18\alpha^2)} =\beta
        \; ,
    \]
    where $\mu := \ceil{36\log(1/\beta)/\alpha^2}(1/2+\alpha/4) \geq 18\log(1/\beta)/\alpha^2$ is a lower bound on the expected number of correct answers and $\delta := \alpha/(2+\alpha) \geq \alpha/3$. The result then follows by union bound.
    
\end{proof}

\begin{comment}
  
\end{comment}

\section{Worst-case to average-case reductions for the trace of matrix polynomials}
\label{app:trace}

In this section, we prove \cref{thm:wc-ac-for-matrix-polynomials-trace}, which shows a worst-case to average-case reduction for computing the trace of a matrix polynomial $P \in \F_p\langle X_1,\ldots, X_\ell, \cdot^T \rangle$. The proof is very similar to the proof of \cref{thm:wc-ac-for-matrix-polynomials} (which gave the analogous fact without taking a trace). The key technical difference is that we do not have a verification procedure like Freivalds' algorithm (as presented in \cref{thm:Freivald_for_polynomials}) for the trace of a polynomial. We therefore replace this verification procedure by a simple majority vote, and as a result, our reduction only works when the average-case oracle succeeds with probability $1/2 + \eps$.

The key step is the following theorem, which is analogous to \cref{thm:sac-to-ac-for-polynomials}, except that it works with the trace of the matrix polynomial $P \in \F_p\langle X_1,\ldots, X_\ell, \cdot^T \rangle$, instead of the (matrix) value of the polynomial $P$.

\begin{theorem}
    \label{thm:sac-to-ac-for-polynomials-trace}
    For any prime $p$ and polynomial $P \in \F_p\langle X_1,\ldots, X_\ell, \cdot^T \rangle$ with degree $d \geq 2$ and $s$ monomials, there is a randomized oracle algorithm $\mathcal{C}$ that takes as input matrices $\vec{A} := (A_1,\ldots, A_\ell) \sim (\F_p^{n \times n})^\ell$ and an advantage lower bound $\eps \in (0,1/2)$ and behaves as follows. $\mathcal{C}$ runs in time $\poly(s,d,\ell) \cdot 2^d n^2 \log(1/\eps)/\eps^2$ and makes $O(d/\eps^2)$ oracle queries to (a possibly randomized oracle) $\mathcal{D} : (\F_p^{n \times n})^\ell \to \F_p$ such that if 
    \[
        \Pr_{\vec{A} \sim (\F_p^{n \times n})^\ell}[\mathcal{D}(\vec{A}) = \Tr(P(\vec{A}))] \geq 1/2 + \eps
        \; ,
    \]
     then 
    \[
        \Pr_{\vec{A} \sim (\F_p^{n \times n})^\ell}[\mathcal{C}(\vec{A},\eps) = \Tr(P(\vec{A}))] \geq 1-2^{-d}/10
        \; .
    \]
   
\end{theorem}
\begin{proof}
    The oracle algorithm $\mathcal{C}$ is presented in \cref{alg:ac-ac-polynomials-trace}. 

       \begin{algorithm}[H]
\caption{$\mathcal{C} : (\F_p^{n \times n})^\ell \to \F_p$, average-case amplification for the trace of matrix polynomials\label{alg:ac-ac-polynomials-trace}}
\begin{algorithmic}[1]
    \Setup A prime $p$ and polynomial $P \in \F_p\langle X_1, \ldots, X_\ell, \cdot^T \rangle$ with degree $d \geq 2$, and oracle access to an algorithm $\mathcal{D} : (\F_p^{n \times n})^\ell \to \F_p$ (which is meant to compute $\Tr(P)$ with probability at least $1/2 + \eps$).
    \Require A list of matrices $\mathbf{A}:=(A_1,\ldots,A_\ell) \in (\F_p^{n \times n})^\ell$ and $\eps \in (0,1/2)$.
    \Ensure A candidate for $\Tr(P(\mathbf{A}))$.

    \For{$i = 1,\ldots, \ceil{100 d/\eps^2}$}
        \State Sample $U\sim\F_p^{n\times r}$ and $\vec{V} := (V_1,\ldots,V_\ell) \sim (\F_p^{n \times r})^\ell,
        $ where $r := \ceil{10d \log(1/\eps)}$. \label{line:polynomial-ac-to-ac-trace-sampling}

        \State Compute
        $\widetilde{\mathbf A} := \mathbf{A} + U \mathbf{V}^T = (A_1 + UV_1^T,\ldots,A_\ell + UV_\ell^T)$.
       
        \label{line:polynomial-ac-to-ac-trace-low-rank-shift}

        \State Compute
        $\Delta := \Delta_P(\mathbf A;U,\mathbf V) :=P(\widetilde{\mathbf A})-P(\mathbf A)$ as in \cref{cor:low_rank_error_term_exactly_what_we_need-2}. \label{line:polynomial-ac-to-ac-trace-Delta}

        \State Compute
        $t_i :=\mathcal{D}(\widetilde{\mathbf A})
        - \Tr(\Delta)$. \label{line:polynomial-ac-to-ac-trace-C}
    \EndFor

    \State \Return the most common value among the $t_i$.
\end{algorithmic}
\end{algorithm}

    Clearly the number of oracle calls made by $\mathcal{C}$ is $O(d/\eps^2)$. We must show that the running time of $\mathcal{C}$ is $\poly(s,d,\ell) \cdot 2^d n^2 \log(1/\eps)/\eps^2$. Since the for loop runs $O(d/\eps^2)$ times, it suffices to show that the running time of each step inside the for loop is bounded by $\poly(s,d,\ell) \cdot 2^d n^2 \log(1/\eps)$. Indeed, this is immediate from \cref{cor:low_rank_error_term_exactly_what_we_need-2} (and identical to the analogous proof of \cref{thm:sac-to-ac-for-polynomials}).

    It remains to show that the resulting algorithm $\mathcal{C}$ succeeds with probability $1-2^{-d}/10$, provided that the oracle $\mathcal{D}$ succeeds with probability at least $1/2 + \eps$, as in the theorem statement.
    
    To that end, it suffices to argue that with probability at least $1-2^{-d}/10$, we have that $t_i = \Tr(P(\vec{A}))$ for the majority of the values of $i$, where the probability is over the choice of $\vec{A}$, $U$, and $\vec{V}$.

    To that end, let 
    \[
        \mathsf{GOOD} := \left\{ \vec{A} \in (\F_p^{n \times n})^\ell \ : \ \Pr_{U \sim \F_p^{n \times r}, \vec{V} \sim (\F_p^{n \times r})^\ell}[\mathcal{D}(\vec{A} + U\vec{V}^T) = \Tr(P(\vec{A} + U\vec{V}^T))] \geq 1/2 + \eps/2 \right\}
        \; .
    \]
    By \cref{cor:random-low-rank-shift-algorithmic-version}, we see that 
    \[
    \Pr_{\vec{A} \sim (\F_p^{n \times n})^\ell}[\vec{A} \notin \mathsf{GOOD}] \leq 4p^{-2r}/\eps^2 \leq 2^{-d}/20
    \; .
    \]
    And, for any fixed $\vec{A}$, if $\vec{A} \in \mathsf{GOOD}$, then it follows immediately that in each iteration of the for loop, we have that $t_i = \Tr(P(\vec{A}))$ with probability at least $1/2 + \eps/2$, where the probability is over the randomness of $\mathcal{D}$ and the choice of $U, \vec{V}$. Since the choice of $U,\vec{V}$ and the randomness of $\mathcal{D}$ are independent in each iteration, it follows from the Chernoff-Hoeffding bound (\cref{lem:Chernoff}) that the probability that $t_i = \Tr(P(\vec{A}))$ for fewer than half of the values of $i$ is at most
    \[
        e^{- \delta^2 \mu/2} < 2^{-d}/20
        \; ,
    \]
    where $\mu := \ceil{100d/\eps^2}(1/2+\eps/2) \geq 50d/\eps^2$ is a lower bound on the expected number of correct answers and $\delta := \eps/(1+\eps) \geq \eps/2$ is such that $(1-\delta)(1/2+\eps/2) = 1/2$. The result then follows by union bound.
\end{proof}

From this, it is quite straightforward to prove \cref{thm:wc-ac-for-matrix-polynomials-trace}, as follows.

\begin{proof}[Proof of \cref{thm:wc-ac-for-matrix-polynomials-trace}]
On input $\mathbf{M}$ and $\eps \in (0,1/2)$, the algorithm $\mathcal{B}$ simply runs the procedure from \cref{cor:WC-to-SAC-matrix-trace-polynomials}, but on each oracle query $\vec{A}$, it computes the response as $\mathcal{C}(\vec{A},\eps)$, where $\mathcal{C}$ is the procedure from \cref{thm:sac-to-ac-for-polynomials-trace} (which itself makes oracle calls to $\mathcal{D}$). The correctness of the algorithm follows immediately from \cref{thm:sac-to-ac-for-polynomials-trace,cor:WC-to-SAC-matrix-trace-polynomials}. The running time of the algorithm is dominated by the $2^{d+1}-1 = O(2^d)$ simulated oracle queries. Indeed, by \cref{thm:sac-to-ac-for-polynomials-trace}, together these simulated oracle queries cost $O(d 2^d/\eps^2)$ queries to $\mathcal{D}$ and time $\poly(\ell,s,d) 2^{2d} n^2 \log(1/\eps)/\eps^2$, as claimed.
\end{proof}

\newpage

\section{Error-correcting code with almost linear encoding and decoding time}\label{app:ECC-decoding}

Let $\F_q$ be a finite field, and $n \leq N$ be integers. An \emph{encoding} $\Enc: \F_q^n \rightarrow \F_q^N$ is an injective linear map given by $\Enc(x)=Gx$, where $G \in \F_q^{N \times n}$ satisfying $\rank(G)=n$. A \emph{linear code} $C\subseteq \F_q^N$ is the image of the encoding $\{Gx : x \in \F_q^n\} \seq \F_q^N$, and the matrix $G$ is called the generating matrix of $C$.
Each element $c \in C$ is called a codeword of $C$.
The dimension of the code $C$ is $\dim(C):=n$ and the length of the code is $N$.
The rate of $C$ is $n/N \leq 1$.
The (relative) distance of a code $C$, denoted $\dist(C)$, is the minimum Hamming distance between two distinct codewords, 
\begin{equation*}
    \dist(C):= \frac{1}{N} \cdot \min_{\substack{x, y \in C,\\ x\neq y}}\abs{\{\,i \in [N]: x_i \neq y_i\,\}}\;.
\end{equation*}
Equivalently, for linear codes
$\dist(C) = \frac{\min_{x \in C,\\ x\neq 0 }\mathrm{wt}(x)}{N}$, where $\mathrm{wt}(x) = \abs{\{i \in [N] : x_i \neq 0\}}$.

We will work with codes whose generating matrices can be efficiently partitioned into full-rank matrices.
\begin{definition}[Full-rank partition]\label{def:full-rank-partition}
A full-rank partition of $G\in\mathbb F^{N\times n}$, where $N=kn$, is a partition
$$
[N]=R_1\sqcup\cdots\sqcup R_k
$$
such that $|R_i|=n$ and $G_{R_i}$ is invertible for every $i$.
\end{definition}

The main result of this section is the following theorem.

\begin{restatable}{theorem}{CodeTheorem}\label{thm:decodable-code}
Fix a prime $p$, and let $\F = \F_p$, and let $n \in \N$ be sufficiently large, so that $n > \exp({\poly(p))}$.
There exist absolute constants $K = 90$, $\delta \geq 1/25$ and $\tau \geq 1/200$ satisfying the following.
There exists a linear error-correcting code $C:\F^n \to \F^N$ with the generating matrix $G \in \F^{N \times n}$ satisfying the following guarantees.
    \begin{enumerate}
        \item $N = Kn$.
        \item $\dist(C) \geq \delta$.
        \item $C$ is encodable in time $\widetilde{O}(n)$.
        \item $C$ has a decoding algorithm from radius up to $\tau$ with running time $\widetilde{O}(n)$.
        \item The generating matrix $G \in \F^{N \times n}$ for $C$ has a full-rank partition.
        That is, after a permutation of the rows, $G$ can be expressed as $[G_1^T \, G_2^T \, \cdots \, G_K^T]^T$, and for all $i \in [K]$ the matrix $G_i \in \F^{n \times n}$ is full-rank. Furthermore, the full-rank partition can be found in time $\widetilde{O}(n^2)$.
        \item Given a matrix $A \in \F^{n \times n}$, the computations of $AG_i^{-1}$ can be performed in $\widetilde{O}(n^2)$ time for all $i \in [K]$.\label{item:mult}
    \end{enumerate}
\end{restatable}

\subsection{The ingredients}
Before proving \cref{thm:decodable-code}, we define the components required for our construction.
The key ingredient of the construction is \emph{code concatenation}. Specifically, we concatenate a good linear code with Reed-Solomon code, and then concatenate the obtained code with another Reed-Solomon code.

We start with the following claim, saying that there are good error-correcting codes over $\F_p$.

\begin{claim}[Good linear code with a full rank partition]\label{claim:random-code}
    Let $p$ be a prime, let $d \in \N$ be sufficiently large, and let $k \geq 5$ be an integer.
    There exists a linear code $C \colon \F_p^d \to \F_p^{kd}$ such that
    $C(x) = Gx$ for some $G \in \F_p^{kd \times d}$ satisfying the following guarantees.
    \begin{enumerate}
        \item The distance of $C$ is $>0.2$.
        \item $C$ has a decoding algorithm that runs in time $p^{O(d)}$ and decodes from radius up to $0.1$.
        \item $G$ has a full-rank partition, i.e., it can be written as $G = [G_1,\dots G_k]^T$, where each $G_i \in \F_p^{d \times d}$ is invertible.
    \end{enumerate}

    There exists a deterministic algorithm that given $d$ runs in time $p^{O(d^2)}$, and returns the generating matrix $G \in \F_p^{kd \times d}$ of the desired code $C$.
    
\end{claim}

\begin{proof}
    We first show that if $G \in \F_p^{kd \times d}$ is chosen uniformly at random, then the corresponding code $C$ satisfies the desired properties with constant probability $c_0 > 0$, and furthermore, we can verify that indeed $C$ satisfies these properties in time $p^{O(d)}$.

    Indeed, if $G \in \F_p^{kd \times d}$ is a uniformly random matrix, then for every $x \in \F_p^d \setminus \{0\}$ we have
    \begin{equation*}
        \Pr[wt(Gx) \leq 0.2 kd] = \frac{\sum_{w=0}^{0.2kd} \binom{kd}{w} (p-1)^w}{p^{kd}}
        < \frac{2^{H(0.2)kd} \cdot (p-1)^{0.2kd}}{p^{kd}}
        = \left( \frac{2^{H(0.2)} \cdot (p-1)^{0.2}}{p}\right)^{kd} \;,
    \end{equation*}
    where $H(x) =  x\log_2(\frac{1}{x}) + (1-x)\log_2(\frac{1}{1-x})$ is the binary entropy function.
    Using the fact that $H(0.2) < 0.722$ we have
    $\frac{2^{H(0.2)} \cdot (p-1)^{0.2}}{p} < \frac{1.65(p-1)^{0.2}}{p} < p^{-1/4}$ for all $p \geq 2$,
    and taking the union bound over all $p^d-1$ possible $x \in \F_p^d \setminus \{0\}$, we get 
    $\Pr[\dist(C) \leq 0.2] \leq p^d \cdot p^{-kd/4} = p^{-(k/4-1)d} \leq p^{-d/4}$ for $k \geq 5$.

    The decoding algorithm of $C$ works trivially by getting a corrupted word $w \in \F_p^{kd}$, generating all codewords $\{Gx : x \in \F_p^d\}$ and returning the closest codeword to $w$. This works up to radius $0.1$, which is half the distance of $C$.

    For the full-rank partition property, we note that in a uniformly random matrix $G$, each $d$ rows are linearly independent with probability at least $(1-p^{-d})(1-p^{-(d-1)})\cdots(1-p^{-1}) > 0.288$, and hence $G$ has a full-rank partition with probability at least $0.288^k$ which is bounded away from zero.

    Therefore, with probability at least $c_0 = 0.288^k - p^{-(k/4-1)d}$ the matrix $G$ satisfies both properties,
    and it can be verified deterministically by simply checking the weight of $Gx$ for all $x \in \F_p^d$, and that each $G_i$ is invertible for all $i \in [k]$. Both can clearly be done in $p^{O(d)}$ field operations.

    The discussion above naturally defines a randomized algorithm that given $d$ runs in time $p^{O(d)}$ and returns the generating matrix $G \in \F_p^{kd \times d}$ of the desired code $C$. Furthermore, since we can verify that $C$ has the desired properties, the randomized algorithm is a zero-error algorithm, i.e., it either returns the desired code $C$ or outputs $FAIL$.

    Observing that the randomized algorithm above uses $O(d^2)$ random symbols from $\F_p$, it can be turned into a deterministic brute-force algorithm that tries all possible $kd \times d$ generating matrix $G$, and returns the first one with the desired properties.
\end{proof}

A Reed-Solomon code encodes a message univariate polynomial $f(x)$ of degree less than $k$ into its evaluation at $n$ distinct field points.
\begin{definition}[Reed-Solomon code]
    For integers $k\leq n$, a finite field $\F_q$ of size $q\geq n$, and a set of distinct evaluation points $\alpha_1,\ldots,\alpha_n\in\F_q$, the \emph{Reed-Solomon code} is given by the encoding $\Enc\colon\F_q^k\to\F_q^n$ defined as follows,
    \[\Enc(c_0,\ldots,c_{k-1})=(f(\alpha_1),\ldots,f(\alpha_n))\;,\]
    where $f(x)=\sum_{i=0}^{k-1}c_i x^i$.
\end{definition}

Gao gave an efficient decoding algorithm for Reed-Solomon codes~\cite{Gao03}.
\begin{lemma}[Decoding Reed--Solomon codes \cite{Gao03}]\label{lemma:gao-RS}
    Fix a finite field  $\F_q$ and $k < n$.
    Let $RS \colon \F_q^k \to \F_q^n$ be the Reed-Solomon code over $\F_q$ evaluating a polynomial of degree at most $k-1$ in $n$ distinct points in $\F_q$.
    The code $RS$ has a decoding algorithm from radius up to $\frac{n-k}{2n}$ that works in $\widetilde{O}(n)$ field operations.
\end{lemma}

\begin{definition}[Concatenated codes]
Let $p$ be a prime, and let $q=p^d$ for some $d \in \N$. Let $C_\cin \colon \F_p^d \to \F_p^D$ and $C_\cout \colon \F_q^t \to \F_q^T$ be two linear error-correcting codes. Their \emph{concatenated code} $C = C_\cout \circ C_\cin$ is defined as $C \colon \F_p^{dt} \to \F_p^{DT}$, where
    \[
        \Enc(m) = (\Enc_\cin(\Enc_\cout(m)_1), \dots, \Enc_\cin(\Enc_\cout(m)_T))\;,
    \]
where we treat $m \in \F_p^{dt}$ as $(m_1, \ldots , m_t) \in \F_q^t$ and $\Enc_\cout(m) = (\Enc_\cout(m)_1 , \ldots , \Enc_\cout(m)_T) \in \F_q^T$.

That is, given a message $m \in \F_p^{dt}$, we break it into $t$ blocks of length $d$, and write it as $m=(m_1, \ldots , m_t) \in (\F_p^d)^t$.
Then treating each $m_i$ as an element of $\F_q$, we compute $\Enc_\cout(m) \in \F_q^T$.
Finally, treating each symbol of $\Enc_\cout(m)$ as $\Enc_\cout(m)_i \in \F_p^d$, we compute $\Enc_\cin(\Enc_\cout(m)_i) \in \F_p^D$ for each of the $T$ symbols, which gives us a string of total length $DT$ over $\F_p$.
\end{definition}

\begin{fact}\label{fact:concat-codes-distance}
    Let $p$ be a prime, and let $q=p^d$ for some $d \in \N$.
    Let $C_\cin \colon \F_p^d \to \F_p^D$ and $C_\cout \colon \F_q^t \to \F_q^T$ be two linear error-correcting codes, and let $C \colon \F_p^{dt} \to \F_p^{DT}$ be their concatenation.
    Then $\dist(C) \geq \dist(C_\cin) \cdot \dist(C_\cout)$.
\end{fact}

We will also need the following fact about Vandermonde matrices, namely that the transposed Vandermonde matrices, and the inverse Vandermonde matrices admit efficient matrix-vector multiplication (see, e.g., \cite[Chapter~3]{P01}).
\begin{proposition}\label{prop:vandermonde}
Let $\F_q$ be a finite field, and $x_1,\ldots,x_n\in\F_q$ be pairwise distinct elements of the field. Let $n \leq q$ be a positive integer, and let $V=V_{n,m}(x_1,\ldots,x_n)\in\F_q^{n \times m}$ be a Vandermonde matrix, defined as $V_{i,j}=(x_i)^{j-1}$. That is,
\begin{equation*}\label{eq:vandermonde}
    V = 
    \begin{pmatrix}
        1 & x_1 & (x_1)^2 & \cdots & (x_1)^{m-1}\\
        1 & x_2 & (x_2)^2 & \cdots & (x_2)^{m-1}\\
        \vdots & \vdots & \vdots & \ddots & \vdots\\
        1 & x_n & (x_n)^2 & \cdots & (x_n)^{m-1} \;.
    \end{pmatrix}
\end{equation*}

There are deterministic algorithms running in $\widetilde{O}(n+m)$ field operations for each of the following operations.
\begin{enumerate}
    \item Given a vector $\vec{u} \in \F_q^m$ and $x_1,\ldots, x_n \in \F_q$, the algorithm outputs $V \vec{u}$. \label{item:1}
    \item Given a vector $\vec{u} \in \F_q^n$ and $x_1,\ldots, x_n \in \F_q$, the algorithm outputs $\vec{u}^T V$. \label{item:2}
    \item If $n=m$, given a vector $\vec{u} \in \F_q^n$ and $x_1,\ldots, x_n \in \F_q$, the algorithm outputs $V^{-1} \vec{u}$. \label{item:3}
    \item If $n=m$, given a vector $\vec{u} \in \F_q^n$ and $x_1,\ldots, x_n \in \F_q$, the algorithm outputs $\vec{u}^T V^{-1}$. \label{item:4}
\end{enumerate}
\end{proposition}

\subsection{Code construction}

The following concatenation lemma is the key step in our code construction.

\begin{lemma}[adapted from {\cite[Lemma~19]{SS25}}]\label{lemma:concatenated-codes}
Fix a prime $p$, $K_\cin \geq 1$ and $K_\cout = 3$, and let $K = K_\cin \cdot K_\cout$.
For $d \in \N$, let $q = p^d$,
and let $t \in \N$ be such that $K_\cout t \leq p^d$.

Assume that $C_\cin: \F_p^{d} \to \F_p^{K_\cin d}$ is a linear code defined as $C_\cin(x)=Mx$ for some generating matrix $M \in \F_p^{K_\cin d \times d}$ given together with its full-rank partition.
Furthermore, assume that $C_\cin$ is encodable in time $E(d)$ and has a decoding algorithm from radius up to $\tau>0$ with running time $D(d)$.

Let $RS: \F_q^t \to \F_q^{K_\cout t}$ be the Reed-Solomon code over the alphabet $\F_{q = p^d}$.

Then, the concatenated code $\Enc: \F_p^{dt} \to \F_p^{K_\cin K_\cout dt}$ with $RS$ as the outer code and $C_\cin$ as the inner code has the following properties.
    \begin{itemize}
        \item $\Enc$ is encodable in time $\widetilde{O}(K_\cout t) \cdot \polylog(p) \cdot \poly(d) \cdot E(d)$.
        \item $\Enc$ has a decoding algorithm from radius $\tau/3$ in time $\widetilde{O}(K_\cout t) \cdot \polylog(p) \cdot \poly(d) \cdot D(d)$.
        \item The generating matrix $G$ of $\Enc$ has a full-rank partition $\{G_1,\dots,G_{K_\cin K_\cout}\}$. Furthermore, the full-rank partition can be found in time $O(K_\cin \cdot K_\cout \cdot d^3 t^2)$
        \item Given a matrix $A \in \F_p^{dt \times dt}$, the computations of $AG_i^{-1}$ for any $i \in [K_\cin K_\cout]$ can be performed in $\widetilde{O}(d^3 t^2) \cdot \polylog(p)$ time.
    \end{itemize}
\end{lemma}
\begin{proof}
    We analyze the properties of the concatenated code. 
    
    \paragraph{Encoding:}
    The outer Reed-Solomon code can be encoded in $\widetilde{O}(K_\cout t)$ field operations by \cref{prop:vandermonde}. Then, we apply the inner code $C_\cin$ to each block of the outer RS code. Since there are $K_\cout t$ output blocks in total, it takes $\tilde{O}(K_\cout t) \cdot E(d)$ time to apply the inner code to all blocks of the Reed-Solomon encoding. Since the field operations over $\F_q$ can be performed in time $\polylog(q) = \poly(d\log(p))$, for constant $K_\cout$ the total encoding time of the concatenated code is $\widetilde{O}(K_\cout t) \cdot \polylog(p) \cdot \poly(d) \cdot E(d)$.

    \paragraph{Decoding Algorithm:}
    Now, we describe the working of the decoding algorithm for $C$. Assume that we get a $\widetilde{y} \in \F_p^{K_\cin K_\cout dt}$ that is $\tau/3$-close to the encoding of a message $x \in \F_p^{dt}$. Markov's inequality (\cref{lem:Markov}) implies that at least $2/3$ fraction of the outer blocks are $\tau$-close to $\C_\cin$.
    
    We apply the decoder of $\C_\cin$ on each outer block. If the decoder fails on a particular block, we decode that block to $0$. Note that since the decoder of $\C_\cin$ works up to radius $\tau$, at least $2/3$ fraction of the blocks will be decoded to the closest codeword of $C(x)$.
    
    Since the first step of the decoding decoded at least $2/3$-fraction of the blocks of $C(x)$ correctly,
    the Reed-Solomon decoder~\cref{lemma:gao-RS} for the outer code, decodes $C(x)$ correctly.
    Note that since the rate of the Reed-Solomon code is $1/K_\cout = 1/3$, the fraction of incorrect blocks is at most $1/3$, which corresponds to the unique decoding regime.
    
    The total running time is upper bounded by 
      \begin{inparaenum}[(i)]
      \item $O(K_\cout t \cdot D(d))$, since we make $K_\cout t$ calls to the decoding algorithm of $C_\cin$, and
      \item $\tilde{O}(K_\cout t)$ field operations over $\F_q$, which corresponds to the decoding time of the Reed-Solomon code~\cref{lemma:gao-RS}.
    \end{inparaenum}
    Therefore, the total running time of the decoding algorithm is upper bounded by $\widetilde{O}(K_\cout t) \cdot \polylog(p^d) + O(K_\cout t \cdot D(d))$, which is upper bounded by $\widetilde{O}(K_\cout t) \cdot \polylog(p) \cdot \poly(d) \cdot D(d)$.

    \paragraph{Full-Rank Partition:}
    Observe that if $M \in \F_p^{K_\cin d \times d}$ is the generating matrix of $C_\cin$ and $V \in \F_q^{K_\cout t \times t}$ is the Vandermonde matrix representing the outer RS code, then the generating matrix $G \in \F_p^{K_\cin K_\cout \cdot dt \times dt}$ of $\Enc$ is given by $G=\widetilde{M} \cdot \widetilde{V}$, where $\widetilde{M} \in \F_p^{K_\cout K_\cin dt \times K_\cout dt}$ is the block-diagonal matrix with $M$ on its diagonal (i.e. $\widetilde{M}= I_{K_\cout t} \otimes M$) and $\widetilde{V} \in \F_p^{K_\cout dt \times dt}$ is the representation of $V$ over $\F_p$. In other words, $\widetilde{V}$ is formed by replacing every element $\beta \in \F_{q=p^d}$ of $V$ by its $d \times d$ multiplication matrix over $\F_p$. 
    
    Now, we describe the full-rank partitions of $G$.
    
    Let $(M_1, \ldots, M_{K_\cin})$ be the full-rank partitions of $M$ with $M_i \in \F_p^{d \times d}$,
    and view $\widetilde{V} \in \F_p^{K_\cout dt \times dt}$ as consisting of $K_\cout$ contiguous blocks
    $V_1, \ldots, V_{K_\cout} \in \F_p^{dt \times dt}$ in the order from top to bottom. 
    Each $V_i \in \F_p^{dt \times dt}$ can be viewed as the representation of a $t\times t$ Vandermonde matrix over $\F_q$, and is therefore invertible.
        
    Now, for all $(a,b) \in [K_\cin] \times [K_\cout]$, we get a partition of $G$ with the full-rank matrices defined as $G_{a,b}=(I_t \otimes M_a) \cdot V_b$. Note that since both $(I_t \otimes M_a)$ and $V_b$ are invertible, $G_{ab}$ is also invertible. Furthermore, computing $G_{ab}$ involves $t$ multiplications of $M_a \in \F_p^{d \times d}$ and submatrices of $V_b$ of dimensions $d \times dt$.
    Such multiplication takes $O(d^3t)$ time, and hence, $G_{ab}$ can be computed in time $O(d^3 t^2)$. 
    Since there are $K_\cin\cdot K_\cout$ full-rank blocks in total, the time taken to find the full-rank partition of $G$ is dominated by $O(K_\cin\cdot K_\cout \cdot d^3 t^2)$.
    
    \paragraph{Fast multiplication with block inverses:} 
    Let $A \in \F_p^{dt \times dt}$. Since $G_{a,b}^{-1}=V_b^{-1}(I_t\otimes M_a^{-1})$, we have $AG_{a,b}^{-1} = B \cdot (I_t\otimes M_a^{-1})$ for $B=AV_b^{-1}$.
    
    We show that each row of $B$ can be computed in $\widetilde{O}(d^2 t)$ field operations over $\F_p$. Let $r \in \F_p^{dt}$ be a row vector, and our goal is to compute $r V_b^{-1}$.
    
    Note that for a column vector $c \in \F_p^{dt}$ we can indeed compute $V_b^{-1} c$ in $\widetilde{O}(d^2 t)$ operations over $\F_p$.
    This is because we can think of $c$ as a vector consisting of $t$ blocks $(c_1,\dots,c_t) \in (\F_p^d)^t$, where we treat each block of length $d$ as an element in $\F_q$.    
    Similarly, we think of $V_b$ as a $t \times t$ Vandermonde matrix over $\F_{q=p^d}$, where each block is a matrix $m(\beta) \in \F_p^{d \times d}$ for some $\beta \in \F_q$, such that for all $\sigma \in \F_p^d$ treated as an element of $\F_q$ the matrix-vector multiplication $m(\beta) \cdot \sigma$ corresponds to multiplication of $\beta \cdot \sigma$ in $\F_q$.

    Therefore, by \cref{item:3} of \cref{prop:vandermonde}, $V_b^{-1} c$ is computable in $\widetilde{O}(t)$ field operations over $\F_q$, and each multiplication over $\F_q$ costs $O(d^2)$ operations over $\F_p$. Hence, $V_b^{-1} c$ is computable in $\widetilde{O}(d^2 t)$ operations over $\F_p$.

    However, what we really need to compute is $r V_b^{-1}$ for a \emph{row} vector $r \in \F_p^{dt}$. Note that thinking of $r$ as $(r_1,\dots,r_t) \in (\F_p^d)^t$, where each $r_i$ is treated as an element in $\F_q$, we cannot apply the same logic as above, because $r_i \cdot m(\beta)$ \emph{does not correspond to multiplication} $r_i \cdot \beta$ over $\F_q$. This is because only the product $m(\beta) \cdot \sigma$ with a column vector $\sigma \in \F_p^d$ corresponds to the field operation over $\F_q$.
    
    We overcome this by applying a certain operator that transposes each block of $V_b^{-1}$, i.e. replaces $m(\beta)$ with $m(\beta)^T$. For the transposed matrix $m(\beta)^T$, the vector-matrix multiplication on the left $r_i \cdot m(\beta)^T$ corresponds to the product $r_i \cdot \beta$ in the field $\F_q$.

    Specifically, we make the following observation.
    \begin{claim}\label{claim:conj-transpose}
        There exists an invertible matrix $Q \in \F_p^{d \times d}$ such that $Q \cdot m(\beta) \cdot Q^{-1} = m(\beta)^T$ for all $\beta \in \F_q$.
        Furthermore, $Q$ and $Q^{-1}$ can be computed in $O(d^3)$ field operations over $\F_p$.
    \end{claim}
    We defer the proof to the end of the section. 

    Given such a matrix $Q$, let $D = I_t \otimes Q \in \F_p^{dt \times dt}$ be the block diagonal matrix with $Q$ on the diagonal. In particular $D^{-1}$ is the block diagonal matrix with $Q^{-1}$ on the diagonal. Therefore, the matrix $W = D V_b^{-1} D^{-1} \in \F_p^{dt \times dt}$ corresponds to the same Vandermonde matrix as $V_b^{-1}$, but it allows multiplication by a row vector on the left. We have    
    \begin{equation*}
        r V_b^{-1}
        = (r D^{-1}) W D \;.
    \end{equation*}
    Therefore, if we know $Q^{-1}$ (which can be computed once in $O(d^3)$ field operations), then $r D^{-1}$ is computable in time $O(d^2 t)$.
    Denoting $s = r D^{-1} \in (\F_p^d)^t$, we can apply \cref{item:4} of \cref{prop:vandermonde} and compute $s W$ in $\widetilde{O}(t) \cdot O(d^2)$ field operations over $\F_p$. Given $s W \in \F_p^{dt}$, we can compute $r V_b^{-1} = s W D$ in $O(d^2 t)$ field operations, as required.

    Each row of $B$ can be computed in total of $\widetilde{O}(t) \cdot O(d^2) = \widetilde{O}(d^2 t)$ field operations over $\F_p$. Therefore, $B$ is computable using $td \cdot \widetilde{O}(d^2 t) = \widetilde{O}(d^3 t^2)$ field operations over $\F_p$.

    \medskip
    
    Finally, since $M_a$ is a $d \times d$ matrix, $M_a^{-1}$ can be computed by Gaussian elimination in $O(d^3)$ field operations over $\F_p$,
    and viewing $B$ as $B = (B_1, B_2, \ldots, B_t)$ with $B_i\in\F_p^{dt \times d}$, each block multiplication $B_iM_a^{-1}$ takes $O(dt \cdot d^2)$ field operations. Hence, $B \cdot (I_t \otimes M_a)^{-1}$ can be computed in $O(d^3 t^2)$ field operations. Therefore, the total running time is $\widetilde{O}(d^3 t^2) \cdot \polylog(p)$.

    This completes the proof of \cref{lemma:concatenated-codes}.
\end{proof}

    We are now ready to prove \cref{thm:decodable-code}.

    \begin{proof}[Proof of~\cref{thm:decodable-code}]
    We construct $C \colon \F_p^n \to \F_p^{O(n)}$ using two applications of code concatenation from \cref{lemma:concatenated-codes}.
    We first show such a code for $n$ of the form $n = d_1 t_1 t_2$, where $d_1,t_1,t_2 \in \N$ satisfy
    $d_1 = \Theta(\log_p\log_p(n))$, $t_1 \leq p^{d_1}/K_\cout$, and $t_2 \leq p^{d_1t_1}/K_\cout$.
    Then we modify the construction and show such codes for every $n \in \N$.

    Fix parameters $d_1,t_1,t_2 \in \N$.
    Let $K_\cin=5$ as in \cref{claim:random-code}, such that
    there exists a code $C_\cin: \F_p^{d_1} \to \F_p^{K_\cin d_1}$ of rate $1/K_\cin = 1/5$ and distance $\delta_\cin>0.2$ that admits a full-rank partition.
    The generating matrix of $C_\cin$ is produced in time $p^{O(d_1^2)}$.
    
    Given the generating matrix $G \in \F_p^{K_\cin d_1 \times d_1}$, the encoding of $C_\cin$ works in $E(d_1) = O(d_1^2)$ field operations, and $C_\cin$ is decodable from radius up to $\tau_\cin = 0.1$ in time $D(d_1) = p^{O(d_1)}$.

    \begin{enumerate}
        \item We start by applying \cref{lemma:concatenated-codes} with the linear code $C_\cin: \F_p^{d_1} \to \F_p^{K_\cin d_1}$ as the inner code.
        For the outer code we set the parameters $q = p^{d_1}$ and $K_\cout = 3$,
        and take the Reed Solomon code $RS \colon \F_q^t \to \F_q^{K_\cout t}$ so that the rate of the code is $1/K_\cout=1/3$ and distance $2/3$.
        
        By \cref{lemma:concatenated-codes}, we get the concatenated code $C_1: \F_p^{d_1t_1} \to \F_p^{K_1 d_1t_1}$ with $K_1 = K_\cin \cdot K_\cout$ such that 
        \begin{itemize}
            \item $C_1$ is encodable in time $E_1(d_1,t_1) = \widetilde{O}(K_\cout \cdot t_1) \cdot \polylog(p) \cdot \poly(d_1)$.
            \item $C_1$ is decodable from radius $\tau_\cin/3 = 1/30$ using a decoding algorithm with running time $D_1(d_1,t_1)=\widetilde{O}(K_\cout \cdot t_1 \cdot p^{O(d_1)})$.
            
            \item The generating matrix of $C_1$ has a full-rank partition $\{G_1,\dots,G_{K_1}\}$ with each $G_i \in \F_p^{d_1t_1 \times d_1t_1}$ which can be computed in time $O(K_1 d_1^3 t_1^2)$. Furthermore, given a matrix $A \in \F_p^{d_1t_1 \times d_1t_1}$, the computation of $AG_i^{-1}$ for all $i \in [K_1]$ can be performed in $\widetilde{O}(d_1^3t_1^2)$ field operations.
        \end{itemize}
        
        \item Next we let $d_2 = d_1 \cdot t_1$ and $K_1 = K_\cin K_\cout$,
        and apply \cref{lemma:concatenated-codes} with $C_1 \colon \F_p^{d_2} \to \F_p^{K_1 d_2}$  as the inner code,
        and the Reed Solomon code $RS \colon \F_{q_2}^{t_2} \to \F_{q_2}^{K_\cout t_2}$ with rate $1/K_\cout=1/3$ and distance $2/3$ as the outer code.
        
        Since $C_1$ is decodable from radius $\tau_\cin/3$, 
        we get the concatenated code $C:\F_p^{d_2 t_2}  \to \F_p^{K_2 d_2 t_2}$ where $K_2 = K_1 \cdot K_\cout = K_\cin \cdot K_\cout^2$ such that 
        \begin{itemize}
            \item By \cref{fact:concat-codes-distance} the distance of $C$ is $\dist(C) \geq 0.2 \cdot (2/3) \cdot (2/3) = 4/45$.

            \item $C$ is encodable in time $E_2(d_1,t_1,t_2)
            = \widetilde{O}(K_\cout t_2) \cdot \polylog(p) \cdot \poly(d_2) \cdot E_1(d_1,t_1)
            = \widetilde{O}(K_\cout^2 \cdot \polylog(p) \cdot \poly(d_1 t_1) \cdot t_2)$.
            
            \item $C$ is decodable from radius $\tau_\cin/9 = 1/90$ using a decoding algorithm running in time $D_2(d_1,t_1,t_2)
            = \widetilde{O}(K_\cout t_2) \cdot \polylog(p) \cdot \poly(d_2) \cdot D_1(d_1,t_1)
            = \widetilde{O}(K_\cout^2 \cdot t_1 t_2 \cdot p^{O(d_1)})$.
            
            \item The generating matrix of $C$ has a full-rank partition $\{G_1,\dots,G_{K_2}\}$ with each $G_i \in \F_p^{d_2t_2 \times d_2t_2}$ which can be computed in time $O(K_2 d_2^3 t_2^2)$. Furthermore, given a matrix $A \in \F_p^{d_2t_2 \times d_2t_2}$, the computation of $AG_i^{-1}$ for all $i \in [K_2]$ can be performed in $\widetilde{O}(d_2^3t_2^2)$ field operations.
        \end{itemize}
    \end{enumerate}

    This completes the construction with the parameters $d_1,t_1,t_2$.
    Next we discuss how to construct the code $C \colon \F_p^n \to \F_p^{N = K_2 n}$ for all sufficiently large $n$ with the required parameters.

    Suppose first that $n$ can be written as $n = d_1 t_1 t_2$ where $d_1 = \Theta(\log_p\log_p(n))$, $t_1 \leq p^{d_1}/K_\cout$, and $t_2 \leq p^{d_2}/K_\cout$, where $d_2 = d_1 t_1$.
    By \cref{claim:random-code} the code $C_\cin$ with its generating matrix can be described in $p^{O(d_1^2)}$ time, which is $n^{o(1)}$ for $d_1 = \Theta(\log_p\log_p(n))$.
    Hence, the construction described above applies, and the encoding and decoding algorithms for $C$ run in time $\widetilde{O}(K_\cout^2 \cdot t_1 t_2 \cdot p^{O(d_1)}) = \widetilde{O}(n)$.

    \medskip
    
    Finally, we show how to modify the construction above to get the error-correcting code $C \colon \F_p^n \to \F_p^{2K_2 n}$ for an arbitrary $n$.
    Observe that we can find $n'$ of the form $n' = d_1 t_1 t_2$ satisfying the requirements above such that $n'=n-s$ for $s \in [0, O(\log_p(n))]$.%
    \footnote{Indeed, take $d_1 = \ceil{\log_p\log_p(n)} + O(1)$ and $t_1 = \ceil{\log_p(n)/d_1}$. 
    Setting $d_2 = d_1t_1, t_2 = \floor{n/d_2}$, and $n' = d_1t_1t_2$ we satisfy the desired requirements. Indeed, 
    \begin{enumerate}
        \item $0 \leq n-n' \leq d_2 \leq \log_p(n) + d_1 = O(\log_p(n))$
        \item $K_\cout t_1 = K_\cout \ceil{\log_p(n)/d_1} \leq 3 \log_p(n) \leq p^{O(1)} \cdot \log_p(n)\leq p^{d_1}$
        \item $K_\cout t_2 \leq n \leq p^{d_2}$
    \end{enumerate}
    }
    Let $s = n-n' = O(\log_p(n))$. Let $C'\colon\F_p^{n'}\to\F_p^{K'n'}$ be the code constructed above, with $K'=K_2 =45$, $\delta' = \dist(C') = 4/45$, $\tau' = 1/90$ and full-rank partition $[G'_1,\dots,G'_{K'}]$. For $x \in \F_p^n$ write $x^{(1)}=(x_1,\dots,x_{n'}) \in \F_p^{n'}$ and $x^{(2)}=(x_{s+1},\dots,x_n) \in \F_p^{n'}$, and define
    \begin{equation*}
        C(x) =
        \left(
        C'(x^{(1)}) \circ
        (x_{n'+1},\dots,x_n)^{K'}
        \right)
            \circ
        \left(
        (x_1,\dots,x_s)^{K'} \circ 
        C'(x^{(2)})
        \right)
        \;,
    \end{equation*}
    Note that $C(x)$ consists of 
    \begin{inparaenum}[(i)]
      \item $C'(x^{(1)})$ -- the encoding of $x^{(1)}$ of length $K'n'$, followed by the symbols $(x_{n'+1},\dots,x_n)$ repeated $K'$ times, and 
      \item the symbols $(x_1,\dots,x_s)$ repeated $K'$ times followed by $C'(x^{(2)})$ -- the encoding of $x^{(2)}$ of length $K'n'$.
    \end{inparaenum}
    In particular, the total length of the encoding is $K'n' + K's + K's + K'n' = 2K'n$.

    Denoting the full-rank partition of $C'$ be $[G'_1, \dots, G'_{K'}]$, we can define the full-rank partition of $C$ by padding $G'_i(x^{(1)})$ with $(x_{n'+1},\dots,x_n)$
    and padding $G'_i(x^{(2)})$ with $(x_{1},\dots,x_s)$.
    More formally, the generating matrix of $C$ has a full-rank partition with $2K'$ blocks of the form
    \begin{equation*}
        G_{1,i} =   \begin{pmatrix}
                        G'_i & 0 \\
                        0 & I_s
                    \end{pmatrix}
                \quad
        G_{2,i} =   \begin{pmatrix}
                        I_s & 0 \\
                        0  & G'_i
                    \end{pmatrix}
        \qquad \text{for $i\in[K']$}.
    \end{equation*}
    Note that since $G_{1,i}$ and $G_{2,i}$ are block diagonal, it is easy to compute their inverses from the inverse of $G'_i$.

    This gives us an error-correcting code $C\colon\F_p^{n}\to\F_p^{Kn}$ for $K = 2K' = 90$ for all sufficiently large $n \in \N$.

    Below we summarize the parameters of $C$.
    \begin{itemize}
        \item The code $C \colon \F_p^n \to \F_p^{Kn}$ for $K = 2K' = 90$ has a full-rank partition with $K$ blocks, and the partition can be found in $\tilde{O}(n^2)$ time.
    
        \item By the assumption that $s < O(\log_p(n)) < n/2$, $x^{(1)}$ and $x^{(2)}$ together cover $x$, and hence the relative distance of $C$ is $\delta \geq \frac{\dist(C')K'n'}{2K'n} = \frac{\dist(C')n'}{2n} \geq \delta'/2 - s/n = \frac{2}{45} - O(\frac{\log_p(n)}{n}) > 1/25$.
        
        \item $C$ is encodable in $\tilde{O}(n)$ time, by running the encoding of $C'$ and padding it appropriately.

        \item $C$ has a decoding algorithm from radius $\tau = \tau'/2 - s/n$ with running time $\tilde{O}(n)$. 
        Indeed, if a word $w \in \F_p^{Kn}$ is $\tau$-close to $C(x)$, then $w_{[1 \dots K'n']}$, the prefix of $w$ of length $K'n'$, is $\tau'$-close to $C'(x^{(1)})$,
        and $w_{[Kn-K'n'+1\dots Kn]}$, the suffix of $w$ of length $K'n'$ is $\tau'$-close to $C'(x^{(2)})$.
        Hence, we can recover $x$ from $w$ in $\tilde{O}(n)$ time by applying the decoding algorithm for $C'$ twice.%
        \footnote{Specifically, decoding the prefix of $w$ will recover the first $n-s$ symbols of $x$, and decoding the suffix of $w$ will recover the last $n-s$ symbols of $x$, which covers the entire $x$ as $s < n/2$.}
        Therefore, $C$ is decodable from radius $\tau = \tau'/2 - s/n \geq 1/180 - O(\log_p(n)/n) > 1/200$.
        
        \item Finally, the computation of $AG_{1,i}^{-1}$ reduces to computing $A'G_i^{-1}$, where $A'$ is the $n \times n'$ submatrix consisting of the first $n'$ columns of $A$.
        Similarly, $AG_{2,i}^{-1}$ reduces to computing $A'G_i^{-1}$, where $A'$ is the $n \times n'$ submatrix consisting of the last $n'$ columns of $A$.
        Both multiplications can be done in $\widetilde{O}(n^2)$ time.
    \end{itemize}
    This completes the proof of \cref{thm:decodable-code}.
\end{proof}

We now return to the proof of \cref{claim:conj-transpose}
\begin{proof}[Proof of \cref{claim:conj-transpose}]
    Treat $\F_q = \F_p[\theta]$ as polynomials of degree at most $d-1$ over $\F_p$ in $\theta$, and treat $\sigma = (\sigma_0,\dots, \sigma_{d-1}) \in \F_p^d$ as $\sum_{i=0}^{d-1} \sigma_i \theta^i \in \F_q$.
    Then each $m(\beta) \in \F_p^{d \times d}$ is such that the matrix-vector multiplication $m(\beta) \cdot \sigma$ corresponds to multiplication of $\beta \cdot \sigma$ in $\F_q$.

    Since every $\beta \in \F_q$ can be written as a polynomial in $\theta$, it suffices to find an invertible $Q$ with $Q m(\theta) = m(\theta)^T Q$.

    It will be convenient to index the rows and columns by $0,\dots,d-1$.
    Let $\theta^d=\sum_{i=0}^{d-1}f_i\theta^i$. 
    Observe that $m(\theta) \cdot e_j=e_{j+1}$ for $j \leq d-2$.
    Therefore the matrices $m(\theta)$ and $m(\theta)^T$ can be written as
    \begin{equation*}
        m(\theta)=
        \begin{pmatrix}
            0 & 0 & \cdots & 0 & f_0\\
            1 & 0 & \cdots & 0 & f_1\\
            0 & 1 & \cdots & 0 & f_2\\
            \vdots & \vdots & \ddots & \vdots & \vdots\\
            0 & 0 & \cdots & 1 & f_{d-1}
        \end{pmatrix}
        \qquad
        \text{and}
        \qquad
        m(\theta)^T=
        \begin{pmatrix}
            0 & 1 & 0 & \cdots & 0\\
            0 & 0 & 1 & \cdots & 0\\
            \vdots & \vdots & & \ddots & \vdots\\
            0 & 0 & 0 & \cdots & 1\\
            f_0 & f_1 & f_2 & \cdots & f_{d-1}.
        \end{pmatrix}
    \end{equation*}

    We are looking for a Hankel matrix, i.e., $Q$ satisfying $Q_{ij}=s_{i+j}$ for all $0 \leq i,j \leq d-1$. Consider the equality $Q m(\theta) = m(\theta)^T Q$, and note that for $0 \leq i,j \leq d-2$ we have the entries $(i,j)$ are $Q_{i,j+1} = Q_{i+1,j} = s_{i+j+1}$.

    Comparing the remaining entries, in the last row and last column we see that $Q\,m(\theta)=m(\theta)^TQ$ holds if and only if $s_{d+m}=\sum_{i=0}^{d-1}f_i s_{m+i}$ for $0\le m\le d-2$. So $s_0,\dots,s_{d-1}$ are free and the rest is determined by this recursion. Taking $s_0=\dots=s_{d-2}=0$ and $s_{d-1}=1$ gives $Q_{ij}=0$ for $i+j<d-1$ and $Q_{ij}=1$ for $i+j=d-1$. Such a $Q$ is anti-triangular with ones on the anti-diagonal, hence invertible. It takes $O(d^2)$ operations to compute $Q$ and $O(d^3)$ to compute $Q^{-1}$.
\end{proof}

\end{document}